\documentclass[acmsmall,nonacm]{acmart} 
\usepackage{framed}
\usepackage{float}
\usepackage{booktabs}
\usepackage{multirow}
\usepackage{tabularx}
\usepackage{booktabs}
\usepackage{array}
\usepackage[table]{xcolor}
\usepackage{makecell}
\usepackage{xspace}
\usepackage{comment}

\newcommand{\quantfigure}[2][\linewidth]{\includegraphics[width=#1]{#2}}

\newcommand{\mpatwo}{MPA\textsubscript{V2}\xspace}  
\newcommand{\mpaone}{MPA\textsubscript{V1}\xspace}

\newcommand{\iquote}[1]{{\color{darkgray}{\textit{#1}}}}

\AtBeginDocument{}

\setcopyright{acmlicensed}
\copyrightyear{2026}
\acmYear{2026}
\acmDOI{XXXXXXX.XXXXXXX}

\begin{document}

\title{AI-Augmented Human Collaboration: A Field Experiment in Meeting Intentionality}

\author{Lev Tankelevitch}
\authornote{Both authors contributed equally to this research.}
\email{levt@microsoft.com}
\orcid{0000-0003-1286-5194}
\affiliation{\institution{Microsoft Research}
  \city{Cambridge}
  \country{United Kingdom}
}

\author{Emily Doherty$^{\dagger}$}
\authornotemark[1]
\email{emily.doherty@colorado.edu}
\orcid{0000-0002-2751-0874}
\affiliation{\institution{University of Colorado Boulder}
  \country{USA}
}
\thanks{$^{\dagger}$ This work was done when the co-author was employed at Microsoft.}

\author{Martin Grayson}
\email{mgrayson@microsoft.com}
\orcid{0000-0002-0895-3098}
\affiliation{\institution{Microsoft Research}
  \country{United Kingdom}
}

\author{Britta Burlin}
\email{brburlin@microsoft.com}
\orcid{0009-0009-5676-1283}
\affiliation{\institution{Microsoft Research}
  \country{United Kingdom}
}
\author{Payod Panda}
\email{payod.panda@microsoft.com}
\orcid{0000-0002-8208-4185}
\affiliation{\institution{Microsoft Research}
  \country{United Kingdom}
}
\author{Senja Filipi}
\email{senja.filipi@microsoft.com}
\orcid{0009-0001-7814-6689}
\affiliation{\institution{Microsoft Corporation}
  \country{USA}
}
\author{Sean Rintel}
\email{serintel@microsoft.com}
\orcid{0000-0003-0840-0546}
\affiliation{\institution{Microsoft Research}
  \country{United Kingdom}
}

\renewcommand{\shortauthors}{Tankelevitch and Doherty and et al.}
\renewcommand{\shorttitle}{AI-Augmented Human Collaboration}
\begin{abstract}
As AI accelerates knowledge-work production, human work increasingly centers on coordination, prioritization, and judgment. Meetings are critical to this work, but unclear goals, misaligned expectations, and undefined success criteria often undermine their effectiveness. AI systems for meetings primarily automate logistics and documentation rather than augmenting the human reasoning and intentionality required for effective collaboration. We investigate whether AI-assisted prospective reflection can support people in clarifying and articulating meeting purpose, success criteria, and anticipated challenges. In a randomized field experiment with 156 participants across 624 workplace meetings, interacting with an AI system that facilitates prospective reflection improved goal clarity, understanding of success criteria, and preparedness relative to a control group that completed an AI-assisted checklist of meeting logistics. Downstream, evidence for increased preparatory action was mixed, and other outcomes were null. Content analysis of conversations and thematic analysis of feedback reveal dimensions for designing AI systems that can augment human coordination and judgment. These findings position AI-assisted prospective reflection as a promising direction for preparing individuals for more intentional collaboration.

\end{abstract}


 \begin{teaserfigure}
   \includegraphics[width=\textwidth]{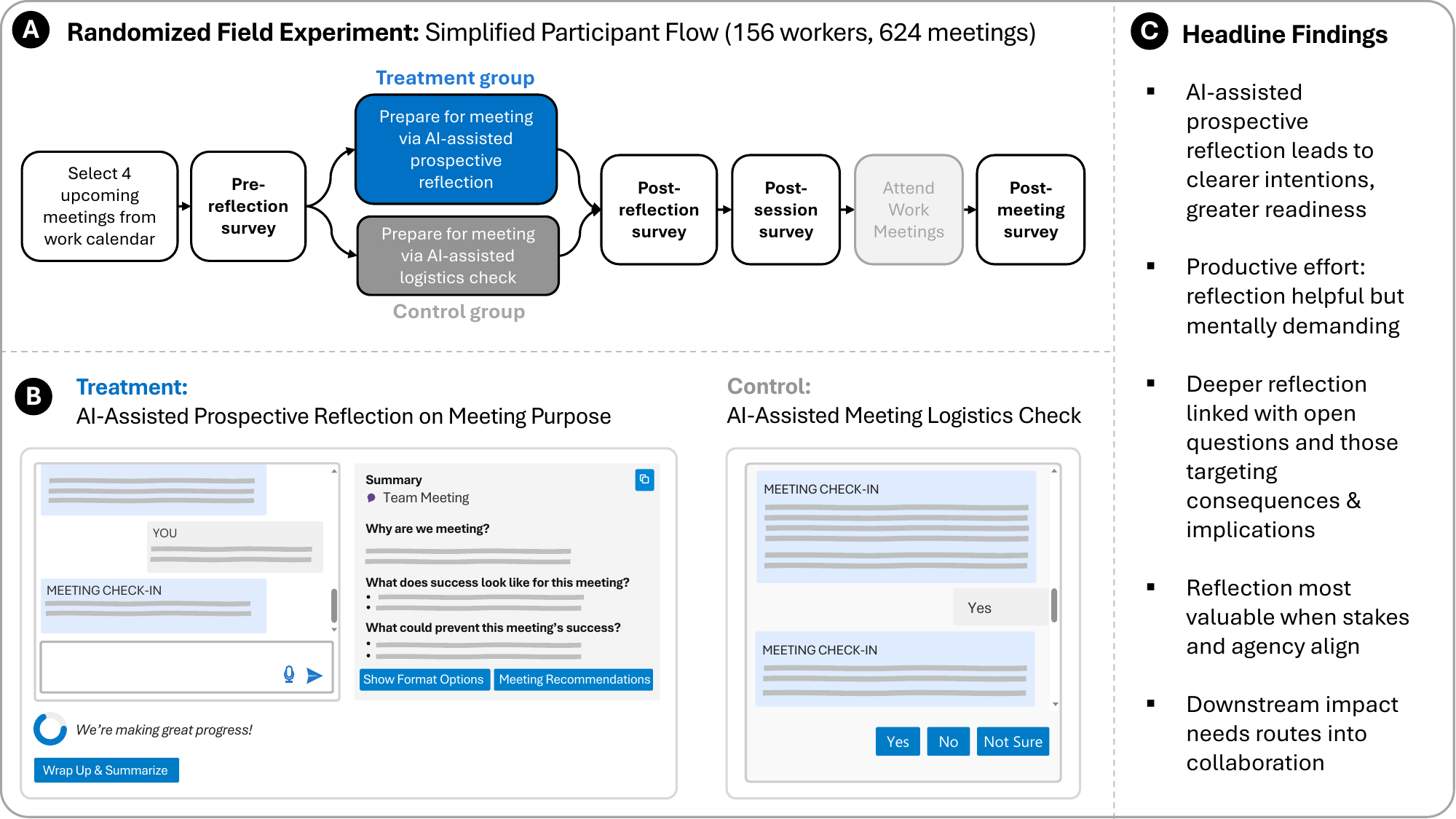}
   \caption{Overview of the study. (A) In a randomized field experiment, 156 workers prepared for four upcoming meetings (624 in total) using either AI-assisted prospective reflection (treatment) or an AI-assisted logistics check (control), with surveys before and after each reflection, after the session, and after the meetings. (B) Simplified treatment and control interfaces. The treatment's conversational assistant elicits meeting purpose, success criteria, and anticipated challenges, then generates re-usable reflection summary, with optional recommendations; the control assistant asks fixed-response logistics questions. (C) Headline findings.
}
   \Description{Three panels summarize the study. A flowchart traces meeting selection, treatment or control preparation, surveys, and meeting attendance. Interface illustrations contrast open-ended reflection with fixed-response logistics questions. Headline findings highlight improved readiness, effortful reflection, question-design associations, and barriers to downstream impact.}
   \label{fig:teaser}
 \end{teaserfigure}

\maketitle

\section{Introduction}

As generative AI (GenAI) accelerates the production of knowledge work, coordinating this production and exercising judgment together become increasingly consequential \cite{tankelevitch2026goals,molinaro_goals_2026}. Meetings are one important site of this collaboration. Few activities are as routine in organizational life, or as routinely resented, as the meeting \cite{geimer2015meetings, rogelberg2019surprising}. Workers spend a large share of their time in meetings that they regard as ineffective \cite{geimer2015meetings, rogelberg2019surprising} and fatiguing \cite{rogelberg2006notanother, standaert2025meetingload, romney2025meetingload}, burdens that have only grown as work has become more distributed \cite{rogelberg2026thirty, allen2023science}. Many of the recurring causes of ineffective meetings take hold before a meeting ever begins, such as unclear purpose, uneven preparation, and misaligned expectations, reflecting a lack of \textit{meeting intentionality} \cite{allen2014linking, Scott2024-kz}. However, meeting technologies have largely supported the \emph{how} of collaboration, including presence, information sharing, and facilitation \cite{biocca2003social, rae2015telepresence, Samrose2021-wp, schmitt2014mitigating, tavanapour2020conversational, houtti2025observe}. Our focus is the \emph{why}: helping participants develop and articulate their own intentions for meeting \cite{Scott2024-kz,allen2014understanding}. To this end, GenAI is promising beyond task automation, instead serving as a `tool for thought' in collaboration \cite{tankelevitch2025understanding,Tankelevitch2024-cs}. Here, we study how AI might augment the human thinking and intentionality that effective meetings require.

Recent AI systems have begun to support meeting purpose in the form of draft agendas and briefings, but this typically delivers synthesized context intended for rapid consumption rather than scaffolding participants' own thinking about why they are meeting \cite{asthana_summaries_2025, microsoft_teamsai}. More broadly, technologies that do support reflection---the conscious examination of thoughts and experiences to guide future behavior---have concentrated on retrospection \cite{Schon83, Bentvelzen2022-yg}. Preparation, however, requires \emph{prospective reflection}, focused on examining intentions, anticipating outcomes, and weighing alternatives before collaboration unfolds \cite{szpunar2014taxonomy, baumeister2016pragmatic}. Despite its value, prospective reflection is often implicit and unevenly distributed, and remains under-supported in the tools people use to prepare.

Conversational AI offers an opportunity to support this reflection through dialogue adapted to people's emerging accounts \cite{Bentvelzen2022-yg}. Its value may lie not in generating purposes or recommendations on people's behalf, but in helping them articulate and examine their own intentions for meeting. However, the fluency and generative capabilities of AI can lead people to expect answers rather than questions \cite{lee2025impact,Tankelevitch2024-cs, huang_ai_2025}. Reflecting in a collaborative work context also raises questions about time pressure and the social context in which meetings are embedded \cite{Scott2024-kz}. How such reflective interactions are experienced in real work, and how individual reflection translates into subsequent collaborative activity, remains little understood.     

This work extends a research program that identified the importance of people's mental models of meeting goals \cite{Scott2024-kz}, tested lightweight, non-AI goal-reflection prompts in a field experiment \cite{tankelevitch2026nudging}, and explored AI-assisted conversational reflection through a small, researcher-moderated study of the \textit{Meeting Purpose Assistant} technology probe, a conversational AI system for brief prospective reflection on upcoming workplace meetings \cite{Scott2025-xb}. Together, these studies motivated richer support for articulating meeting intentions while highlighting the practical importance of timing, relevance, and opportunities to act in complex workplace settings. 

Here, we bring these threads together in a mixed-methods field experiment, with 156 participants and 624 meetings, testing an improved Meeting Purpose Assistant (version 2; \textit{\mpatwo}) in a real organization. Participants were randomly assigned to prepare for real upcoming meetings using either the \mpatwo, which scaffolded reflection on meeting purpose, success criteria, and anticipated challenges, or to an active control assistant that asked factual questions about meeting logistics. 

Across a quantitative impact evaluation, content analysis of human–AI conversations, and thematic analysis of participant feedback, we find that the \mpatwo improved self-reported meeting readiness outcomes and shifted perspectives relative to the active control, while increasing mental demand. Participants valued organizing their thinking and articulating intentions, yet evidence of downstream changes in preparation or meeting effectiveness was limited and mixed. Value depended on meeting context, how prepared participants already were, and their agency to act. AI question design also mattered: questions targeting consequences, and those that left participants to formulate their own answers were associated with deeper reflection than their respective alternatives. 

Together, these findings suggest a three-stage account of AI-assisted prospective reflection: creating an occasion to reflect, supporting productive articulation, and connecting articulation to action and coordination. Meetings thus provide a setting for examining both the promise of AI as a tool for thought and the limits of individually focused support for collaborative work. In summary, our contributions are:
\begin{enumerate}
\item empirical evidence, from a field experiment in a global organization, on how AI-assisted prospective reflection shapes immediate meeting readiness and interaction experience, alongside the limits of its downstream effects;
\item a content analysis of human--AI conversations identifying associations between AI-generated question features and participants' reflective depth;
\item a situated account of how participants experience AI-assisted prospective reflection, including the role of articulation, meeting context, and agency in shaping its value;
\item a three-stage account and design implications for supporting prospective reflection on goals for meetings and broader collaborative work.
\end{enumerate}

\section{Related Work}

Our work builds on prior research in reflection-supporting technologies, workplace reflective practice, meeting support systems, and conversational AI for workplace collaboration.

\subsection{Reflection to Drive Intentionality and Change}

Reflection has long been recognized as a critical mechanism for learning, sensemaking, and behavior change \cite{Schon83,dewey_how_1933}, involving consciously re-evaluating thoughts, ideas, and experiences to guide future behavior \cite{atkins_reflection_1993,Fleck2010-wj,Baumer2015-no}. Reflection can occur before, during, or after an activity \cite{Schon83,hollis_what_2017}. We distinguish the timing of reflection from its orientation: \textit{retrospective} reflection re-examines past experiences and actions, whereas \textit{prospective} reflection examines anticipated situations and possible actions \cite{Scott2025-xb,szpunar2014taxonomy}. Such reflection can support planning under uncertainty by making contingencies and alternatives  explicit. Approaches that encourage anticipation of future difficulties have shown benefits for individual and collaborative outcomes \cite{klein_2010,veinott2010evaluating,parke_when_2018}. This motivates designing the \mpatwo to help participants examine their meeting intentions and anticipated challenges before collaboration unfolds.

\subsection{Reflection-Supporting Technologies}
HCI research has explored reflection-supporting technologies across education, personal informatics, health, and professional practice \cite{Bentvelzen2022-yg,Fleck2010-wj,cho2022reflection,fessl_known_2017,Baumer2015Reflective}. 
 A recurring design challenge is that providing access to information does not itself ensure reflection \cite{Baumer2014-ee, cho2022reflection}. \citet{slovak2017reflective} argue for scaffolding the reflective process---i.e., supporting people through the interpretative activity---rather than assuming that information or nudges will trigger understanding and change. \citet{Bentvelzen2022-yg} articulate design resources for supporting reflection, such as temporal perspective, comparison, discovery, and conversation. The latter has been particularly important in helping move people beyond surface-level responses toward deeper consideration of intent, alternatives, and uncertainty \cite{fessl_known_2017, kocielnik_reflection_2018, reicherts_make_2020}. 

 GenAI can extend the flexibility of conversational scaffolding by formulating follow-up questions around users' emerging accounts and connecting general reflective strategies to particular situations \cite{Tankelevitch2024-cs}. For example, conversational systems can combine questions and guidance about graduate-study decisions \cite{park_thinking_2024}, or prompt reflection on first-person videos of everyday experiences, increasing self-reported reflection and insight relative to structured diaries \cite{li2025introspectus}. They can also link prospective planning with recurring reflection in student \cite{Abbas2025-cu,abbas2025having} and coaching meeting contexts \cite{huang_ai_2025}. However, evidence of benefit is mixed: classroom reflection experiments found no significant examination-performance advantage \cite{kumar_supporting_2024}, while motivational-interviewing dialogue showed no significant advantage over a generic chatbot in readiness to change \cite{meyer_llm-based_2025}. Evaluations also reveal tensions around questioning burden, expectations that AI should provide answers, and contextual fit \cite{forshaw_reflection_2026,Abbas2025-cu,Houtti2026-ch}. GenAI therefore shows promise for sustaining context-sensitive reflection in which users interpret experiences and articulate intentions. Whether this inquiry supports subsequent action, and at what cost to users, remains an important empirical question.

Beyond scaffolding reflection, GenAI can also synthesize and transform reflective outputs into artifacts for subsequent use, thereby offering a potential bridge from reflection to action \cite{Scott2025-xb, forshaw_reflection_2026}. Meetings provide a salient setting for examining this possibility. For example, reflective responses can be synthesized into subsequent meeting agendas, making identified priorities available for subsequent discussion \cite{huang_ai_2025,Scott2025-xb}. Through AI transcription, meetings themselves are turning from `ephemeral events into persistent artifacts' \cite{ohara_exploring_2026}, creating opportunities to connect reflection with ongoing work. 

\subsection{Designing for Workplace Reflection}
Realizing the promise of conversational scaffolding requires understanding how reflection fits into everyday work, where opportunities to reconsider goals and practices must be balanced against competing demands. \citet{meyer_enabling_2021} study daily reflective goal-setting among software developers via static prompts, finding that such practices can increase awareness of work habits, such as time management and collaborative practices, and drive short-term productivity. \textit{Robota} demonstrated the promise of conversational reflection for reconsidering work practices, while highlighting the importance of well-targeted questions \cite{Kocielnik2018Workplace}.  \citet{williams_supporting_2018} showed that task- and emotion- focused conversational reflection can support work detachment and reattachment across days. \textit{Rebo Junior} demonstrated the use of structured dialogue for professional learning among apprentices, but also highlighted the limitations of static scaffolding for maintaining reflexivity over time \cite{wolfbauer_rebo_2020,wolfbauer_script_2022}.  

Reflection at work is also embedded in relationships and collective practices \cite{dittrich_talking_2016}. \citet{bertelsen_fostering_2013} describe how movement between individual and collaborative reflection can support work redesign through perspective exchange and reappraisal (see also \cite{Prilla2014-cs, prilla_how_2020}). Supporting reflection within work also requires balancing its potential value against the effort it demands \cite{fessl_known_2017,meyer_enabling_2021,kewenig_metacognitive_2026}. \textit{Retrospector} demonstrates the value of rapid collaborative reflection for discovering effective practices for teamwork \cite{park_retrospector_2023}. \citet{huang_ai_2025} explored AI-supported preparation for mentor--novice coaching meetings, combining reflective dialogue with dashboards and coaching agendas to support discussion. Together, this work highlights how reflection can connect individual perspectives with collective work. Meetings bring this relationship into focus: they are central to collaboration, yet participants may bring different understandings of their purpose. 

\subsection{Designing for Meeting Intentionality}

Meetings are a pervasive but frequently criticized feature of organizational workflows. Alongside their value in work \cite{allen2014understanding,allen_five_2015}, research has also documented meetings' substantial time cost, frequent inefficiencies, and associations with fatigue, stress, and reduced productivity \cite{geimer2015meetings,rogelberg2006notanother,cohen2011meeting,standaert2025meetingload}. As AI reshapes collaborative knowledge work \cite{brynjolfsson_generative_2025,dillon_shifting_2025, cui_effects_2025,yu_adoption_2026, riedl2026spillover,hoffmann_generative_2025}, meetings become an even more critical site of human coordination and connection \cite{ohara_exploring_2026,vanukuru2025temporal}. 

Much prior HCI work emphasizes the \textit{how} of meetings, such as agenda-tracking \cite{ali2025voice}, sensemaking \cite{zhang_ladica_2025, borowski_stund_2026, gunasekaran_cognitive_2026}, co-presence \cite{panda_hybridge_2024}, inclusion \cite{houtti2025observe,Houtti2026-ch}, facilitation \cite{tavanapour2020conversational,johnson_exploring_2025}, and summarization \cite{asthana_summaries_2025}. Our work instead foregrounds the \textit{why}: understanding and supporting \textit{intentionality} around the use of meetings within collaborative knowledge work \cite{allen_five_2015,allen2014understanding,Scott2024-kz}.

A lack of intentionality underlies many of the challenges common to ineffective meetings, including time management, moderation, evaluation, and follow-up actions \cite{geimer2015meetings,hosseinkashi_meeting_2024}. \citet{Scott2024-kz}  identified the collaborative challenges that arise when mental models of meetings as `means' and `ends' clash in the absence of self and mutual awareness. A line of work has since explored ways to enable individual and collaborative reflection on meeting purpose, including AI assistance for staying goal-oriented \textit{during} meetings \cite{Chen2025-dp,park_coexplorer_2024}, and designs for facilitating goal-driven work \textit{across} meetings and asynchronous workflows \cite{vanukuru2025temporal,wang_meeting_2024,lindley_shared_2026}. 

Reflection \textit{before} meetings offers an opportunity to shape collaboration before it unfolds: to clarify participants' goals and help them and others prepare effectively.
 In a two-week field experiment, \citet{tankelevitch2026nudging} tested lightweight goal-reflection surveys delivered five minutes before individuals' meetings, with intervention and control group participants also receiving post-meeting measurement surveys. Although there was no between-condition effect on meeting effectiveness, both groups reported longitudinal gains in goal clarity, communication, and reflective habits---highlighting the promise of even brief, survey-based reflection within everyday work. \citet{Scott2025-xb} explored richer support through the \textit{Meeting Purpose Assistant}  (\textit{\mpaone}) technology probe, a conversational AI system that scaffolds prospective reflection on meeting goals (discussed in detail in \S\ref{sec:DesigningMPA}). This researcher-mediated qualitative study of 18 workers found greater reported clarity in thinking, and changes in feelings, perspectives, and downstream meeting behavior. 

These studies demonstrate the potential of prospective reflection for clarifying meeting intentions and improving preparation and collaboration. Yet both also highlight the importance of timing, relevance, and opportunities to act as barriers to impact. How might AI-assisted conversational reflection augment meeting intentionality under these everyday workplace constraints and at scale remains unknown. Additionally, there is limited understanding of how conversational AI features, including the structure of AI-generated questions and the input modalities available to workers, affect reflection in the time-limited, collaborative workplace context.  

\section{Research Questions}

To address these gaps, we developed the \mpatwo and conducted a mixed-methods field experiment, extending beyond the small, researcher-moderated \mpaone study \cite{Scott2025-xb} to a larger-scale naturalistic workplace setting. We examine effects on meeting readiness and downstream outcomes, associations between AI-generated question features and reflective engagement, and participants’ experiences of value and constraints. As an exploratory aim, we also examine the influence of input modality (speech vs. text) on participants' experiences (Appendix \ref{app:modality}).
 Our research questions were as follows:

\begin{itemize}
\item[\textbf{RQ1.}] What is the \textit{immediate} impact of AI-assisted prospective reflection on meeting readiness, and other experiential outcomes, including affective change and mental demand, in naturalistic workplace settings?

\item[\textbf{RQ2.}] What is the \textit{downstream} impact of AI-assisted prospective reflection on individual and collaborative outcomes, including perceived influence on meeting effectiveness and preparatory actions for meetings, in naturalistic workplace settings?

\item[\textbf{RQ3.}] Which features of AI-generated questions are associated with greater reflection on meetings and collaboration?

\item[\textbf{RQ4.}] How do workers experience and engage with AI-assisted reflection on their meetings, and what factors shape its perceived value?

\end{itemize}

\section{Designing an AI-Driven Meeting Purpose Assistant} \label{sec:DesigningMPA}

We first introduce the \mpaone technology probe and summarize the design implications of its evaluation \cite{Scott2025-xb}. We then describe how these informed the \mpatwo, outlining its revised interaction design and technical implementation.

\subsection{Background: The Meeting Purpose Assistant Version 1 (\mpaone)}
The \mpaone \cite{Scott2025-xb} was introduced as a technology probe to explore how generative AI could support prospective reflection on upcoming meetings, specifically helping people think through why a meeting exists, what success would look like, and what might get in the way. The aim was to produce a system that would operationalize prospective goal encoding \cite{altmann2002memory}, stimulate explicit metacognition (`thinking about thinking') \cite{ackerman2017meta,Tankelevitch2024-cs}, and provide an analogue to the value of a meeting `premortem' \cite{veinott2010evaluating, klein_2010}.

Grounded in the meeting context, the \mpaone used GenAI both to flexibly scaffold conversational reflection and to turn participants' unstructured reflective output into a structured, practical resource for meeting preparation. This paired conversational support with a tangible output that could help participants act on their reflections, making the time invested worthwhile within busy workflows. The scaffolded conversation helped participants articulate their own meeting purposes, success conditions, and anticipated challenges, without generating these for them or offering recommendations. The system used active listening, gentle probing, and divergence and convergence strategies to elicit information and scaffold reflection. A Reflection Summary then organized their thoughts into concise bullets under these three headings, without introducing new goals or advice. Participants could use this summary as personal preparation notes or share it with other attendees.

\begin{figure*}[h]
   \centering
    \includegraphics[width=1\linewidth]{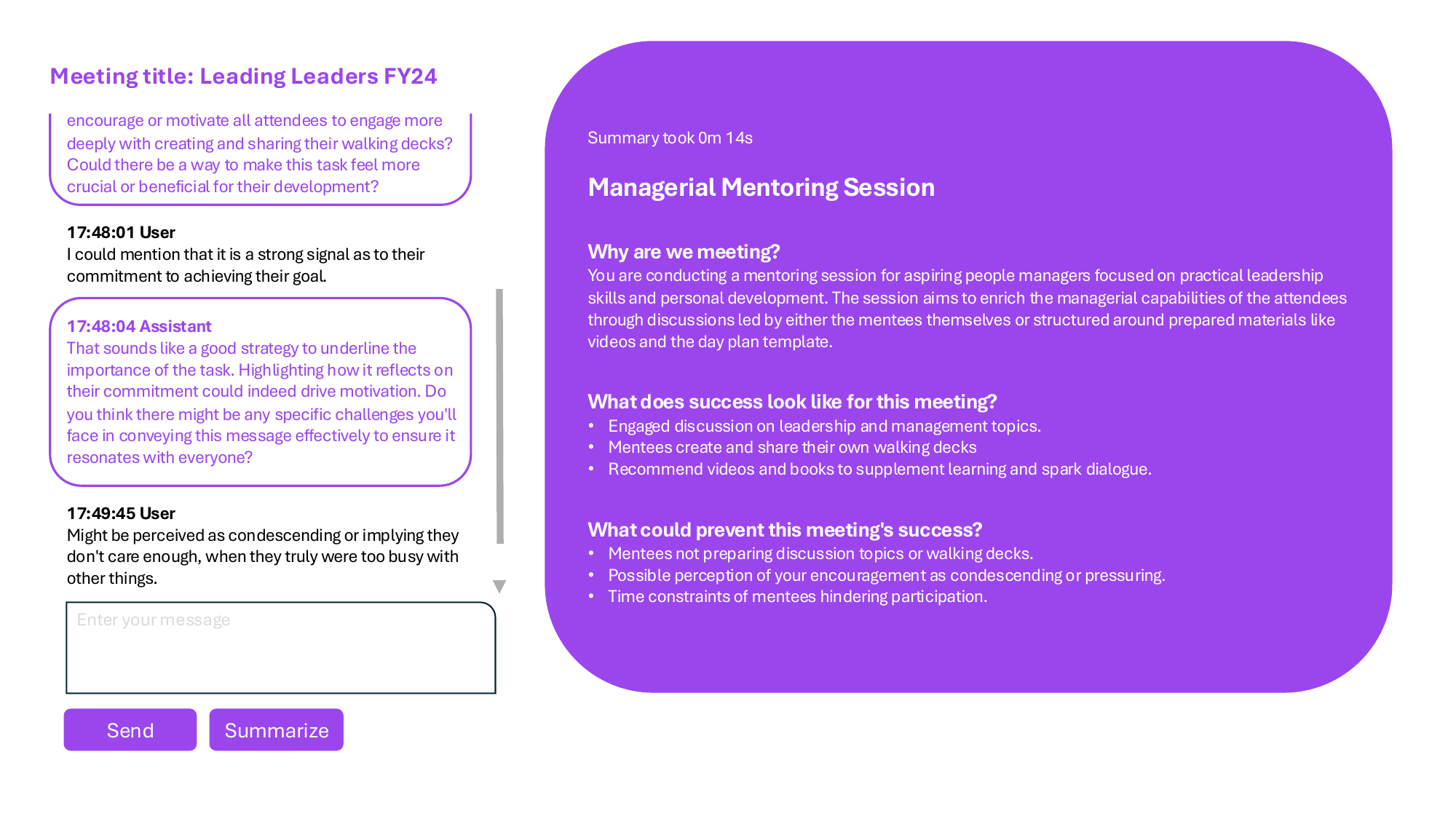}
    \caption{The \mpaone user interface when both chat and reflection summary pane are displayed at the end of a session. See \citet{Scott2025-xb} for details.}
    \Description{A two-pane interface shows a conversation about preparing a mentoring session on the left and an AI-generated summary on the right. The summary organizes the discussion into meeting purpose, success criteria, and potential challenges.}
    \label{fig:mpa_v1}
\end{figure*}

Since this was a prototype intended for guided usage in a participatory prompting study \cite{sarkar2023participatory}, the interaction model of the \mpaone was designed around a simple two pane web application (see \autoref{fig:mpa_v1}). Participants supplied basic meeting metadata (title, date/time, description, attendees, recurrence) to be uploaded manually in advance to ground the conversation. Primed with the uploaded details of a specific meeting, a conversational UI in the left pane asked open‑ended questions, with text chat for input and output. A Reflection Summary pane on the right produced a structured text summary of the participant's answers when the participant clicked 'Summarize' at any point in a conversation. The system prompts were written to explicitly guide prospective reflection on the purpose, success, challenges of an upcoming meeting, with follow‑ups to draw out detail. Organizer and attendee variants nudged different foci (i.e., overall meeting vs. individual contribution).

We found that participants experienced many benefits of pre-meeting goal reflection using the \mpaone, which they expressed both during the sessions and reported later in follow-ups about meeting behaviors and outcomes. These included making meeting purposes explicit, prioritizing among competing aims, anticipating unknowns, reducing anxiety, and feeling more prepared. Across meetings and roles, participants valued how reflective questions helped them surface and articulate their thinking, but we also observed barriers to reflection and other learnings that fostered design implications for future work.

\subsection{Design Implications of the \mpaone Study}
Observed uses and participant feedback on the \mpaone yielded a rich set of findings and design implications, ranging from conversational strategies and contextual personalization to the timing, privacy, and workflow integration of reflection \cite{Scott2025-xb}. From these, we prioritized implications central to the reflective experience and feasible to address in the current study:

\begin{itemize}
  \item \textbf{Target reflection according to meeting importance and uncertainty.} The value of prospective reflection depends on how important or uncertain a meeting is for the participant. Differences between organizer and attendee experiences suggested that reflection may be particularly valuable for those organizing a meeting or playing a significant role in it. Unfamiliar meetings and those that participants particularly want to go well may likewise warrant more intentional preparation. Together, this suggests targeting the reflective experience toward meetings where participants have more at stake or face greater uncertainty.
  \item \textbf{Support efficient, bounded reflection.} Participants highlighted time constraints, particularly when reflecting immediately before a meeting, indicating a need for  more efficient interactions with a predictable scope and endpoint. More broadly, the time cost of reflection highlighted the importance of allowing users to fit it into their workflows.
  \item \textbf{Support flexible input modalities.} Participants differed in their preferences for text and speech input when expressing their thinking. Some found typing slow or effortful, while others raised concerns about speech recognition accuracy, conversational pacing pressure, or distracting live transcription. This highlighted the importance of flexible input modalities, rather than assuming a single mode of interaction suits everyone.
  \item \textbf{Make reflection actionable within collaborative workflows.} Participants used their reflections and reflection summaries to specify or update agendas, reach out to participants in advance, and inform their preparation. These uses suggested opportunities to make reflection more actionable within collaborative workflows through rich artifacts that help users carry their clarified intentions into preparation and coordination with others.
  \item \textbf{Complement reflective questions with concrete guidance.} Although reflective questions helped participants articulate their purposes and challenges, some found the value incomplete without suggestions for next steps. This highlighted a need to complement, rather than replace, the reflective process with concrete guidance grounded in participants' reflections.
\end{itemize}

\subsection{Improving the Meeting Purpose Assistant: \mpatwo}

\subsubsection{Design of the \mpatwo}
\begin{figure*}
    \centering
    \includegraphics[width=1\linewidth]{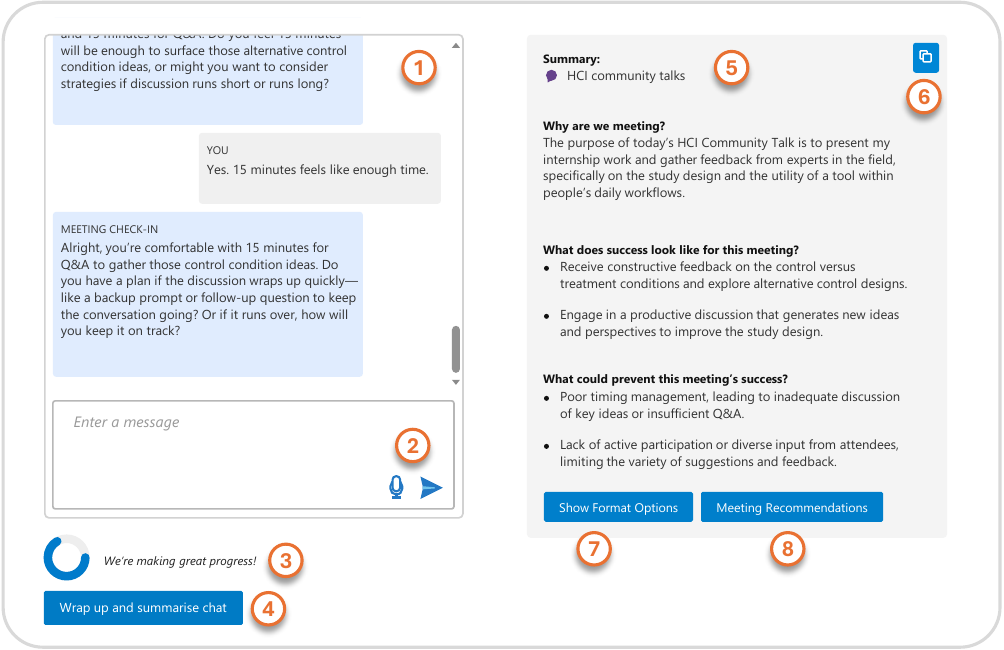}
    \caption{The \mpatwo interface: (1) The left-hand conversation pane where the AI prompts reflection on meeting purpose, success, and challenges; (2) users respond through text or speech (with live transcription that users can edit); (3) a progress indicator signals reflection coverage of meeting purpose, success criteria, and challenges; (4) a wrap-up button generates a summary; (5) the right-hand summary pane organizes the reflective output into articulated purposes, success criteria, and challenges; (6) a copy button enables reuse elsewhere; (7) formatting options re-generate the conversation summary into formats for preparation and communication (including as an email, personal to-do list, or meeting preparation notes, as well as an open-text field for custom formats); and (8) a button triggers optional AI-generated recommendations for next steps grounded in the reflection.}
    \Description{An annotated interface shows the reflective conversation and text or speech input on the left, with a progress indicator and wrap-up button below. The right pane contains a structured reflection summary, with controls to copy it, change its format, or request recommendations.}
    \label{fig:mpav2}
\end{figure*}

The \mpatwo builds on the basic template of the \mpaone: the primary UI again consists of a two-pane web application with a conversational UI on the left and a summary section on the right (\autoref{fig:mpav2}). The conversational scaffolding strategies also remained the same. However, we revised aspects of the interaction and how participants could use it in their preparation workflows. The following design choices addressed the selected implications through changes to both the interface and how participants accessed and used the \mpatwo:

\begin{itemize}
  \item \textbf{Targeted meeting selection.} The \mpatwo guided participants to focus on meetings they considered important, unfamiliar, or particularly wanted to go well, emphasizing meetings they organized or in which they played a significant role. This targeted reflection toward situations in which participants had both a reason to prepare deliberately and an opportunity to influence the meeting.
  \item \textbf{Bulk reflection across meetings.} Participants could reflect on four meetings in one sitting rather than having to initiate reflection separately at different times for each meeting. This approach was intended to help users fit reflection into their schedules, for example when preparing for the week ahead.
  \item \textbf{Progress and closure cues.} The \mpatwo assessed whether purpose, success, and challenges had been sufficiently explored, visualized this via a circular progress indicator, and offered closure when sufficient information had been provided. This was designed to make the  interaction feel bounded and purposeful. Users retained control: the initially greyed-out "Wrap-up and summarize chat" button became available after their first response. If users chose to wrap up before all three topics had been sufficiently addressed, the summary displayed "There is not enough information" for any missing topic, indicating where further reflection was needed. Generating a summary enabled the "Complete session" button.
  \item \textbf{Flexible speech and text input.} Speech input was added alongside text, allowing users to speak throughout a session or switch input modality turn by turn. This accommodated different preferences for expressing and developing thoughts, while live transcription made spoken input available as text to support convergence and subsequent action.
  \item \textbf{Adaptable, reusable reflection summaries.} After generating an initial summary, users could reformat it as an email, personal to-do list, or meeting preparation notes. A custom text field also allowed them to request other formats. Copy buttons made it easier to carry these outputs into existing collaborative workflows.
  \item \textbf{Optional recommendations grounded in reflection.} After a summary had been generated, users could request the \mpatwo to translate their articulated purposes and challenges into a brief set of concrete suggestions (e.g., to request pre-reads, refine agenda, or check in with stakeholders). Recommendations were not offered during the reflective conversation, preserving the emphasis on users articulating their own intentions before seeking AI-generated guidance.
\end{itemize}

\subsubsection{Technical Implementation}

To realize the new design features for the \mpatwo, we upgraded the system's core AI capabilities into a multi-agent system (\autoref{fig:architecture}). The \mpatwo was implemented as a React web application served by a Python/FastAPI backend hosted on Azure App Service, with a SQL database for study data. The browser-based frontend retrieved calendar data directly through the Microsoft GraphAPI. The frontend coordinated four prompt-specialized agents (all using \texttt{GPT-4o-mini} \cite{openai_gpt4o_mini_docs_2025}), through Azure OpenAI API calls. We handled any speech-to-text input to the \mpatwo via Azure AI Speech, using \texttt{gpt-4o-mini-transcribe} (preview version \texttt{2025-04-01-preview}). The four agents included:

\begin{figure*}[h]
    \centering
    \includegraphics[width=1\linewidth]{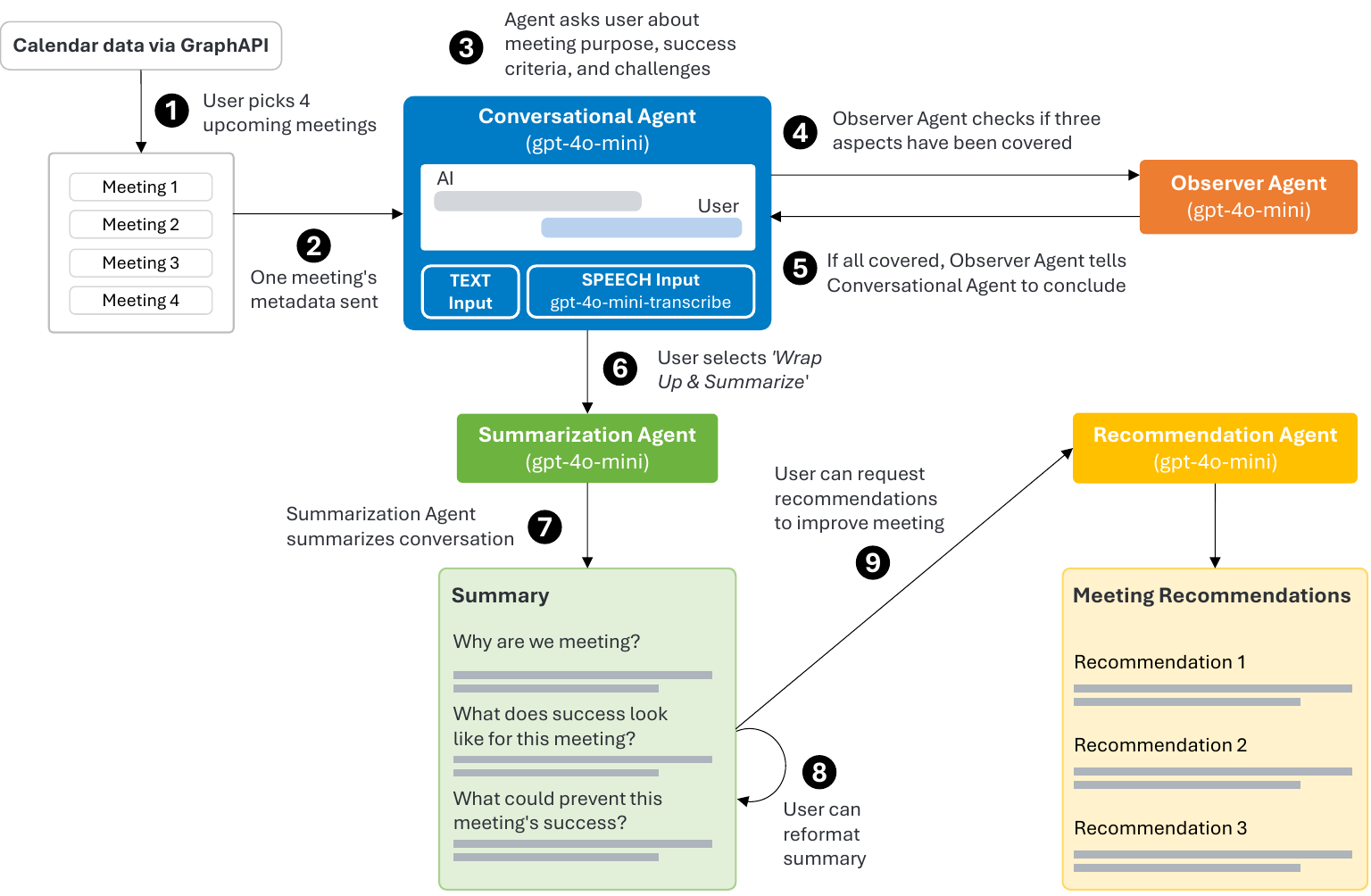}
    \caption{The \mpatwo’s multi-agent workflow. Users first select upcoming meetings from their work calendar data. Each meeting's metadata is provided to the Conversational Agent, and users reflect through text or speech input with the agent, while the Observer Agent assesses coverage and signals closure. Users can then generate and reformat a reflection summary, executed via the Summarization Agent, and optionally request recommendations, executed via the Recommendation Agent. Arrows represent application-mediated information flow.}
    \Description{A flowchart connects calendar-based meeting selection to a conversational agent accepting text or speech. An observer agent checks coverage of meeting purpose, success criteria, and challenges. Separate agents generate a reformattable summary and optional recommendations. Arrows indicate information flow and user-triggered steps.}
    \label{fig:architecture}
\end{figure*}

\begin{enumerate}

\item{\textbf{Conversational Agent.}} This primary agent conducted the interaction with participants, guiding them through structured reflection on their upcoming meeting. Using meeting metadata provided in advance, this agent posed open-ended questions about meeting purpose, success criteria, and potential challenges, adapting its follow-up questions based on participants’ responses (see Supplementary Material for the system prompt).

\item{\textbf{Observer Agent.}} A secondary agent monitored the ongoing interaction to track whether key reflective dimensions had been addressed. This agent did not interact directly with participants; instead, it assessed conversational coverage and signaled when reflection on a given dimension was sufficient, helping determine whether the conversation should continue probing or move toward closure (see Supplementary Material for the system prompt).

\item{\textbf{Summarization Agent.}} After the reflective dialogue concluded, a third agent synthesized the interaction into a concise reflection summary. This summary captured the articulated meeting purpose, indicators of success, and anticipated challenges in a consistent, structured format intended to support later review and action. The system also supported reformatting this summary into alternative user-facing formats, such as email, to-do list, personal preparation notes, or a user-defined format (see Supplementary Material for the summarization and reformatting system prompts).

\item{\textbf{Recommendation Agent.}} A fourth agent optionally generated concrete, actionable recommendations based on the meeting metadata, reflective dialogue, and final summary. This agent was invoked only after participants completed the reflective interaction and did not influence the conversation itself. Its role was explicitly advisory: to translate articulated goals and challenges into practical suggestions for improving meeting structure, preparation, facilitation, or outcomes (see Supplementary Material for the system prompt). 

\end{enumerate}

\section{Study Methods}\label{methods}
We conducted a mixed-methods field experiment in a global technology company to evaluate the effects of AI-assisted prospective reflection on a range of immediate experiential outcomes and downstream behavioral change and collaborative outcomes. Participants were randomly assigned to a treatment condition (\mpatwo) or a control condition, and engaged in up to four consecutive interactions in which they prepared for real upcoming work meetings (\autoref{fig:participant-flow}). In the \textbf{treatment} condition, participants engaged in a structured conversational reflection with the \mpatwo focused on meeting purpose, including generating a reflection summary and optionally receiving actionable recommendations. In the \textbf{control} condition, participants completed a self-paced checklist-style AI interaction focused on meeting logistics, using the same study flow and conversational interface but without reflective dialogue. While the system was not integrated into participants' calendar or meeting applications, it was designed to retrieve participants' real-time work meeting details, and enable participants to use their assigned system in their own time to prepare for upcoming meetings as part of their workflows. 

For each meeting, participants completed a pre-reflection survey, interacted with the assigned system, and then completed a post-reflection survey. After completing all interactions, participants completed a post-session survey capturing their overall experience with the system. Finally, after their work meetings had occurred, participants completed a post-meeting survey assessing meeting impact and reported behavioral changes. We thus aimed to capture how AI-assisted reflection could function and be perceived in real organizations. 

Our mixed-methods analysis focused on (1) quantitative evaluation of intervention impact, (2) content analysis of human-AI conversations to understand potential mechanisms, and (3) thematic analysis of participant feedback to interpret and contextualize observed patterns. The study was not preregistered.   

\subsection{Participants}\label{methods_participants}
\subsubsection{Power Calculations} 
We targeted approximately 100 participants per condition (\mpatwo vs. control) to achieve 80\% power at $\alpha$ = .05 to detect a 0.5-point between-group difference in perceived improvement in meeting planning on a five-point survey scale. This corresponds to Cohen’s \textit{d} = 0.40 (small-medium effect), assuming an outcome SD of 1.25, estimated from responses to a comparable survey question in a prior study \cite{tankelevitch2026nudging}\footnote{``How much do you think that completing the pre-meeting surveys before meetings improved your planning for meetings'' (\textit{Not at all} – \textit{Very much})}. We conservatively assumed no adjustment for baseline covariates.

\subsubsection{Recruitment}
Following ethics approval\footnote{Ethics authorization is anonymized for review. 
}, we recruited 156 participants (82 randomized to control; 74 to treatment) across different work areas and seniority levels within a global technology company. As is common in longitudinal field deployments, not all participants completed every survey at every stage of the study, with attrition occurring primarily at later stages (e.g., post-session and post-meeting surveys; see \autoref{tab:participant-meeting-attrition}). To mitigate potential bias and preserve statistical power, we addressed missing data using multiple imputation (see §\ref{methods_quantitativeanalysis}). Participant characteristics, available for those who completed the onboarding survey, are summarized in \autoref{tab:demographics}. Each participant selected up four workplace meetings for the study (624 meetings in total; see \autoref{fig:meetingcharacteristics} for meeting characteristics). 

\begin{table}[htbp]
\centering
\footnotesize
\caption{Participant and meeting counts by study stage.}
\label{tab:participant-meeting-attrition}
\begin{tabular}{lrrr}
\hline
\textbf{Stage} & \textbf{Control} & \textbf{Treatment} & \textbf{Total} \\
& \textit{N participants (meetings)}
& \textit{N participants (meetings)}
& \textit{N participants (meetings)} \\
\midrule
Recruited & 82 & 74 & 156 \\
Onboarding survey & 76 & 69 & 145 \\
Pre-reflection survey & 80 (280) & 71 (236) & 151 (516) \\
At least one MPA interaction & 80 (277) & 65 (225) & 145 (502) \\
Post-reflection survey & 69 (265) & 60 (219) & 129 (484) \\
Post-session survey & 60 & 51 & 111 \\
Post-meeting survey & 57 (228) & 46 (184) & 103 (412) \\
Complete-case primary models & 64 (246) & 57 (208) & 121 (454) \\
\midrule
\end{tabular}

\smallskip
\begin{minipage}{\linewidth}
\footnotesize
\textit{Note.} Counts are independent at each stage (not cumulative). MPA interaction is operationalized as at least one recorded conversation message.
The complete-case row is the shared sample for all three
primary-outcome models.
\end{minipage}
\end{table}

 \begin{table*}[t]
\centering
\footnotesize
\caption{Participant characteristics by condition, measured via the onboarding survey.}
\begin{tabular}{llcc}
\toprule
& & \textbf{Control} & \textbf{Treatment} \\
\midrule
\multicolumn{2}{l}{\textbf{Recruited, $n$}} & \textbf{82} & \textbf{74} \\
\multicolumn{2}{l}{Onboarding survey completed, $n$ (\% recruited)} & 76 (92.7\%) & 69 (93.2\%) \\
\multicolumn{2}{l}{Onboarding survey missing, $n$ (\% recruited)} & 6 (7.3\%) & 5 (6.8\%) \\
\midrule
\multirow{3}{*}{\textbf{Manager status}} & Individual contributor & 56 (74\%) & 39 (57\%) \\
 & Manager & 11 (14\%) & 14 (20\%) \\
 & I lead a group but I'm not a manager & 9 (12\%) & 16 (23\%) \\
\midrule
\multirow{6}{*}{\textbf{Work area}} & Product Dev & 12 (16\%) & 13 (19\%) \\
 & Sales & 21 (28\%) & 19 (28\%) \\
 & Operations & 9 (12\%) & 15 (22\%) \\
 & Customer Support & 15 (20\%) & 9 (13\%) \\
 & IT & 13 (17\%) & 9 (13\%) \\
 & Other & 6 (8\%) & 4 (6\%) \\
\midrule
\multirow{4}{*}{\textbf{Seniority level}} & Senior & 49 (64\%) & 40 (58\%) \\
 & Principal & 19 (25\%) & 23 (33\%) \\
 & Early career & 6 (8\%) & 5 (7\%) \\
 & Above Principal & 2 (3\%) & 1 (1\%) \\
\midrule
\multirow{3}{*}{\textbf{Work characteristics}} & Work demands score (range 1-5) & 3.45 & 3.51 \\
 & $>$50\% of meetings external & 37\% & 25\% \\
 & Leading $>$50\% of meetings & 34\% & 23\% \\
\midrule
\multirow{2}{*}{\textbf{Cognitive characteristics}} & Lack of premeditation (range 1-4) & 1.67 & 1.61 \\
 & Need for Cognition (range 1-5) & 4.05 & 4.25 \\
\bottomrule
\end{tabular}
\smallskip
\begin{minipage}{\textwidth}
\footnotesize
\textit{Note.} Categorical values are $n$ (\%) and continuous values are means. Percentages use participants with observed onboarding data as the denominator, except where labeled \% recruited: n=76 for control and n=69 for treatment. \textit{Other} work area includes research, marketing/promotion, accounting/finance/purchasing, and legal. Percentages may not sum to 100 due to rounding.
\end{minipage}
\label{tab:demographics}
\end{table*}

\subsection{Procedure}\label{methods_procedure}
\begin{figure*}[t]
  \centering
  \includegraphics[width=1\textwidth]{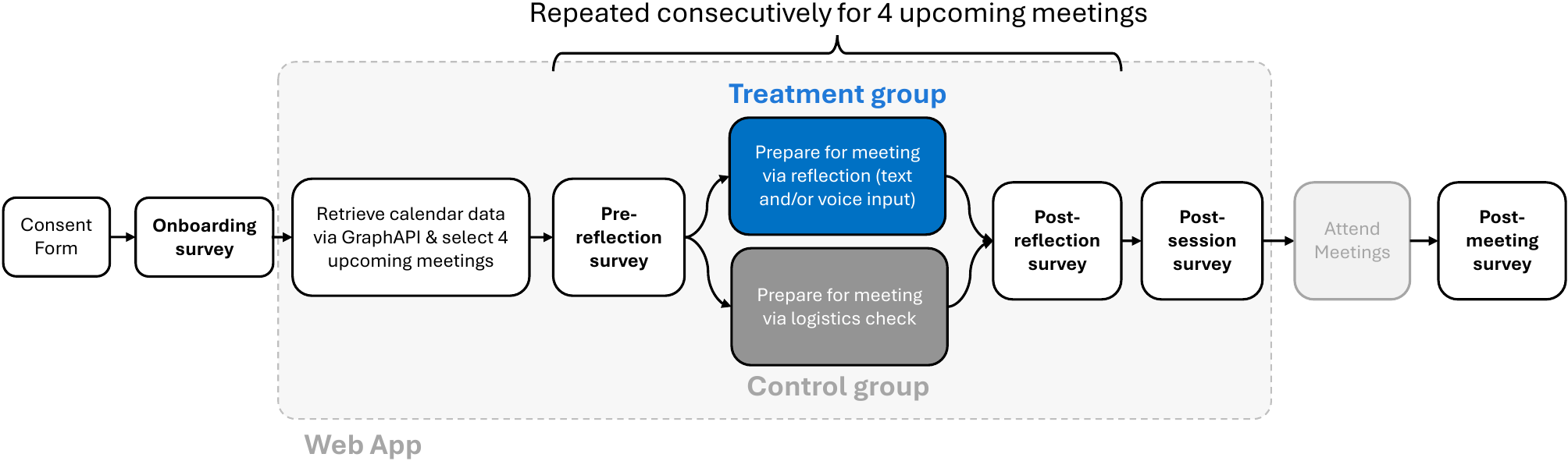}
  \caption{Participant flow of study procedure. Each participant completed conversational interactions for four upcoming meetings. Surveys were collected pre- and post-reflection, post-session, and post-meeting.}
  \Description{A left-to-right flowchart follows consent, onboarding, and meeting selection. Participants then complete a pre-reflection survey, either reflective conversation or a logistics check, and a post-reflection survey for each selected meeting. A post-session survey precedes meeting attendance and a later follow-up survey.}
  \label{fig:participant-flow}
\end{figure*}

\autoref{fig:participant-flow} summarizes the study procedure. After providing consent, participants completed an onboarding survey and were then emailed a link to a ``Meeting Check-In Assistant'' web application (so named to avoid biasing perceptions of the \mpatwo treatment condition). They logged in using their employee credentials, retrieved a personal access token to authorize API access to work calendar data, and were then randomly (and unbeknownst to them) assigned to the treatment or control condition. Participants were allocated to conditions using block randomization (block size = 4), which ensures approximately balanced sample sizes across treatment and control groups while maintaining randomness \cite{efird2011blocked}.

Participants in both conditions were presented with a list of their upcoming work meetings, and asked to choose four meetings in the following 1–2 weeks that are important, unfamiliar to them, and/or that they want to go well (e.g., ones they are organizing or in which they have a significant role). The system then consecutively guided participants through the same sequence for each meeting: pre-reflection survey, treatment or control interaction (see §\ref{methods_treatmentandcontrol} below), and post-reflection survey. After completing all four interactions with the assistant, participants completed a short post-session survey in the same interface, and continued with their workflow as normal. Before starting their interaction with the system for their first meeting, participants proceeded through a `First Run Experience' that guided them through all the system features, and the required surveys. 

Lastly, after the last selected meeting occurred, participants were emailed a link to complete a final post-meeting survey. For details of survey measures, see \S\ref{methods_surveymeasures} below.  

\subsubsection{Treatment and Control Conditions}\label{methods_treatmentandcontrol}

\begin{figure*}
    \centering
    \includegraphics[width=1\linewidth]{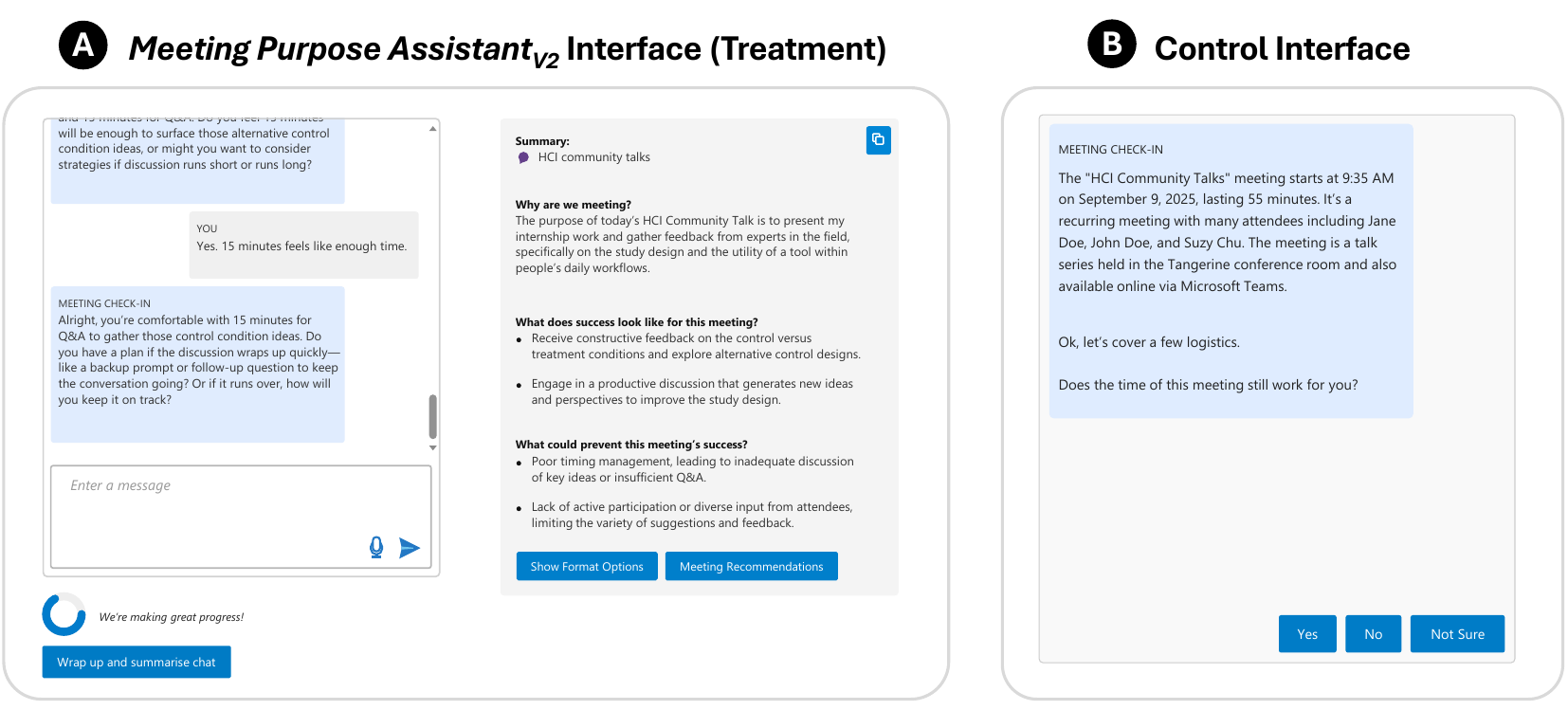}
    \caption{Study interfaces. (A) \textit{\mpatwo interface (treatment)}: see \autoref{fig:mpav2} for details on interface features. (B) \textit{Control interface:} the interface is designed as a conversation-like AI `meeting check-in' experience, in which an assistant asks about meeting logistics, one question at a time; predefined responses let users answer each question. At the end of the interaction, the assistant produces a summary of suggested next steps based on users' responses.}
    \Description{Side-by-side screenshots contrast the study conditions. The treatment interface combines open-ended conversation with a structured reflection summary. The control interface presents a meeting-logistics question with predefined yes, no, and not-sure response buttons.}
    \label{fig:controlvtreatment}
\end{figure*}

\autoref{fig:controlvtreatment} shows treatment and control interfaces side by side. For both conditions, the AI assistant summarized the retrieved details of the chosen meeting in the opening message of each interaction (title, date/time, length, description, and location).

\paragraph{Treatment}
In the treatment condition, the \mpatwo asked users to articulate the purpose and intended outcomes of the meeting, followed by reflection on potential uncertainties or challenges that may affect achieving these outcomes. The interaction is structured to ask only question in any given turn, encouraging focused responses while minimizing cognitive load. As noted in Section \ref{sec:DesigningMPA}, the \mpatwo does not propose solutions, generate agendas, or make decisions on the user’s behalf; instead, it scaffolds articulation and sensemaking by surfacing users’ own goals and concerns. The interaction concludes when the user elects to proceed to a summary, at which point the \mpatwo provides a brief recap and, if requested, succinct recommendations for follow-up actions to be taken after the study session.

To explore user preferences and potential impact of input modality on conversational reflection, we randomly varied input modality between speaking and typing within the treatment condition only. The first two meeting interactions were either \textit{speech-only} input or \textit{text-only} input, in a randomized order, followed by two interactions where participants could flexibly choose between speech or text input across turns. Speech input was transcribed into the input field automatically and treated equivalently to typed responses within the system (i.e., it was editable by users before sending). The conversational interfaces (see \autoref{fig:mpav2}) and prompts were otherwise identical across modalities, enabling us to examine how reflection unfolded independent of input method.

\paragraph{Control}
We opted for an active control, as it enabled us to evaluate subjective reflection outcomes via self-report in a comparable context across conditions. In the control condition, a substantially simplified version of the study interface functioned as a checklist for meeting logistics. This interface bypassed the \mpatwo multi-agent system entirely, and thus did not support conversational reflection. The interface looked similar to a chat interface, but only the AI could express information conversationally. To maintain consistency across participants' experience in the control condition, they could only select one of three boxes in response to a question asked by the AI (\textit{Yes}, \textit{No}, or \textit{Not Sure}). Questions included whether the time was still appropriate, if they expected the meeting to start on time, how they will attend (i.e., remotely or in-person), if the attendee list was accurate, and if their computer was prepared to screen-share if necessary (see Appendix \ref{app:control_questions} for full details). The interaction ended with a concise AI summary of the suggested next steps based on the responses. 

This design simulated a minimally plausible AI meeting-preparation checklist, reflecting the logistics-focused support of current AI meeting tools. Both conditions were self-paced, and the pre-reflection survey prompted all participants to consider their goal clarity and preparedness. Any additional time or effort in the treatment condition therefore reflects the \mpatwo's intended role (including Reflection Summaries and Recommendations) as a scaffold for reflection on meeting purpose. Our comparison thus tests whether AI-assisted conversational scaffolding elicits reflection that brief, logistics-focused AI support does not.

\subsection{Implementation of the \mpatwo as a Self-Service Experiment}
We implemented the overall system and participant flow to evaluate the \mpatwo within a larger scale self-service experiment, including:

\begin{itemize}
  \item Hosting the system as an employee-only website with standard workplace authentication.
  \item Developing and walking participants through a method to ingest their real work calendar and choose upcoming meetings. Work calendars were ingested via a personal access token for the Graph API that participants obtained via the Microsoft Graph Explorer \cite{microsoft_graph_explorer}.
  \item Automatically randomizing participants to treatment and control groups, and then sending them to the treatment or control UI for the core tasks.
  \item Running participants through four reflective interactions with pre- and post- reflection surveys, and a post-session survey embedded in the web application (see \autoref{fig:participant-flow}).
  \item For treatment participants, automatically randomizing the first two reflective interactions to require speech or text input only, followed by two interactions that allowed flexible input modality choice across turns. 
\end{itemize}

\subsection{Data Collection and Measures}\label{methods_measuresanddatacollection}
 We collected three complementary data sources: self-report surveys, conversational interaction logs, and system usage telemetry capturing how participants interacted with different features of the \mpatwo. Survey data were used to construct outcome measures and covariates for quantitative impact analysis, while conversational and telemetry data supported qualitative and descriptive analyses described in \S\ref{methods_dataanalysis}.
 
\subsubsection{Survey Data}\label{methods_surveymeasures}
As shown in Figure~\ref{fig:participant-flow}, participants completed several surveys across the study: 
\begin{enumerate}
    \item \textbf{Onboarding survey.} This captured current meeting preparation habits, meeting characteristics, and participant characteristics and demographics.
    
    \item \textbf{Pre-reflection survey.} Prior to each interaction, participants completed a brief three-item survey assessing (a) clarity of the meeting’s goals, (b) understanding of success criteria, and (c) perceived preparedness for the meeting, as a baseline.

    \item \textbf{Post-reflection survey.} Following each reflection, participants completed the same three-item survey assessing any changes. 
    \item \textbf{Post-session survey.} After completing all four interactions with the assistant, participants completed a short post-session survey capturing their overall experience using the system, including several open-ended questions.   

    \item \textbf{Post-meeting survey.} After the last selected meeting occurred, participants received a final follow-up survey asking about each meeting and, whether the assistant interaction influenced their behavior or the meeting, and overall behavioral changes, including several open-ended questions. 
\end{enumerate}

Full wording of all survey instruments (onboarding, pre/post-reflection, post-session, and post-meeting surveys) is provided in Appendix ~\ref{appendix:surveys}.

\subsubsection{Conversation Data}\label{methods_conversationdata}
For each treatment group interaction, we collected the full AI-participant conversation logs which capture how participants articulated meeting purpose, success criteria, and anticipated challenges in response to the AI’s questioning. They also provide a record of the AI’s prompts and follow-up questions, allowing analysis of how different forms of questioning shaped reflective responses under fixed content constraints. All transcripts were de-identified prior to analysis.

\subsubsection{System Usage Telemetry}\label{methods_telemetry}
We collected basic system-level telemetry capturing how participants engaged with different features of the \mpatwo. These measures were used descriptively to characterize usage patterns across meetings and participants, and to conduct an exploratory analysis of speech vs. text input modalities (Appendix \ref{app:modality}).  

\subsubsection{Outcome Measures} 
Using the survey data, our primary outcomes assessed meeting readiness, the intended target of the intervention. Additional outcomes explored participants’ interaction experiences, and downstream changes including perceived meeting effectiveness, preparatory actions, and intentions for future use.

\begin{enumerate}
    \item \textbf{Meeting Readiness (Primary Outcomes; Post-Reflection).} 
        These were (a) meeting goal clarity, (b) understanding of success criteria, and (c) preparedness, each measured via a six-point response scale (\textit{Not at all} to \textit{Extremely}) in the post-reflection surveys.  

     \item \textbf{Interaction Experience (Exploratory Outcomes; Post-Session)} 
        We also measured overall experiential outcomes in the post-session survey: perceived helpfulness (one item), changes in feelings and perspective about their meetings (one item each), reflection-support outcomes (measured via an adapted three-item \textit{Technology Reflection Scale} \cite{Loerakker2024-ol}), and perceived mental demand (one item). Feelings and perspective items assessed the magnitude rather than the direction of change, as reflection may productively surface concerns as well as reassurance. We examine the nature and direction of these changes qualitatively (\S\ref{sec:thematicanalysis}).

     \item \textbf{Downstream Changes (Exploratory Outcomes; Post-Meeting).} 
        We measured potential downstream impact via post-meeting surveys, focusing on behavioral change: \textit{perceived influence on meeting's effectiveness} (one item, measured for each meeting), and which concrete \textit{actions} participants reported taking, if any, for each meeting as a result of the interaction (e.g., adding  agenda, restructuring meeting, or preparing materials), which we counted. We also measured whether participants generally reflected and prepared more for their meetings (one item each), and whether they would use the assistant in the future (one item). The latter three questions included a \textit{Not sure}/\textit{Maybe} option, which we conservatively coded as `no', and binarized the outcomes.   
\end{enumerate}

\subsubsection{Covariates}\label{sec:covars}
We included several covariates in our analyses (measured before randomization) to increase statistical power and account for individual differences in work context, cognitive traits, and meeting characteristics that may influence meeting preparation and reflection:

\begin{itemize}
    \item \textit{Manager status:} whether the participant is a manager or individual contributor. 
    \item \textit{Job Level}: participants’ seniority level at work from early career to above principal (recoded numerically).
    \item \textit{Work demands score:} average across four items adapted from the core ‘demands at work’ domain in the Copenhagen Psychosocial Questionnaire, covering both quantitative demands and work pace \cite{burr2019third}. Items were adapted to be phrased in terms of frequency over the previous 3 months.
    \item \textit{(Lack of) pre-meditation}: the four-item sub-scale from the short UPPS-P trait impulsivity scale \cite{cyders2014examination}. Items were rated on a 4-point scale from 1 (strongly disagree) to 4 (strongly agree), reverse-coded, and averaged such that higher scores indicate greater \textit{lack of} premeditation.
    \item \textit{Need for Cognition:} six-item short version of the Need for Cognition Scale (adapted by \cite{lins2020very}) measuring participants’ tendency to engage in and enjoy effortful thinking. Items were rated on a 5-point Likert scale from 1 (extremely uncharacteristic of me) to 5 (extremely characteristic of me), and averaged.
    \item \textit{Meeting characteristics:} From the calendar data associated with each meeting, we included scheduled meeting duration and attendee count (standardized).
\end{itemize}

\subsection{Data Analysis}\label{methods_dataanalysis}
We employed a mixed-methods analytical approach combining (1) quantitative analysis to evaluate interface interactions and intervention impact, (2) content analysis of coded human-AI conversation logs to understand potential mechanisms, and (3) thematic analysis of participants' open-ended survey responses to interpret their experiences and contextualize observed quantitative patterns. 

\subsubsection{Analysis of Interface Interactions}\label{methods_interactionanalysis}

\paragraph{Telemetry Analysis}
We summarized interaction telemetry by condition using user-turn counts and interaction duration. We treat missing values as zero for these descriptives. For the \mpatwo, we also examined mean words per user turn and total user words per interaction, as well as whether conversations covered the three main intervention aspects: goals, success criteria, and anticipated challenges. We also describe interactions with the \mpatwo summary and recommendation features (Appendix \ref{app:summaryinteractions}), and conducted an exploratory within-person comparison of reflections with speech- and text-only input (Appendix \ref{app:modality}).

\subsubsection{Quantitative Impact Analysis}\label{methods_quantitativeanalysis}
Quantitative impact analyses were conducted in two ways. First, our primary analysis takes an \textit{intention-to-treat} (ITT) approach that includes all participant data after randomization, regardless of non-compliance \cite{hollis_what_1999}. This approach estimates the effect of \textit{offering} the intervention, including imperfect engagement, and is therefore a more realistic impact estimate for field deployment. Because some randomized participants did not engage with the assistants or complete all surveys, we conducted multiple-imputation (MI) analyses to address this missing data across outcomes and covariates. The imputed data analyses are treated as the primary inferential results throughout. Second, as sensitivity analyses and for comparability with prior work, we also performed complete-case analyses using all available data for each outcome. We report these in the main text where they diverge from the primary analyses, and full results in the Appendix.   

\paragraph{Multiple Imputation.} For our primary outcomes, 22\% of meeting-level data was missing; for post-meeting outcomes, missingness ranged 34-43\%; and for predictors, it ranged 7-17\%. In a logistic regression predicting missingness, neither treatment nor any other included variable predicted missingness in the primary or post-meeting outcomes (see Appendix \ref{app:missingness}), though wide confidence intervals mean we cannot rule this out. As Missing at Random cannot be verified, we assumed it conditional on the variables in the imputation model, and report complete-case analyses as sensitivity checks. 

We performed MI using the \texttt{mice} package in R \cite{buuren_mice_2011}, and adhered to recommendations by \citet{wijesuriya_multiple_2025}. See Appendix \ref{app:missingness} for further imputation details. We pooled results across imputations using Rubin's rules and conducted statistical inference using Wald t-tests on the regression coefficients. For all analyses, we report the coefficients, 95\% confidence intervals and p-values. For visualization purposes only, we plot the raw (non-imputed) data. 

\paragraph{Meeting Readiness (Post-Reflection).}
We analyzed post-reflection ratings using mixed-effects linear regression, with a random intercept for participant to account for the four meetings per participant. We modeled each post-reflection rating as a function of treatment arm, controlling for the corresponding pre-reflection score, and participant- and meeting- level covariates as per §\ref{sec:covars}.

\paragraph{Interaction Experience (Post-Session).}
Post-session outcomes included a single set of ratings per participant, analyzed using standard linear regression, including treatment arm as the primary predictor and controlling for the set of participant-level covariates in §\ref{sec:covars}.

\paragraph{Downstream Changes (Post-Meeting).}
Post-meeting data included both meeting-level and participant-level outcomes. For meeting effectiveness, we fit a mixed-effects linear regression with a random intercept for participant. For the count of actions participants took as a result of the interaction (\textit{action count}), we fit a mixed-effects Poisson regression, with a random intercept for participant. For both models, we included treatment arm as the primary predictor and controlled for the standard set of participant- and meeting- level covariates in §\ref{sec:covars}, as well as pre-reflection preparedness as an additional baseline measure. For the three participant-level binary outcomes (e.g., whether participants reflected or prepared more overall), we used standard logistic regression, included treatment arm as the primary predictor, and controlled for the participant-level covariates in §\ref{sec:covars}.

\paragraph{Multiple Comparison Correction.} We accounted for multiple hypothesis testing within the set of primary meeting readiness outcomes (goal clarity, understanding of success criteria, and preparedness) using false discovery rate (FDR) correction \cite{Benjamini1995-iu}. All other outcomes are treated as secondary and are reported with uncorrected p-values.

\subsubsection{Content Analysis of Conversation Logs}\label{sec:methods_contentanalysis}

We adopted a two-fold approach to evaluate how the MPA scaffolded prospective reflection. First, we analyzed participant responses as reflective uptake of this scaffolding, coding each response for depth of reflection using an adaptation of \citet{Fleck2010-wj}'s framework. Second, we analyze system behavior by coding the MPA's AI-generated questions according to (1) their cognitive focus; (2) their interrogative form; (3) framing openness; and (4) provision of candidate answers for participants to ratify---see below for details. We did not conduct a sequential analysis of conversational turns (see Limitations in \S\ref{sec:limitations}). 

We first created a stratified sample of 144 MPA system messages and corresponding participant responses (10\% of the full dataset), balanced across early, middle, and late stages of the conversation. We excluded the final system message in each conversation, which typically served wrap-up or procedural functions, and included only MPA messages containing an explicit question, ensuring analytic focus on reflective prompting. This sample was independently coded by human annotators using each respective codebook (details below). Disagreements were reviewed to produce a final reference sample, which was used to validate an LLM coding pass on the full dataset.     

We then coded the full dataset of conversations using \texttt{gpt-5.5\_2026-04-24} operating at High Reasoning. To mitigate against model non-determinism, five independent coding passes were conducted for each observation, and the modal label was used as the final assignment; any ties were flagged for human adjudication. We assessed coding performance against the human-coded reference sample using percentage agreement, Krippendorff’s alpha, and category-level precision, recall, and F1 scores. After excluding the last MPA message from each session (208 messages) and MPA messages without explicit questions (10 messages), we coded 1,437 message-response pairs across the full dataset. 

\paragraph{Coding of Participant Responses}
Participant responses were coded according to \citet{Fleck2010-wj}'s framework of reflection depth: 

\begin{enumerate}
    \item \textit{R0 (Description):} Non-reflective statements about events without elaboration or reasoning.
    \item \textit{R1 (Reflective Description):} Descriptions including goals, intent, or justification, but without exploring implications or alternatives.
    \item \textit{R2 (Dialogic Reflection):} Exploration of relationships, consequences, or multiple possible outcomes through causal or conditional reasoning.
    \item \textit{R3 (Transformative Reflection):} Commitment to changing approach, structure, or practice based on recognition that current methods are insufficient.
    \item \textit{R4 (Critical Reflection):} Consideration of broader social, ethical, or politico-cultural contexts.
\end{enumerate}

We adapted the definitions to our MPA context, and intentionally excluded R4, as the MPA was not designed to elicit this level of reflection. The human-coded reference set included R0 ($n=34$), R1 ($n=92$), R2 ($n=16$), and R3 ($n=2$). 

The system prompt for the LLM defined the four levels (R0–R3), provided contrastive AI-generated examples and explicit boundary rules, and instructed assigning the highest level supported by the participant’s response without importing reasoning from the AI’s question. Particular attention was given to distinguishing surface descriptions (R0) from concrete goals, challenges, uncertainties, and intentions (R1), and to distinguishing these from the examination of consequences or alternatives (R2) and reflection-driven changes in understanding or practice (R3; see Supplementary Material for the full prompt). The LLM received the MPA question and participant response. The LLM-based coding achieved 72\% accuracy (104/144 agreements) with human annotators, with Krippendorff’s $\alpha$ = .62 (moderate agreement). The primary pattern of disagreement was confusion between R0 and R1, reflecting the difficulty of distinguishing purely factual descriptions from those that include minimal justification or goals (\autoref{tab:llm-human-coding-agreement}).

\paragraph{Coding of MPA Questions: Cognitive Focus}
We operationalized cognitive focus via Paul and Elder's `Elements of Thought' framework \cite{paul2019miniature}. We adapted six relevant question categories, asking about: 

\begin{enumerate}
    \item \textit{Goals/Purposes}: meeting objectives or desired outcomes.
    \item \textit{Assumptions}: underlying beliefs or taken-for-granted ideas.
    \item \textit{Implications/Consequences}: potential effects or downstream impacts.
    \item \textit{Inferences/Conclusions}: judgments or decisions to be made.
    \item \textit{Information/Data}: facts, evidence, or logistical details.
    \item \textit{Viewpoints/Perspectives}: different stakeholder perspectives.
\end{enumerate}

Each question was assigned one primary element, reflecting the dominant type of reasoning the question aimed to elicit. Coding focused on the \textit{intent} of the question, not its surface phrasing. Ambiguous cases were resolved by selecting the most salient element based on the framework's definitions. For the 144-row human-coded sample, the resulting code distribution was: Goals/Purposes (n = 65), Information/Data (n = 29), Viewpoints/Perspectives (n = 15), Assumptions (n = 15), Inferences/Conclusions (n = 15), and Implications/Consequences (n = 5). 

The system prompt for the LLM classification defined the six categories (adapted to the MPA context), AI-generated positive and negative examples, and boundary rules, instructing the LLM to classify each MPA question by its primary cognitive operation and answer target and return one label (see Supplementary Material for the full prompt). The model received only the MPA question text as input. LLM coding achieved 80\% agreement (115/144) with human annotators, with Krippendorff's $\alpha$ = 0.72 (substantial agreement; \autoref{tab:llm-human-coding-agreement}). 

\paragraph{Coding of MPA Questions: Interrogative Form, Framing Openness, Candidate Answer Provision} 

Conversation Analysis examines interaction as sequentially organized, with each turn shaping the possibilities and normative expectations for what may appropriately follow \cite{Sacks1974a,Schegloff2007}. Within this approach, questions are action-forming turns whose design helps establish what counts as a relevant and fitted next response \cite{Stivers2010a,Hayano2012}. Question design can project a particular response format \cite{Raymond2003}, display how much the questioner claims already to know or understand \cite{Heritage2012b}, and supply candidate answers or understandings for the recipient to ratify, revise, or reject \cite{Pomerantz1988}.

We operationalized these interactional resources by coding the structural design of the MPA's AI-generated questions along three complementary dimensions: the response format projected by the question, the degree of interpretive agency retained by the participant rather than assumed by the AI, and the extent to which answer material supplied within the question constrains the available answer space (examples are provided in Tables \ref{tab:interrogative_form_examples}-\ref{tab:candidate_answer_examples}). Distinguishing these dimensions is important for reflective AI because questions addressing the same cognitive topic may allocate very different amounts of interpretive and generative work to the participant.

\textit{Interrogative form} captures how a question grammatically structures the expected response, distinguishing open-wh (i.e., `what', `why', `how', etc. questions), polar yes/no, closed forced-choice (e.g., `Is it X or Y?'), and open forced-choice (e.g., `Is it X, Y, or something else?'). For the 144-row human reference set, the distribution was open-wh ($n=89$), polar yes/no ($n=36$), closed forced-choice ($n=18$), and open forced-choice ($n=1$).

\textit{Framing openness} captures how much interpretation the AI imposes on the participant’s situation: \textit{open} questions introduce no substantive framing; \textit{participant-frame echoing} questions restate framing from the immediately preceding participant turn; and \textit{characterising} questions introduce at least one interpretation. The human-coded reference set included: participant-frame echoing ($n=99$), open ($n=24$), and characterising ($n=21$).

\textit{Candidate answer provision} captures how strongly the question supplies answer material, distinguishing no candidate answer, non-exhaustive exemplars, and a specific answer or menu for ratification. The human-coded reference set included: no candidate answer ($n=87$), a specific candidate answer ($n=39$), and exemplars ($n=18$)

The three dimensions were evaluated by the LLM in a single call. The system prompt defined the codes for the three dimensions, decision rules, boundary cases, and examples, and required structured labels for all three dimensions (see Supplementary Material for system prompt). The LLM received the target MPA question and, for \textit{framing openness} provenance only, the immediately preceding participant response; it did not receive the participant’s response to the target question.  Agreement with the human reference was 90\% for \textit{interrogative form} (129/144; Krippendorff’s $\alpha=.82$), 76\% for \textit{framing openness} (109/144; $\alpha=.50$), and 77\% for \textit{candidate answer provision} (111/144; $\alpha=.58$; \autoref{tab:llm-human-coding-agreement}).

\begin{table*}[htbp]
\centering
\footnotesize
\begin{tabularx}{\textwidth}{@{}
  >{\raggedright\arraybackslash}p{2.2cm}
  c
  c
  >{\raggedright\arraybackslash}X
  ccc
@{}}
\hline
\makecell[l]{\textbf{Dimension}} & \makecell[l]{\textbf{Agreement}} & \textbf{Krippendorff's $\alpha$} & \textbf{Category} & \textbf{Precision} & \textbf{Recall} & \textbf{F1} \\
\hline
\makecell[l]{Questions' cognitive\\focus} &
\makecell[c]{79.9\%\\(115/144)} &
0.72 &
\texttt{Assumptions} & 0.59 & 0.67 & 0.63 \\
& & & \texttt{Goals/Purposes} & 0.95 & 0.95 & 0.95 \\
& & & \texttt{Implications/Consequences} & 0.24 & 0.80 & 0.36 \\
& & & \texttt{Inferences/Conclusions} & 0.83 & 0.33 & 0.48 \\
& & & \texttt{Information/Data} & 0.87 & 0.93 & 0.90 \\
& & & \texttt{Viewpoints/Perspectives} & 0.88 & 0.47 & 0.61 \\
\hline
\makecell[l]{Questions' interrogative\\form} & \makecell[c]{89.6\%\\{(129/144)}} & 0.82 & \texttt{open\_wh} & 1.00 & 0.89 & 0.94 \\
& & & \texttt{polar\_yesno} & 0.89 & 0.89 & 0.89 \\
& & & \texttt{forced\_choice\_closed} & 0.67 & 1.00 & 0.80 \\
& & & \texttt{forced\_choice\_open} & - & - & - \\
\hline
\makecell[l]{Questions' framing\\openness} & \makecell[c]{75.7\%\\{(109/144)}} & 0.50 & \texttt{open} & 0.95 & 0.88 & 0.91 \\
& & & \texttt{echoes\_participant\_frame} & 0.84 & 0.82 & 0.83 \\
& & & \texttt{characterising} & 0.28 & 0.33 & 0.30 \\
\hline
\makecell[l]{Questions' candidate\\answer provision} & \makecell[c]{77.1\%\\{(111/144])}} & 0.58 & \texttt{no} & 0.83 & 0.86 & 0.85 \\
& & & \texttt{exemplars} & 0.58 & 0.61 & 0.59 \\
& & & \texttt{yes} & 0.71 & 0.64 & 0.68 \\
\hline
\makecell[l]{Responses' reflection\\depth} & \makecell[c]{72.2\%\\{(104/144)}} & 0.62 & \texttt{R0} & 0.58 & 0.85 & 0.69 \\
& & & \texttt{R1} & 0.82 & 0.73 & 0.77 \\
& & & \texttt{R2} & 0.60 & 0.38 & 0.46 \\
& & & \texttt{R3} & 1.00 & 1.00 & 1.00 \\
\hline
\end{tabularx}
\caption{Agreement and category-level classification performance of the LLM-based coding against the 144-row human-coded reference set.}
\label{tab:llm-human-coding-agreement}
\end{table*}

\paragraph{Statistical Analysis}
We fit cumulative link mixed models (CLMMs) to examine associations at the turn-level between MPA question-design characteristics and the ordinal reflection-depth outcome (R0--R3). We fit separate models for cognitive focus category, interrogative form, framing openness, and candidate-answer provision. All models used a cumulative logit link with flexible thresholds and included random intercepts for participant and meeting to account for the nested responses at the turn level. Models adjusted for turn order, pre-reflection preparedness, and the set of covariates in §\ref{sec:covars}. Additionally, response length poses an interpretive challenge for reflection-depth ratings. Longer responses may receive higher ratings because verbosity is mistaken for depth, a concern reinforced by documented verbosity bias in LLM judges \cite{zheng_judging_2023}. However, elaboration may also be a mechanism through which questions support deeper reflection, making response length a potential mediator rather than a source of bias. We therefore estimated each model with and without response word count to examine how associations changed when conditioning on length. These specifications do not distinguish rating bias from mediation; we discuss their complementary interpretations in \S\ref{sec:conv_analysis}.

\subsubsection{Thematic Analysis of Open-Text Responses} \label{sec:methods_qualitativeanalysis}

We conducted a reflexive thematic analysis of open-text responses from the post-session and post-meeting surveys, with 52 treatment and 62 control participants providing 541 and 336 substantive responses, respectively. Our analysis focused on participants’ experiences with the \mpatwo in the treatment group. Responses addressed participants’ feelings and perspectives, meeting attendance and effectiveness, use of the reflection summary, and contextual factors. 

Following \citet{Braun2006-sn}, the analysis involved iterative familiarization, open coding, code refinement, and theme development. We combined three analytic activities: initial coding of treatment responses, within-person case analysis of 38 treatment participants who provided three or more substantive responses, and cross-case comparison. Within-person comparisons helped identify how participants’ accounts varied across meeting contexts, while cross-case comparisons informed broader patterns. After coding the treatment responses, we conducted a supplementary coding pass over the control group responses to contextualize the treatment-group findings. Codes were generated primarily inductively, capturing participants’ evaluations, cognitive and emotional responses, and contextual features, and were refined through research-team discussions. 

Researchers employed in the organization being studied brought experiences of meetings and preparation practices, alongside assumptions about meeting effectiveness, to the analysis. Their research roles could offer different perspectives from those of participants in other divisions. Team discussions provided opportunities to examine these assumptions, consider alternative interpretations, and reflect on how researchers’ experiences shaped the analysis. 
\section{Findings} 
We first describe how participants interacted with the \mpatwo and control interface. We then report the quantitative impact of the \mpatwo on (1) primary meeting-readiness outcomes, measured post-reflection, (2) overall interaction experience, measured post-session and (3) downstream changes, measured post-meeting. Next, we present findings from content analysis of human-AI conversations, examining relationships between AI-generated question features and participants' depth of reflection. Finally, we present a qualitative analysis of open-text survey responses characterizing the cognitive and affective experience of AI-assisted reflection, the conditions shaping its value, and the barriers to downstream impact. 

\subsection{Reflection Uptake and Interactions}\label{sec:findings_interactions}

\begin{figure*}
    \centering
    \includegraphics[width=1\linewidth]{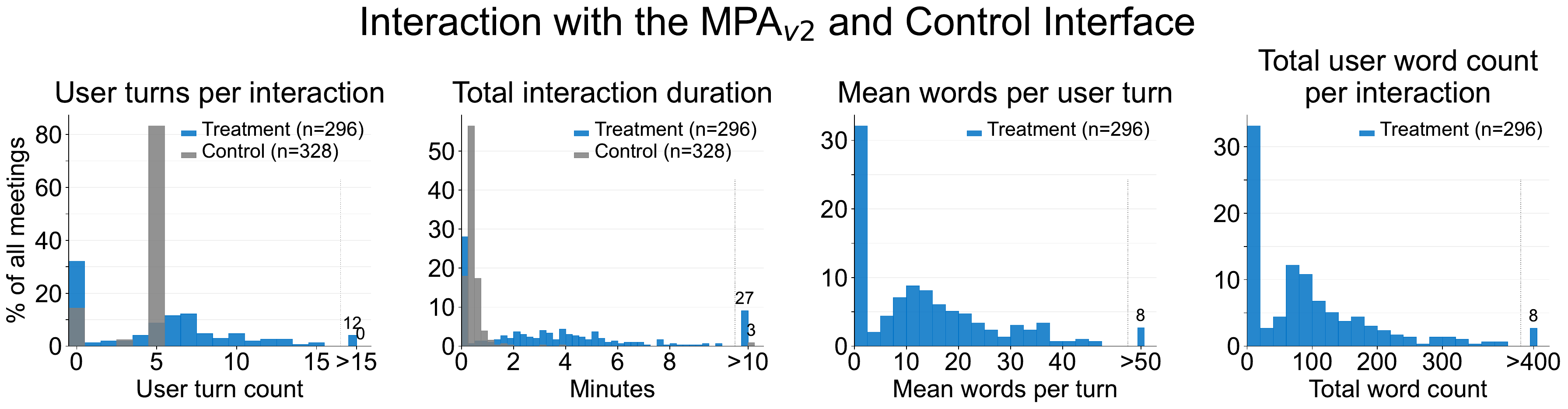}
    \caption{Interaction with the \mpatwo and control interfaces. Distributions of user-turn count, observed interaction duration, mean words per user turn, and total user words per interaction. Word-count measures are shown for \mpatwo only. Bars represent percentages of all meetings within each condition; missing values are plotted as zero. Separated rightmost bins pool values above the displayed thresholds, with labels indicating meeting counts.}
    \Description{Four histograms show conversation turns, interaction duration, words per turn, and total words. Treatment interactions vary more widely in length and duration than control interactions. Treatment word counts are right-skewed, with a small number of much longer responses. Zero-valued bins include missing interactions.}
    \label{fig:results_interactionhistograms}
\end{figure*}

\begin{figure*}
    \centering
    \includegraphics[width=0.9\linewidth]{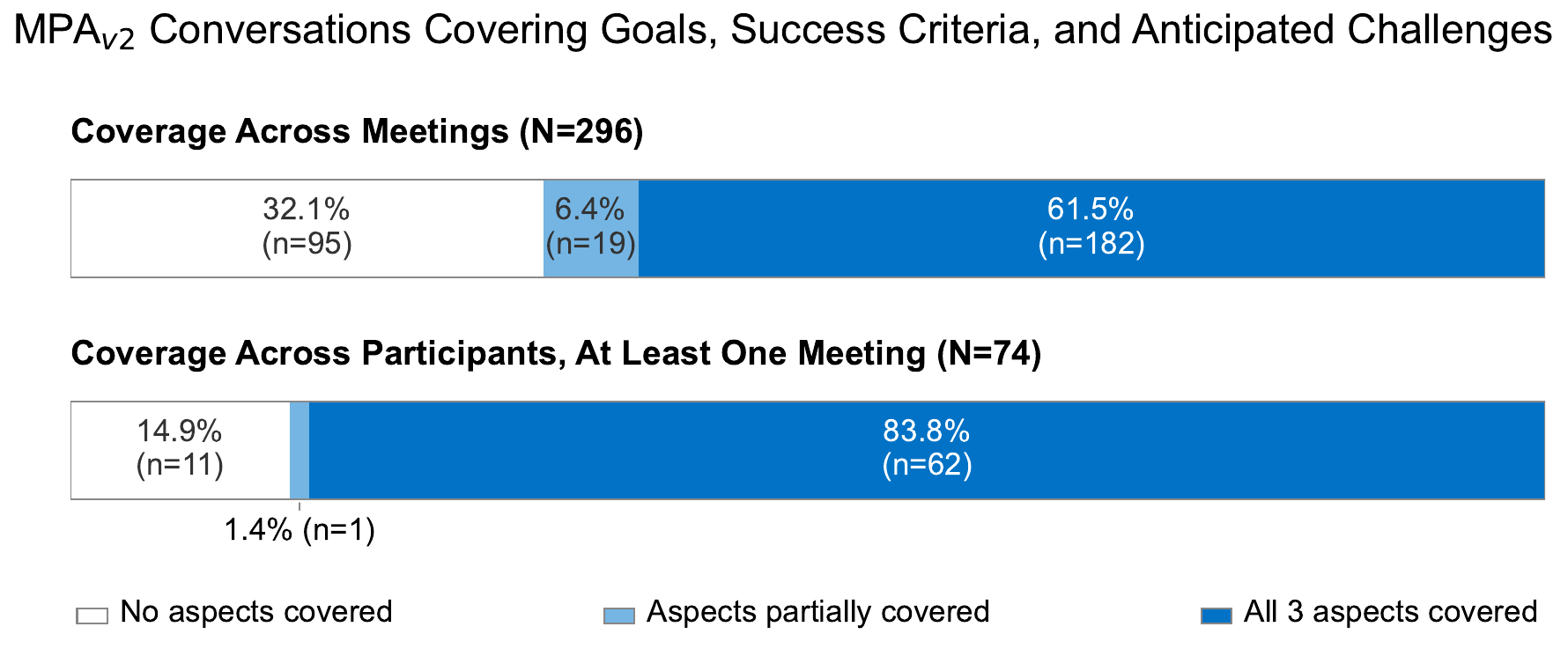}
    \caption{Extent of reflective interactions with the \mpatwo covering meeting goals, success criteria, and anticipated challenges across treatment meetings (N=296) and participants (N=74). Coverage indicates sufficient information provided by the participant about the three aspects, as identified by the Observer Agent and captured in the Reflection Summary: \textit{none}, \textit{partial} (one or two aspects), or \textit{full} (all three). Participant coverage counts at least one meeting with partial or full coverage, respectively. `None' includes missing interactions and those not covering any of the three aspects.}
    \Description{Two horizontal stacked bars show whether conversations covered none, some, or all of the intended reflection topics. Full coverage accounts for most treatment meetings, and a larger majority of participants achieved full coverage in at least one meeting.}
    \label{fig:results_mpacoverage}
\end{figure*}

We first report how participants interacted with the \mpatwo and control interface, providing context for the impact analyses that follow. \mpatwo interactions had a median of 5 user turns and a duration of 3 minutes, albeit the distributions were right-skewed, with some conversations encompassing more than 15 turns and taking more than 10 minutes. Participants wrote a median of 11 words per turn, contributing a median of 74 words in total per interaction, although again with a long tail (\autoref{fig:results_interactionhistograms}). Their conversations covered all three intended aspects of the intervention---goals, success criteria, and anticipated challenges---for 62\% of meetings, and 84\% of participants had at least one meeting covering all three aspects (\autoref{fig:results_mpacoverage}). Control interactions were concentrated around five user turns (with a fixed set of response options) and durations below one minute, consistent with their more constrained design. Overall, \mpatwo reflections were typically brief but varied widely in length, whereas control interactions were consistently short and constrained, despite being similarly self-paced. Section \ref{sec:conv_analysis} examines the reflective depth of participants' responses to the \mpatwo. 

See Appendix \ref{app:summaryinteractions} for interactions with summary reformatting and recommendations, and Appendix \ref{app:modality} for an exploratory comparison of speech vs. text input for reflection (limited by technical issues), alongside participants' qualitative accounts of each input modality.

\subsection{Quantitative Impact}
Unless otherwise noted, we report \textit{intention-to-treat} (ITT) estimates for the full sample based on the imputed data. Complete-case analyses are reported in Appendix \ref{app:cc_results} and are discussed here only where they differ meaningfully from the imputed data findings.

\subsubsection{Meeting Readiness: Post-Reflection Surveys}\label{sec:findings-immediate}
\begin{figure}
    \centering
    \includegraphics[width=1\linewidth]{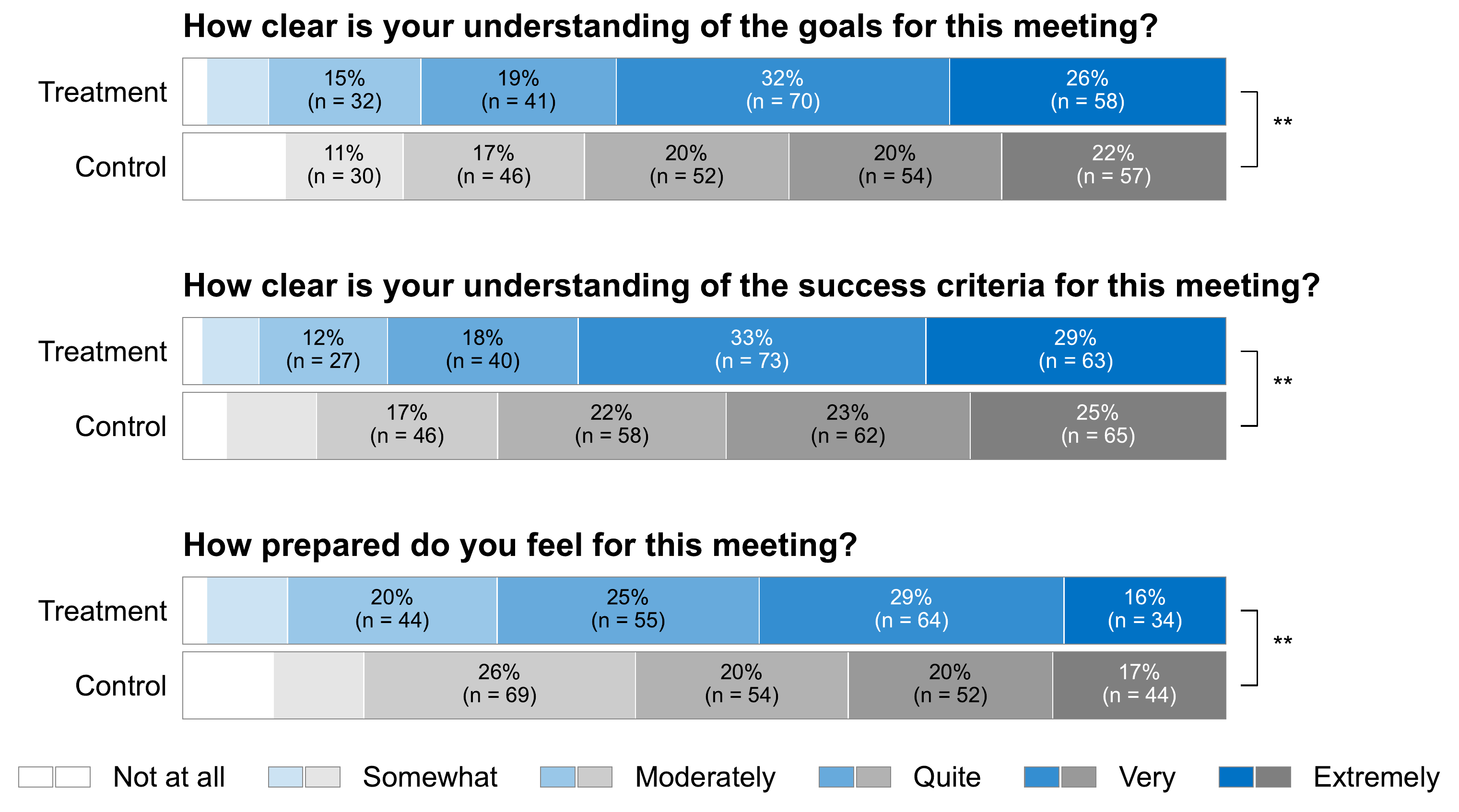}
    \caption{Post-interaction ratings of meeting goal clarity, success criteria clarity, and preparedness by condition. Stacked segments show observed response percentages; labels report percentages and counts. Brackets indicate ITT treatment effects from multiple imputation analyses (**p < .01).}
    \Description{Three pairs of horizontal stacked bars compare treatment and control ratings of goal clarity, success-criteria clarity, and preparedness. Responses progress from lower to higher ratings from left to right. Treatment ratings tend to be higher, with statistically significant adjusted differences across all three outcomes.}
    \label{fig:results_postreflection}
\end{figure}

For our primary outcomes, participants in the treatment condition reported significantly higher goal clarity (\(b = 0.39,\ 95\%\,\mathrm{CI}\ [0.16, 0.61],\ p_{\mathrm{FDR}} = .002,\ d_{\mathrm{adj}} = 0.25\)), understanding of success criteria (\(b = 0.30,\ 95\%\,\mathrm{CI}\ [0.11, 0.49],\ p_{\mathrm{FDR}} = .002,\ d_{\mathrm{adj}} = 0.21\)), and meeting preparedness (\(b = 0.39,\ 95\%\,\mathrm{CI}\ [0.14, 0.63],\ p_{\mathrm{FDR}} = .002,\ d_{\mathrm{adj}} = 0.27\))\footnote{Adjusted standardized effect sizes (Cohen's \(d_{\mathrm{adj}}\)) were calculated by dividing each adjusted treatment coefficient by the pooled within-group baseline SD within each imputed dataset, then averaging across 40 imputations.} than those in the control condition, controlling for pre-reflection scores and other participant- and meeting-level covariates (\autoref{fig:results_postreflection}). Thus, interacting with the \mpatwo improved participants' immediate sensemaking of meeting purpose and readiness for upcoming meetings. Section \ref{sec:conv_analysis} explores which features of AI-generated questions in the \mpatwo contributed to greater reflection among treatment participants.

\subsubsection{Interaction Experience: Post-Session Surveys}\label{sec:findings-postsession} 

\begin{figure}
    \centering
    \quantfigure{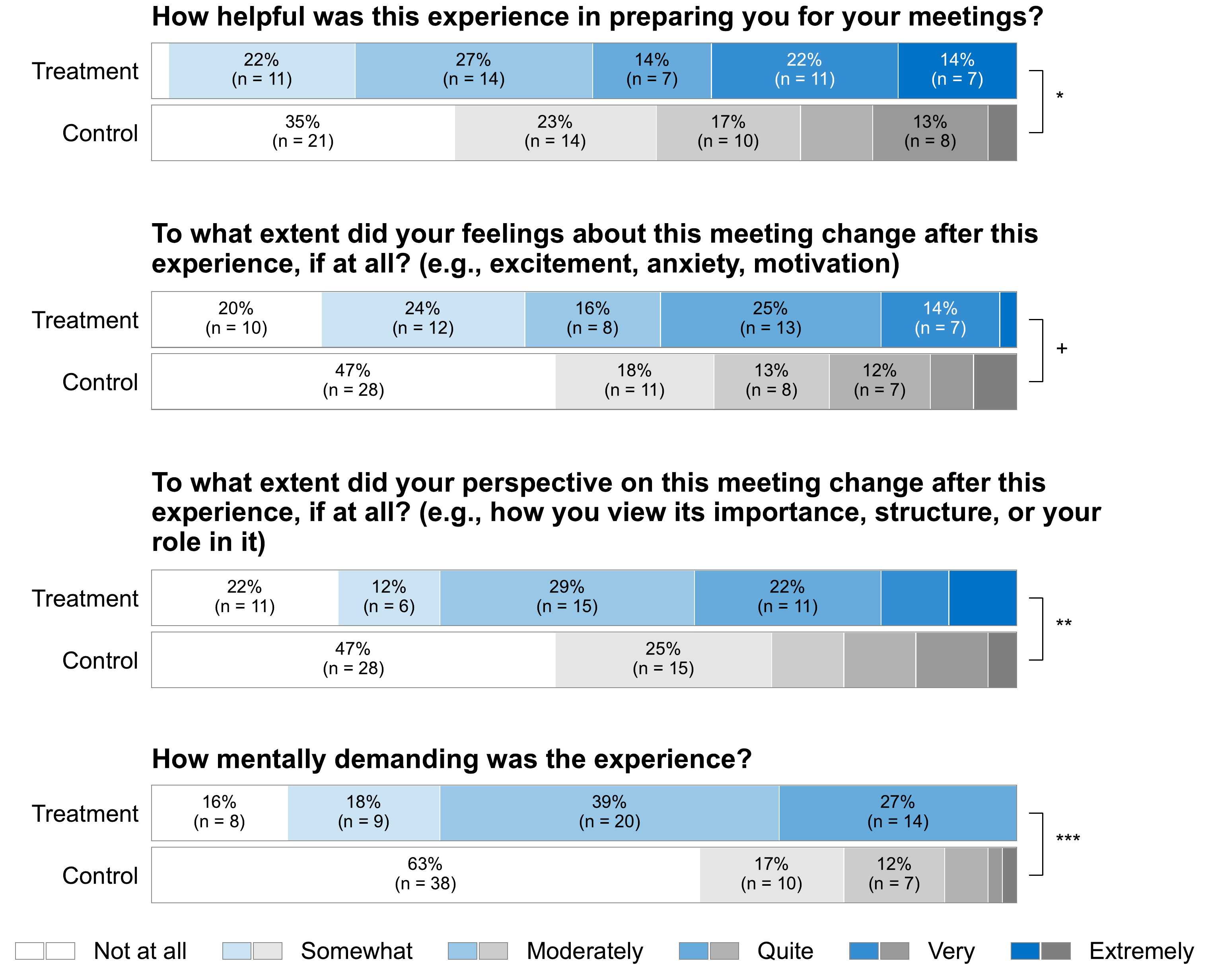}
    \caption{Post-session ratings of helpfulness, changes in feelings and perspective, and mental demand (participant-level responses). Labels show observed percentages and counts. Brackets indicate ITT treatment effects from multiple imputation analyses (+$p < .10$; *p < .05; **p < .01; ***p < .001). These secondary-outcome tests are uncorrected for multiple comparisons.}
    \Description{Four pairs of horizontal stacked bars compare helpfulness, changes in feelings, changes in perspective, and mental demand. Treatment participants report higher ratings across these measures. Adjusted differences are statistically significant for helpfulness, perspective change, and mental demand, but not for changes in feelings.}
    \label{fig:results_postsessionoutcomes}
\end{figure}

This pattern of positive intervention effects extended to participants’ overall perceptions of the interaction, measured after all four reflections (\autoref{fig:results_postsessionoutcomes}).

\paragraph{Overall Helpfulness}  Participants in the treatment condition rated the experience as significantly more helpful than those in the control condition (\(b = 0.72,\ 95\%\,\mathrm{CI}\ [0.06, 1.37],\ p = .033\)), suggesting that the reflective interaction of the \mpatwo provided value beyond brief, logistics-focused AI support or merely taking time to think about upcoming meetings without structured support.

\paragraph{Changes in Feelings and Perspectives} The \mpatwo interaction also prompted greater change in how participants viewed their meetings more broadly. Participants in the treatment condition reported greater perspective change about their meetings, relative to the control participants (\(b = 1.00,\ 95\%\,\mathrm{CI}\ [0.38, 1.62],\ p \mathrel{=} .002\)). They also reported increased affective change but this was not statistically significant in the imputed data analysis (\(b = 0.59,\ 95\%\,\mathrm{CI}\ [-0.05, 1.23],\ p = .068\)). The complete-case analysis was statistically significant ($b = 0.81$, $95\%\,\mathrm{CI}\ [0.21, 1.41]$, $p = .008$), so this finding was sensitive to the handling of missing data. Because these items measured the extent rather than the valence of change, they do not establish that changes were uniformly positive. Participants' accounts (§\ref{sec:thematicanalysis}) suggest that most described shifts toward confidence and clarity, while some reported heightened pressure or doubt.

\begin{figure}
    \centering
    \quantfigure{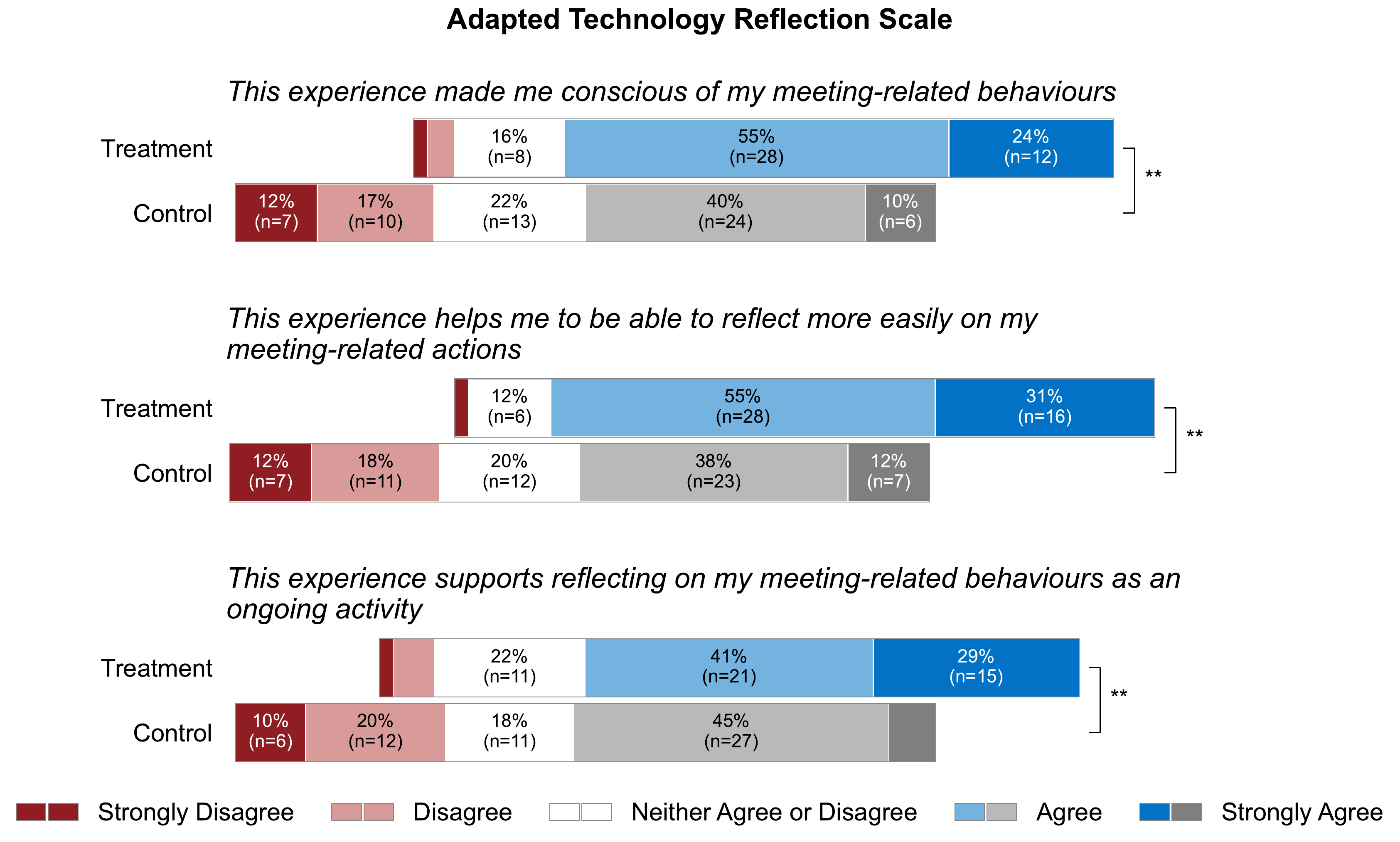}
    \caption{Responses to the Adapted Technology Reflection Scale items assessing awareness of meeting-related behaviours, ease of reflection, and support for ongoing reflection (participant-level responses). Diverging stacked bars show observed agreement distributions; labels report percentages and counts. Brackets indicate ITT treatment effects from multiple imputation analyses (** $p < .01$). These secondary-outcome tests are uncorrected for multiple comparisons.
}
    \Description{Three pairs of diverging stacked bars compare agreement with statements about awareness of meeting-related behaviours, ease of reflection, and ongoing reflection. Disagreement extends left and agreement right. Treatment participants show stronger agreement across all three statements, with statistically significant adjusted differences.}
    \label{fig:results_techreflectionscale}
\end{figure}

\begingroup
\setlength{\emergencystretch}{2em}
\paragraph{Adapted Technology Reflection Scale} Consistent treatment effects also emerged in the adapted Technology Reflection Scale \cite{Loerakker2024-ol}. Relative to the control group, treatment participants reported that the intervention increased awareness of their meeting-related behaviors (\(b = 0.66\), \(95\%\,\mathrm{CI}\ [0.20, 1.11]\), \(p \mathrel{=} .005\)), allowed for greater ease of reflection on meeting-related behaviors (\(b = 0.69\), \(95\%\,\mathrm{CI}\ [0.25, 1.13]\), \(p \mathrel{=} .003\)) and provided stronger support for ongoing reflection on meeting-related behaviors (\(b = 0.58\), \(95\%\,\mathrm{CI}\ [0.15, 1.02]\), \(p \mathrel{=} .010\); \autoref{fig:results_techreflectionscale}). Together, these results indicate that the \mpatwo scaffolded meeting-related reflective processes beyond surface-level planning, supporting deeper engagement with how participants approach meetings (see also §\ref{sec:conv_analysis} for content analysis of conversation logs and §\ref{sec:thematicanalysis} for a thematic analysis that expands on these findings).
\par\endgroup

\paragraph{Mental Demand} These benefits, however, were accompanied by increased mental demand during the interaction, as reported by treatment participants (\(b = 0.90,\ 95\%\,\mathrm{CI}\ [0.43, 1.37],\ p < .001\)). This finding aligns with dual-process theory of cognition \cite{kahneman2011thinking}, which posits that deliberate, higher-order thinking required of reflection is inherently more effortful (see also \cite{Tankelevitch2024-cs}). Participants' accounts in \S\ref{sec:thematicanalysis} suggest that this mental demand at least partly reflected reflexive questioning, `ordering' of thoughts, and emotional shifts.

\subsubsection{Downstream Changes: Post-Meeting Survey}\label{sec:findings-downstream} We next examined whether the improvements observed during the interaction extended to downstream behavioral and meeting outcomes. Notably, we observed high attrition of participant responses at this post-meeting survey stage (34-43\% participant-level attrition, depending on the outcome), which limits the statistical power of these analyses. Overall, we find limited evidence that immediate gains of the intervention translated into measurable changes after the meeting (Appendix \autoref{tab:effectiveness-actions-cc-mi}; \autoref{tab:followup-binary-cc-mi}).

\begin{figure*}
    \centering
    \includegraphics[width=1\linewidth]{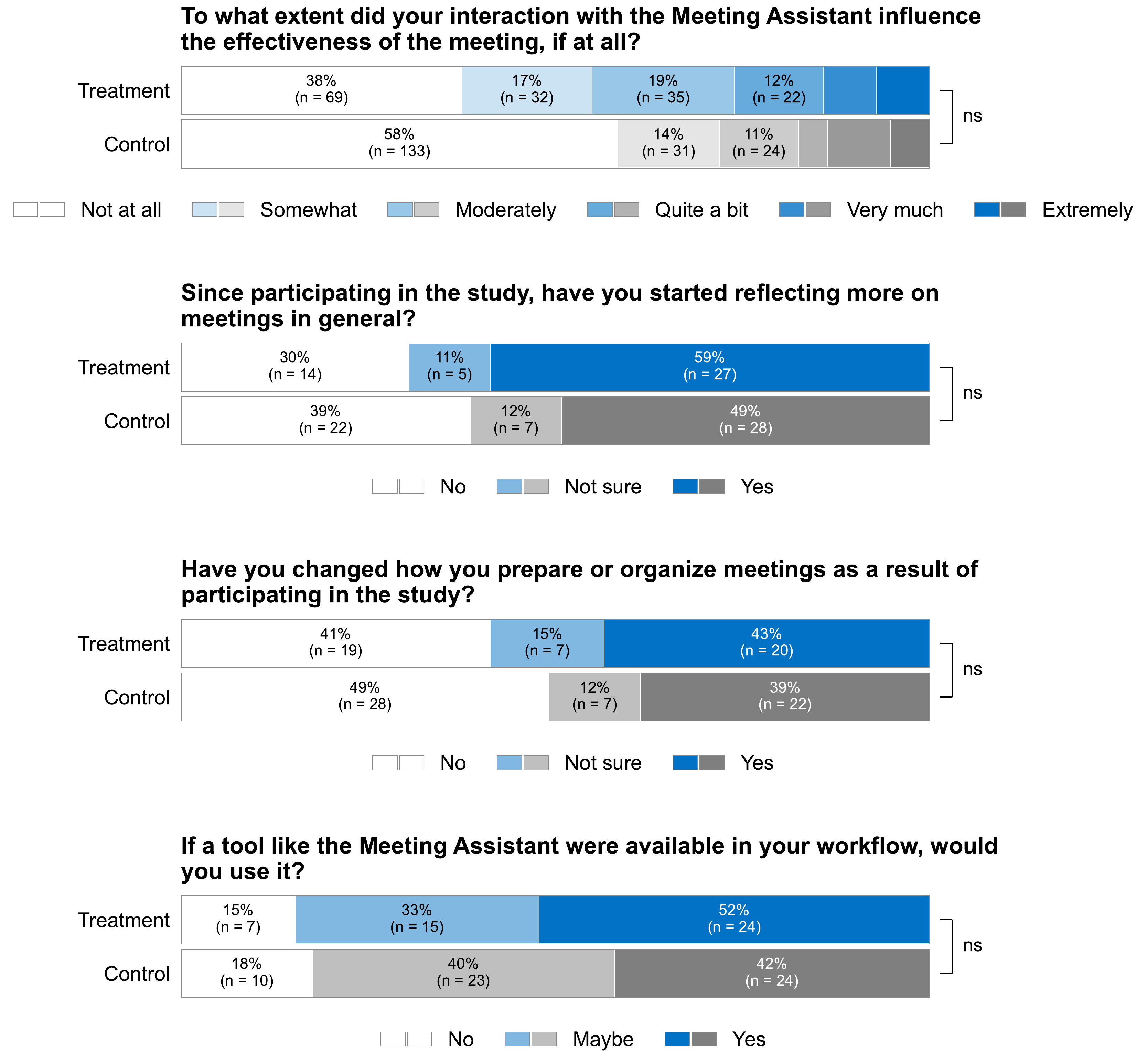}
    \caption{Perceived influence on meeting effectiveness (meeting-level responses), reported changes in reflection and preparation, and intention to use the assistant (participant-level responses). Labels show percentages and counts; ns denotes p >= .10. The treatment group outcomes were larger for all measures but differences were not statistically significant.}
    \Description{Four pairs of stacked bars compare perceived influence on meeting effectiveness, increased reflection, changed preparation, and willingness to reuse the assistant. Treatment responses appear more favourable descriptively, but none of the adjusted between-group differences is statistically significant. Follow-up responses include uncertainty options.}
    \label{fig:results_postmeetingstacked}
\end{figure*}

\paragraph{Meeting Effectiveness} After participants attended their meetings, we asked them to rate the extent to which their earlier interaction influenced the effectiveness of their meetings (\autoref{fig:results_postmeetingstacked}). Ratings did not differ by condition in the imputed data analysis (\(b = 0.30,\ 95\%\,\mathrm{CI}\ [-0.21, 0.81],\ p = .246\)). The complete-case estimate was larger but also did not reach the 5\% significance threshold (\(b = 0.53,\ 95\%\,\mathrm{CI}\ [-0.07, 1.13],\ p = .083\)). We do not interpret this as conclusive evidence that in-the-moment improvements in goal clarity, understanding of success criteria, and meeting preparedness translate into downstream improvements in meeting effectiveness.

\begin{figure*}
    \centering
    \includegraphics[width=1\linewidth]{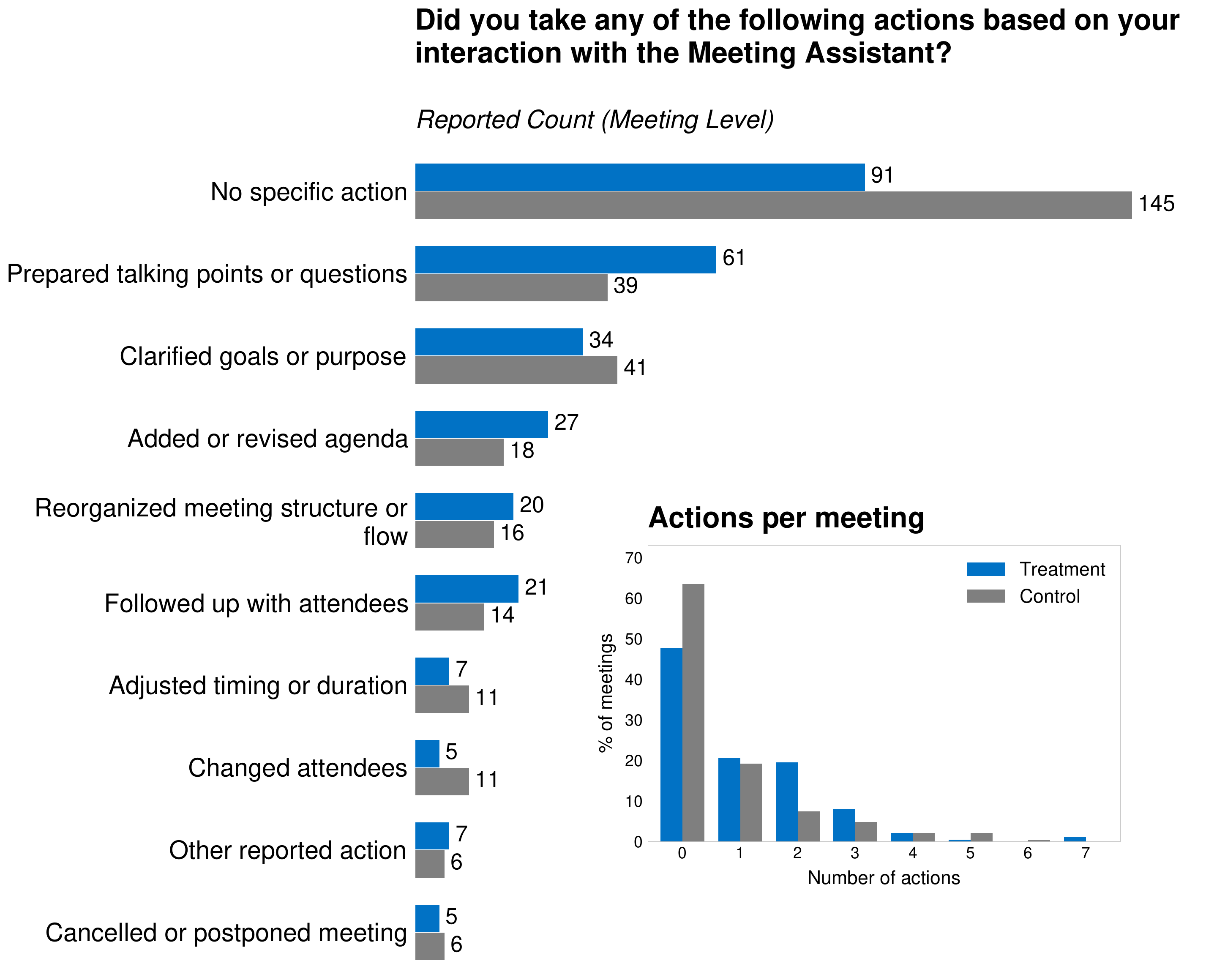}
    \caption{Meeting-level counts of reported actions following interaction with the assistant, by condition (measured post-meeting). Multiple actions could be reported per meeting. The inset shows the within-condition percentage distribution of the number of actions reported per meeting. Action counts did not differ statistically by condition in the multiple imputation analysis, but did differ in the complete-case analysis (p < 0.05).}
    \Description{Grouped horizontal bars compare reported meeting-related actions by condition. No specific action is the most common response in both groups; preparing talking points or questions is the most common action. An inset shows the distribution of actions per meeting, with treatment meetings more often involving multiple actions.}
    \label{fig:results_postmeetingactions}
\end{figure*}

\paragraph{Preparatory Actions Taken} We also asked participants to report which meeting-related actions they took, if any, for each of their four meetings as a result of their earlier interaction (\autoref{fig:results_postmeetingactions}). Counts of participants' actions did not differ significantly between conditions in the imputed data analysis (\(\mathrm{IRR} = 1.40,\ 95\%\,\mathrm{CI}\ [0.77, 2.55],\ p = .262 \); \autoref{fig:results_postmeetingactions} inset). However, the complete-case results yielded a significant difference (\(\mathrm{IRR} = 2.14,\ 95\%\,\mathrm{CI}\ [1.09, 4.18],\ p = .027\)), suggesting that among participants who completed the post-meeting survey, those in the treatment condition reported taking more preparatory actions. However, given the mixed results, we interpret these findings with caution until they are replicated.

\paragraph{Overall Behavioral Change} A similar pattern emerged across measures of overall behavioral change. Treatment participants were no more likely to report reflecting more after the meeting (\(\mathrm{OR} = 1.57,\ 95\%\,\mathrm{CI}\ [0.66, 3.75],\ p = .306\); \autoref{fig:results_postmeetingstacked}), changing their preparation practices (\(\mathrm{OR} = 0.93,\ 95\%\,\mathrm{CI}\ [0.38, 2.26],\ p = .872\); \autoref{fig:results_postmeetingstacked}), or intending to use the system again (\(\mathrm{OR} = 1.31,\ 95\%\,\mathrm{CI}\ [0.53, 3.26],\ p = .548\); \autoref{fig:results_postmeetingstacked}).

\subsubsection{Summary}
Overall, the quantitative results reveal a consistent pattern: the \mpatwo improved goal clarity, preparedness, and meeting understanding during the interaction, and increased participants' sense of reflection ease and ongoing support, at the cost of higher perceived cognitive demand. However, these immediate effects did not reliably extend to post-meeting evaluations of effectiveness or clear self-reported behavioral change, highlighting both the strengths of the \mpatwo as a prospective reflection tool and the limits of its impact within a single-instance intervention. Section \ref{sec:conv_analysis} below explores which conversational features of the \mpatwo particularly scaffolded reflection, whereas Section \ref{sec:thematicanalysis} explores contextual factors and other barriers that limited the \mpatwo's broader effectiveness.

\subsection{Content Analysis of Human-AI Conversations}\label{sec:conv_analysis}
The \mpatwo was designed to elicit reflection according to specific probing guidelines~(see Supplementary Materials for full prompt), while the specific formulation of its questions were left open to enable adaptation to participants' context. To understand how the \mpatwo scaffolded prospective reflection, we examined how different features of AI-generated questions were associated with the depth of participants’ reflective responses. We first coded participants' responses according to an adaptation of \citet{Fleck2010-wj}'s reflection depth framework. We then characterized questions in multiple complementary ways: according to (1) their \textit{cognitive focus}, adapting Paul and Elder's `Elements of Thought' \cite{paul2019miniature}; (2) questions' \textit{interrogative form} (e.g., open, forced-choice, polar yes/no questions); (3) \textit{framing openness} (i.e., extent of interpretation imposed on participants' situation); and (4) \textit{provision of candidate answers} for participants to ratify.

The analytic dataset comprised 1,437 matched question–response pairs from 49 treatment participants across 177 meetings. Below, we report the distributions of codes, qualitative examples that illustrate the coded differences and boundaries across the dataset, and quantitative analyses that estimate relationships between question forms and reflective depth. Across the tables below, representative (\textit{Rep.}) examples exhibit the defining features of their assigned code. Boundary (\textit{Bdry.}) examples contain features that made a competing code plausible. The \textit{Rationale} column identifies the basis for the code assigned.

\subsubsection{Participants' Reflective Depth}

Most participant responses fell at the lower levels of the reflective-depth framework: \textit{R0 (Description)} comprised 46\% of responses (n = 658), and \textit{R1 (Reflective Description)} comprised 43\% (n = 615), together accounting for 89\% of all responses. Higher-order reflection was substantially less common: \textit{R2 (Dialogic Reflection)} accounted for 11\% (n = 151), and \textit{R3 (Transformative Reflection)} accounted for 1\% (n = 13). These findings are consistent with prior work showing that deeper reflection is comparatively rare in brief, time-constrained interactions \cite{cho2022reflection, barker2024flexible, slovak2017reflective}.

In \autoref{tab:reflection_depth_examples}, the representative examples show the evidence required at each level. \textit{``Updating my PPT deck''} (P119) reports an action without reflective elaboration (R0). \textit{``Common understanding of the performance indicators''} (P52) states a desired outcome but does not examine consequences or alternatives (R1). The conditional \textit{``if her questions take more than half the meeting, then...''} (P218) connects an event to its consequence (R2). The R3 example (P28) identifies rushed meetings, email, and chat as sources of frustration, then proposes a different interaction structure. 

The boundary examples make the distinctions between adjacent levels concrete. The distinction between R0 and R1 was whether the response itself expressed a purpose, reason, or intention: \textit{``I typically provide reminders of the scope''} (P165) names a routine that could also imply a focusing strategy. The distinction between R1 and R2 was whether the response connected conditions to consequences or considered alternatives: P131 identifies limited time, a necessary first-meeting outcome, and likely follow-ups, but does not develop the relationship among them. The distinction between R2 and R3 was whether recognition of an inadequate approach led to an intended change in practice. P111's established switch to email therefore remained R2, while P59's \textit{``I should have a set of topics''} was classified as R3 but remained uncertain because the need for change was clearer than the commitment to make it.

\begin{table*}[!htbp]
\centering
\caption{Representative and boundary examples for participant reflection depth.}
\label{tab:reflection_depth_examples}
\scriptsize
\setlength{\tabcolsep}{2.3pt}
\renewcommand{\arraystretch}{1.04}

\begin{tabularx}{\textwidth}{@{}
  p{1.55cm}
  p{0.55cm}
  p{0.55cm}
  >{\raggedright\itshape\arraybackslash}X
  >{\raggedright\itshape\arraybackslash}X
  >{\raggedright\arraybackslash}p{2.6cm}
@{}}
\toprule
\textbf{Category} &
\textbf{Ex.} &
\textbf{PID} &
\textnormal{\textbf{MPA question}} &
\textnormal{\textbf{Participant response}} &
\textbf{Rationale} \\
\midrule

\multirow[t]{2}{1.35cm}{R0\\Description}
& Rep.
& P119
& Fair enough, prep time is key to smooth approval. What’s on your prep list that’ll help you steer this meeting confidently to the finish line?
& updating my PPT deck
& Names an activity without adding its purpose, rationale, consequences, or alternatives. \\
\addlinespace[2pt]

& Bdry.
& P165
& Gotcha, so these off-topic points add noise without completely derailing things. Do you have a plan for keeping the convo focused in that tight 25-minute window despite the extra noise?
& I typically provide reminders of the scope.
& Can describe a habitual action (R0) or imply an intentional focusing strategy (R1); the response does not itself state the purpose. \\
\addlinespace
\hline
\addlinespace
\multirow[t]{2}{1.35cm}{R1\\Reflective description}
& Rep.
& P52
& Got it---so you’re aiming to align expectations around performance levels for future discussions. What specific outcome or decision do you want everyone to leave this meeting with?
& Common understanding of the performance indicators in alignment with goals.
& States a desired outcome, but does not examine consequences, conditions, or alternatives. \\
\addlinespace[2pt]

& Bdry.
& P131
& Got it, so you want to clarify ownership, identify key stakeholders and subject matter experts, and establish a process for maintaining the UAT scripts. For this 30-minute slot, do you think that’s enough time to cover all those topics thoroughly?
& Probably not enough time. Hoping to have follow up meetings. This first meeting needs to determine ownership and who will facilitate impact assessment and [ANON] involvement.
& Sets an immediate priority (R1), while the link between limited time and follow-up meetings approaches conditional reasoning (R2). \\
\addlinespace
\hline
\addlinespace
\multirow[t]{2}{1.35cm}{R2\\Dialogic reflection}
& Rep.
& P218
& Makes sense to schedule a follow-up if needed. For this meeting, what would be the clear sign or condition telling you that it’s time to set up that next session?
& if her questions take more than half the meeting, then i won't have time to bring my topics
& Uses an explicit condition to connect one possible event to a consequence for the participant’s agenda. \\
\addlinespace[2pt]

& Bdry.
& P111
& That’s a solid approach---reinforcing the norm that everyone openly shares updates to reduce gaps. Do you think this “round the horn” sharing fits well within the 30-minute timeslot without risking it becoming a repetitive status check?
& Yes, we've practiced this in the past. This meeting does become repetitive as we get closer to the signature date however, at which time we switch to regular email updates.
& Relates timing, repetition, and a change of medium (R2), but describes an established contingency rather than a new reflection-driven change (R3). \\
\addlinespace
\hline
\addlinespace
\multirow[t]{2}{1.35cm}{R3\\Transformative reflection}
& Rep.
& P28
& \ldots do you feel confident that using the shared OneNote will actually reduce those tension points, or is there something else you think might help smooth the transition for [ANON]?
& I think that having ad-hoc meetings with him to discuss his personal requests might help. I think that when we discuss those in a rushed environment like our weekly sync and discuss them in email or chat, that is when it gets frustrating. I do think a conversation is the better way to go with him.
& Identifies the current timing and media as inadequate, then proposes a different interaction structure. \\
\addlinespace[2pt]

& Bdry.
& P59
& Got it, the mentees' prep sets the tone, and when they don’t come through, you feel the pressure to fill that gap. For this specific session, what’s the most important outcome you want, whether the mentees bring topics or not?
& I want them to feel they get value out of these mentoring sessions. \ldots I should have a set of topics in my back pocket that I can pull out whenever necessary. So far I've been able to do that ad hoc. But \ldots my pool of ad hoc topics has dwindled considerably.
& Recognises that the current ad-hoc approach is becoming insufficient, but ``should have'' leaves the commitment to a changed practice uncertain. \\
\bottomrule
\end{tabularx}
\end{table*}

Having established the depth of reflection evident in participants’ responses, we next examine how it varied with the features of the preceding AI-generated questions. For each question dimension, we report its distribution, illustrative examples, and associations with reflective depth using cumulative link mixed models estimated with and without response-length adjustment (see §\ref{sec:methods_contentanalysis}).    

\subsubsection{Questions' Cognitive Focus and Reflective Depth}
In terms of cognitive focus, operationalized via the `Elements of Thought' \cite{paul2019miniature}, \textit{Goals/Purposes} were the most frequent question type (34\%, n = 490), reflecting the system's emphasis on articulating meeting purpose and success criteria. This was followed by \textit{Information/Data} (27\%, n = 385), \textit{Assumptions} (19\%, n = 268), \textit{Implications/Consequences} (12\%, n = 175), \textit{Viewpoints/Perspectives} (6\%, n = 85), and \textit{Inferences/Conclusions} (2\%, n = 34). In \autoref{tab:cognitivefocus_examples}, the representative Goals/Purposes example (P29) asks what outcomes would confirm success, the Information/Data example (P178) requests the frequency and source of interruptions, and the Assumptions example (P69) asks whether attendees will speak openly. The remaining examples show the \mpatwo asking about risks (Implications/Consequences [P28]), differing priorities (Viewpoints/Perspectives [P125]), and a causal explanation (Inferences/Conclusions [P188]). The boundary examples show where reasoning could overlap. For instance, in the Implications/Consequences boundary example (P41), time sufficiency suggests Assumptions, but the focus is the risk of leaving without agreement. 

\begin{table*}[!htbp]
\centering
\caption{Representative and boundary examples for the cognitive focus categories.}
\label{tab:cognitivefocus_examples}
\scriptsize
\setlength{\tabcolsep}{3.5pt}
\renewcommand{\arraystretch}{1.08}

\begin{tabularx}{\textwidth}{@{}
  >{\raggedright\arraybackslash}p{1.7cm}
  p{0.65cm}
  p{0.65cm}
  >{\raggedright\itshape\arraybackslash}X
  >{\raggedright\arraybackslash}p{2.8cm}
@{}}

\toprule
\textbf{Category} &
\textbf{Ex.} &
\textbf{PID} &
\textnormal{\textbf{MPA question}} &
\textbf{Rationale} \\
\midrule

\multirow[t]{2}{2.15cm}{Goals/\\Purposes}
& Rep.
& P29
& Good start---getting clear expectations and assigning roles makes sense for a kickoff. What specific outcomes or decisions would confirm to you that the meeting was successful on those points?
& Asks what outcomes would define meeting success. \\
\addlinespace[2pt]

& Bdry.
& P159
& Nice and clear! How do you envision this meeting delivering value to all 15 attendees---especially with everyone possibly having different teams and focuses?
& Meeting value suggests Goals; differing team interests also suggest Viewpoints. \\
\addlinespace
\hline
\addlinespace
\multirow[t]{2}{2.15cm}{Information/\\Data}
& Rep.
& P178
& Interruptions from other sources---classic meeting disruptor. How often do these interruptions happen during this meeting, and who or what typically causes them?
& Asks for factual frequency and source information. \\
\addlinespace[2pt]

& Bdry.
& P131
& Yeah, that resistance to owning UAT across multiple functions is classic---and it can really slow things down. Do you already have a sense of which teams might be the hardest to get agreement from, or is that still up in the air for now?
& Identifying teams suggests Information; disagreement also suggests Viewpoints. \\
\addlinespace
\hline
\addlinespace
\multirow[t]{2}{2.15cm}{Assumptions}
& Rep.
& P69
& Good to hear you think the meeting setup allows enough time for that clarity. Just checking---are you confident the attendees feel comfortable speaking openly about any gaps or misunderstandings during this session?
& Tests a belief that attendees will speak openly. \\
\addlinespace[2pt]

& Bdry.
& P196
& Cool, free-form can definitely help open communication flow. Given that style, do you think all 12 attendees get equal opportunity to contribute, or do some voices tend to dominate or drop out?
& Tests equal participation, but also contrasts different voices. \\
\addlinespace
\hline
\addlinespace
\multirow[t]{2}{2.15cm}{Implications/\\Consequences}
& Rep.
& P28
& Sounds like a laid-back, chatty check-in rather than a structured meeting. Do you see any risks in that approach, like missing key updates or not addressing urgent issues?
& Asks about risks created by the meeting structure. \\
\addlinespace[2pt]

& Bdry.
& P41
& Makes a ton of sense to set boundaries up front---especially when resources are stretched. Do you think you'll have enough time to actually get buy-in from everyone in 30 minutes, or is there a risk they'll just push back and you'll leave without real agreement?
& Projected failure suggests Consequences; time sufficiency also suggests Assumptions. \\
\addlinespace
\hline
\addlinespace
\multirow[t]{2}{2.15cm}{Viewpoints/\\Perspectives}
& Rep.
& P125
& Alright, alignment on what you do and when---that's clear and important. Are these actions and timings something that everyone in the meeting needs to agree on, or do different attendees have varying priorities you need to balance?
& Asks whether attendees hold different priorities. \\
\addlinespace[2pt]

& Bdry.
& P134
& Nice, so you're looking to clarify if they're ready to move beyond the proof of concept to full adoption and ongoing use. Do you expect this decision to be straightforward, or are there different viewpoints or uncertainties among attendees that might complicate it?
& Divergent views suggest Viewpoints; decision difficulty also suggests Inferences. \\
\addlinespace
\hline
\addlinespace
\multirow[t]{2}{2.15cm}{Inferences/\\Conclusions}
& Rep.
& P188
& Got it. That's an important uncertainty. What do you think might cause the lack of confidence---different priorities among attendees, unclear definitions, or maybe some big rocks still in flux?
& Asks for a causal explanation of low confidence. \\
\addlinespace[2pt]

& Bdry.
& P131
& Ah, the classic ownership vs delivery tussle---always a fun spot for some healthy debate. What makes you think this is where the main friction will be? Is it about roles overlapping, unclear boundaries, or something else?
& Requests grounds for an inference, but also exposes an assumption. \\
\bottomrule
\end{tabularx}
\end{table*}

\begin{figure*}
    \centering
    \includegraphics[width=\linewidth]{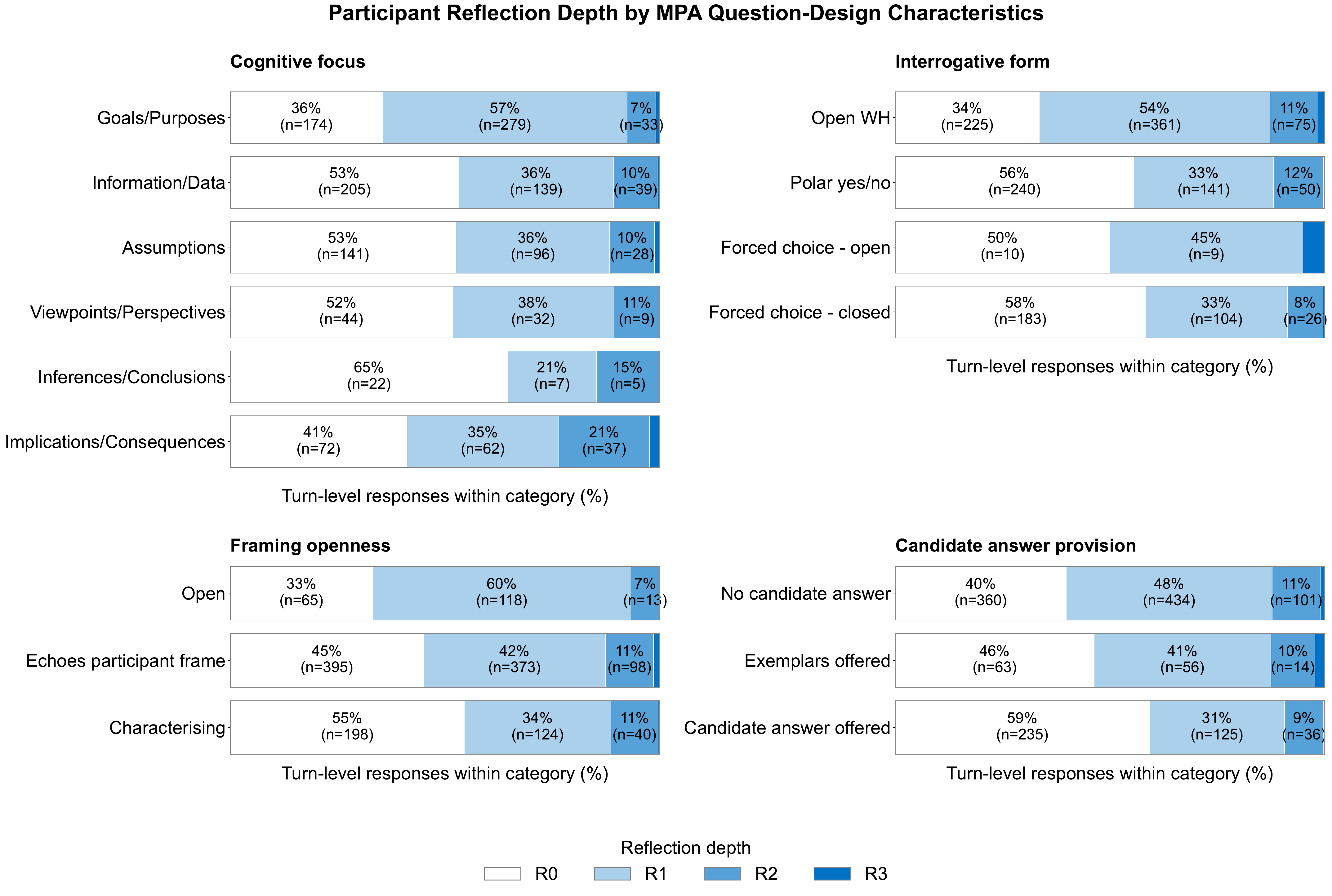}
    \caption{Turn-level reflection depth (R0–R3) by question-design characteristic: cognitive focus, interrogative form, framing openness, and candidate-answer provision. Stacked bars show percentages within each category; labels report percentages and counts for segments >= 6\%. }
    \Description{Four panels show reflection-depth distributions by cognitive focus, question form, framing openness, and supplied answers. Most responses are descriptive or reflective, with deeper reflection uncommon. Open-ended questions, open framing, and questions without supplied answers have larger reflective shares; consequence-focused questions have the largest share of deeper reflection.}
    \label{fig:question_by_depth}
\end{figure*}

We then explored the association between question categories and participants' reflective depth. \autoref{fig:question_by_depth} (top-left) visualizes reflection depth by questions' cognitive focus. Goals/Purposes questions had the highest combined proportion of R1--R3 responses (64\%), followed by Implications/Consequences (59\%), which also had the highest combined rate of R2 and R3 responses (23\%),  indicating exploratory or transformative reasoning.

We examined these patterns statistically by modeling turn-level reflective depth as a function of the preceding MPA question’s cognitive focus. In the baseline model without response word count, relative to \textit{Goals/Purposes} questions (the reference category), \textit{Assumptions} questions were associated with lower odds of reaching a higher reflection category ($\mathrm{OR} = 0.67$, $p = .016$), as were \textit{Viewpoints/Perspectives} questions ($\mathrm{OR} = 0.61$, $p = .049$; \autoref{tab:question-design-clmm}). In contrast, \textit{Implications/Consequences} questions were associated with higher odds ($\mathrm{OR} = 1.52$, $p = .033$). \textit{Inferences/Conclusions} and \textit{Information/Data} questions did not differ significantly from \textit{Goals/Purposes} (both $p > .13$). When adjusting for response word count, only \textit{Implications/Consequences} remained (positively) associated with reflection depth ($\mathrm{OR} = 2.00$, $p < .001$). This suggests that the association between \textit{Implications/Consequences} questions and higher reflection depth, relative to \textit{Goals/Purposes}, is robust to adjustment for response length, whereas the effects of other question types may be partly explained by the elaboration they tend to elicit.

\begin{table*}[!htbp]
\centering
\caption{Cumulative link mixed-model estimates for AI-generated question features and participants' reflection depth}
\label{tab:question-design-clmm}
\footnotesize
\setlength{\tabcolsep}{2.5pt}
\renewcommand{\arraystretch}{0.94}
\begin{tabular}{@{}p{4.1cm}ccc@{\hspace{0.25cm}}ccc@{}}
\toprule
& \multicolumn{3}{c}{Without response word count}
& \multicolumn{3}{c}{With response word count} \\
\cmidrule(lr){2-4}\cmidrule(lr){5-7}

& OR / cutpoint & 95\% CI & $p$
& OR / cutpoint & 95\% CI & $p$ \\
\midrule

\multicolumn{7}{@{}l}{\textbf{Cognitive focus}
  \textit{(reference: Goals/Purposes)}} \\
\quad Assumptions
& 0.67 & [0.48, 0.93] & .016$^{*}$
& 1.03 & [0.73, 1.44] & .881 \\
\quad Implications/Consequences
& 1.52 & [1.03, 2.24] & .033$^{*}$
& 2.00 & [1.35, 2.97] & $<.001^{***}$ \\
\quad Inferences/Conclusions
& 0.58 & [0.25, 1.33] & .200
& 0.93 & [0.42, 2.09] & .864 \\
\quad Information/Data
& 0.79 & [0.57, 1.08] & .138
& 0.91 & [0.66, 1.26] & .587 \\
\quad Viewpoints/Perspectives
& 0.61 & [0.37, 1.00] & .049$^{*}$
& 0.92 & [0.55, 1.52] & .734 \\
\quad Response word count
& --- & --- & ---
& 9.54 & [7.40, 12.28] & $<.001^{***}$ \\
\quad Turn order
& 0.95 & [0.91, 0.98] & .002$^{**}$
& 1.00 & [0.97, 1.04] & .930 \\
\quad \textit{R0$\mid$R1 threshold}
& \textit{-0.68} & \textit{[-1.58, 0.21]} & \textit{.135}
& \textit{-0.51} & \textit{[-1.12, 0.11]} & \textit{.107} \\
\quad \textit{R1$\mid$R2 threshold}
& \textit{1.84} & \textit{[0.94, 2.75]} & \textit{$<.001^{***}$}
& \textit{2.62} & \textit{[1.97, 3.27]} & \textit{$<.001^{***}$} \\
\quad \textit{R2$\mid$R3 threshold}
& \textit{4.65} & \textit{[3.59, 5.71]} & \textit{$<.001^{***}$}
& \textit{8.17} & \textit{[6.60, 9.74]} & \textit{$<.001^{***}$} \\

\addlinespace
\hline
\multicolumn{7}{@{}l}{\textbf{Interrogative form}
  \textit{(reference: open \textit{wh}-question)}} \\
\quad Forced-choice closed
& 0.43 & [0.32, 0.57] & $<.001^{***}$
& 0.60 & [0.45, 0.81] & $<.001^{***}$ \\
\quad Forced-choice open
& 0.54 & [0.21, 1.42] & .213
& 0.87 & [0.33, 2.25] & .766 \\
\quad Polar yes/no
& 0.49 & [0.37, 0.64] & $<.001^{***}$
& 0.82 & [0.62, 1.07] & .140 \\
\quad Response word count
& --- & --- & ---
& 8.84 & [6.89, 11.34] & $<.001^{***}$ \\
\quad Turn order
& 0.96 & [0.93, 0.99] & .019$^{*}$
& 1.01 & [0.98, 1.04] & .469 \\
\quad \textit{R0$\mid$R1 threshold}
& \textit{-0.84} & \textit{[-1.74, 0.07]} & \textit{.071$^{+}$}
& \textit{-0.63} & \textit{[-1.26, -0.01]} & \textit{.048$^{*}$} \\
\quad \textit{R1$\mid$R2 threshold}
& \textit{1.72} & \textit{[0.81, 2.64]} & \textit{$<.001^{***}$}
& \textit{2.48} & \textit{[1.83, 3.13]} & \textit{$<.001^{***}$} \\
\quad \textit{R2$\mid$R3 threshold}
& \textit{4.53} & \textit{[3.46, 5.60]} & \textit{$<.001^{***}$}
& \textit{7.80} & \textit{[6.32, 9.28]} & \textit{$<.001^{***}$} \\

\addlinespace
\hline
\multicolumn{7}{@{}l}{\textbf{Framing openness}
  \textit{(reference: open)}} \\
\quad Characterising
& 0.77 & [0.52, 1.14] & .195
& 1.29 & [0.85, 1.94] & .229 \\
\quad Echoes participant frame
& 0.94 & [0.67, 1.30] & .689
& 1.62 & [1.15, 2.30] & .006$^{**}$ \\
\quad Response word count
& --- & --- & ---
& 9.69 & [7.52, 12.49] & $<.001^{***}$ \\
\quad Turn order
& 0.95 & [0.92, 0.98] & .003$^{**}$
& 1.00 & [0.97, 1.03] & .949 \\
\quad \textit{R0$\mid$R1 threshold}
& \textit{-0.67} & \textit{[-1.58, 0.24]} & \textit{.150}
& \textit{-0.21} & \textit{[-0.87, 0.46]} & \textit{.543} \\
\quad \textit{R1$\mid$R2 threshold}
& \textit{1.83} & \textit{[0.91, 2.75]} & \textit{$<.001^{***}$}
& \textit{2.91} & \textit{[2.22, 3.61]} & \textit{$<.001^{***}$} \\
\quad \textit{R2$\mid$R3 threshold}
& \textit{4.61} & \textit{[3.54, 5.69]} & \textit{$<.001^{***}$}
& \textit{8.41} & \textit{[6.84, 9.97]} & \textit{$<.001^{***}$} \\

\addlinespace
\hline
\multicolumn{7}{@{}l}{\textbf{Candidate answer provision}
  \textit{(reference: no candidate answer)}} \\
\quad Exemplars
& 0.89 & [0.61, 1.30] & .542
& 0.88 & [0.60, 1.29] & .511 \\
\quad Candidate answer provided
& 0.50 & [0.39, 0.65] & $<.001^{***}$
& 0.64 & [0.49, 0.83] & $<.001^{***}$ \\
\quad Response word count
& --- & --- & ---
& 8.98 & [7.02, 11.50] & $<.001^{***}$ \\
\quad Turn order
& 0.95 & [0.92, 0.98] & $<.001^{***}$
& 1.01 & [0.98, 1.04] & .590 \\
\quad \textit{R0$\mid$R1 threshold}
& \textit{-0.78} & \textit{[-1.68, 0.12]} & \textit{.088$^{+}$}
& \textit{-0.64} & \textit{[-1.26, -0.01]} & \textit{.045$^{*}$} \\
\quad \textit{R1$\mid$R2 threshold}
& \textit{1.75} & \textit{[0.85, 2.65]} & \textit{$<.001^{***}$}
& \textit{2.47} & \textit{[1.82, 3.12]} & \textit{$<.001^{***}$} \\
\quad \textit{R2$\mid$R3 threshold}
& \textit{4.55} & \textit{[3.49, 5.61]} & \textit{$<.001^{***}$}
& \textit{7.83} & \textit{[6.35, 9.32]} & \textit{$<.001^{***}$} \\

\bottomrule
\end{tabular}

\vspace{3pt}
\begin{minipage}{\linewidth}
\scriptsize
\textit{Note.} OR = odds ratio; CI = confidence interval. Odds ratios above
1 indicate greater odds of being in a higher reflection-depth category.
Response word count was standardized. Threshold rows report
estimated cumulative-logit cutpoints and CIs rather than odds ratios. All models
included participant and meeting random intercepts and the full set of
prespecified covariates (see Appendix \ref{app:ai-question-features} for full results).
Significance markers: $^{+}p<.10$, $^{*}p<.05$, $^{**}p<.01$, and
$^{***}p<.001$.
\end{minipage}
\end{table*}

\subsubsection{Questions' Interrogative Form and Reflective Depth}
In terms of interrogative form, \textit{open-WH} questions were most frequent (47\%, n = 671), followed by \textit{polar yes/no} questions (30\%, n = 432), \textit{closed forced-choice} questions (22\%, n = 314), and \textit{open forced-choice} questions (1\%, n = 20). In \autoref{tab:interrogative_form_examples}, the representative examples show the response format projected by each question's grammar \cite{Raymond2003,Hayano2012}. The open-WH example (P68) asks the participant to formulate a purpose, the polar example (P194) makes affirmation or negation relevant, the closed forced-choice example (P165) restricts the response to two alternatives, and the open forced-choice example (P119) explicitly permits an answer beyond those offered. The boundary examples show that, despite the prompt constraint to ``never ask more than one question in one message''~(see Supplementary Materials for full prompt), \mpatwo turns often combined forms. We assigned the form that organized the turn's primary answer space. So asking about \textit{``during or after''} made the timing example (P59) closed forced-choice, whereas the topic-capture example (P86) was open-WH because it first required the participant to formulate a process. Open forced-choice required an explicit option beyond those offered (e.g., \textit{``or maybe something else?''} [P79]).

Open-WH questions were associated with the highest combined proportion of R1--R3 responses (66\%), compared with open forced-choice (50\%), polar yes/no (44\%), and closed forced-choice questions (42\%; \autoref{fig:question_by_depth} top-right). In the baseline model without response word count, interrogative form significantly predicted reflection depth (\autoref{tab:question-design-clmm}). Relative to open-WH questions, closed forced-choice questions were associated with substantially lower odds of reaching a higher reflection category ($\mathrm{OR} = 0.43$, $p < .001$), as were polar yes/no questions ($\mathrm{OR} = 0.49$, $p < .001$). Open forced-choice questions did not differ significantly from open-WH questions ($\mathrm{OR} = 0.54$, $p = .213$). When adjusting for response word count, only the negative association for closed forced-choice questions remained significant ($\mathrm{OR} = 0.60$, $p < .001$). Thus, closed forced-choice questions were consistently less likely than open-WH questions to elicit higher reflection, whereas the lower reflection following polar questions may be partly attributable to the shorter responses they elicited.

\begin{table*}[!htbp]
\centering
\caption{Representative and boundary examples for interrogative form.}
\label{tab:interrogative_form_examples}
\scriptsize
\setlength{\tabcolsep}{3.5pt}
\renewcommand{\arraystretch}{1.08}

\begin{tabularx}{\textwidth}{@{}
  >{\raggedright\arraybackslash}p{2cm}
  p{0.55cm}
  p{0.55cm}
  >{\raggedright\itshape\arraybackslash}X
  >{\raggedright\arraybackslash}p{2.8cm}
@{}}
\toprule
\textbf{Category} &
\textbf{Ex.} &
\textbf{PID} &
\textnormal{\textbf{MPA question}} &
\textbf{Rationale} \\
\midrule

\multirow[t]{2}{2.15cm}{Open-WH}
& Rep.
& P68
& Got it, it's a recurring team meeting. For this specific upcoming session, what’s the main purpose or key outcome you want to achieve?
& The WH-word asks the participant to generate the meeting purpose. \\
\addlinespace[2pt]

& Bdry.
& P86
& Got it, no specific tool lined up yet. So stepping back, what would you want the process around that topic capture to look like ideally? Quick and easy for the team, or more structured with some filtering before it hits the agenda?
& Opens with a WH-question, but ends by offering two alternatives. \\
\addlinespace
\hline
\addlinespace
\multirow[t]{2}{2.15cm}{Polar yes/no}
& Rep.
& P194
& Nice approach aiming for consensus. Do you have any backup plan if consensus feels out of reach within the hour?
& The inverted auxiliary projects affirmation or negation. \\
\addlinespace[2pt]

& Bdry.
& P69
& Makes sense---having a few attendees mainly for visibility can keep the discussion lean and more efficient. Do you think the goals or expectations might differ between those actively involved and those just observing? How might that impact the meeting flow or how you prepare?
& Begins with a polar judgement, then adds an open-WH follow-up. \\
\addlinespace
\hline
\addlinespace
\multirow[t]{2}{2.15cm}{Closed forced-choice}
& Rep.
& P165
& Do those off-topic interests tend to pull the convo off-track (derailing) or just sprinkle in extra comments (adding noise)?
& Offers two explicit alternatives with no route beyond them. \\
\addlinespace[2pt]

& Bdry.
& P59
& Yeah, straightforward and often the best move. Asking mentees directly could shed light on what’s truly landing and what’s missing. When do you think you’d want to fit in that feedback check during or after the session?
& Uses a WH-word, but constrains the answer to during or after. \\
\addlinespace
\hline
\addlinespace
\multirow[t]{2}{2.15cm}{Open forced-choice}
& Rep.
& P119
& Good start! Beyond setting clear expectations, is there a specific action or decision you want each volunteer to leave this briefing with? Like, are you aiming for confirmations, questions, or something else?
& Offers alternatives while explicitly permitting another answer. \\
\addlinespace[2pt]

& Bdry.
& P79
& This session sounds packed with content---over an hour with a large group. What's the main goal you're aiming for here? Sharing insights, training, or maybe something else?
& Starts as open-WH, then supplies a non-exhaustive set of options. \\
\bottomrule
\end{tabularx}
\end{table*}

\subsubsection{Questions' Framing Openness and Reflective Depth}

In terms of framing openness, questions that \textit{echoed} the participant’s existing frame were most frequent (61\%, n = 878), followed by \textit{characterising} questions that introduced or imposed a framing (25\%, n = 363) and \textit{open} questions that left the response frame relatively unconstrained (14\%, n = 196). In \autoref{tab:framing_openness_examples}, the representative examples show that framing openness concerned the provenance of the MPA's interpretation, rather than grammatical openness. The open example (P171) asks about purpose without interpreting the meeting, the participant-frame echoing example (P178) explicitly reuses the participant's concern about acronyms, and the characterizing example (P137) adds claims about a chat being casual and reducing pressure. The boundary examples show when added wording became a substantive interpretation. In the \textit{echoing} boundary example (P28), \textit{``laid-back''} and \textit{``chatty''} build on an agenda-free exchange but add an evaluation. In the \textit{characterizing} boundary example (P188),\textit{ ``can really stall agreement''} adds a causal diagnosis. Even the \textit{open} boundary example (P170) approaches characterizing because the ostensibly neutral setup calls the meeting a \textit{``focus group.''}

Open questions elicited the highest combined proportion of R1--R3 responses (67\%), followed by questions that echoed the participant's frame (55\%) and characterizing questions (45\%; \autoref{fig:question_by_depth} bottom-left). In the baseline model without response word count, neither characterizing nor echoing questions differed significantly from open questions (both \textit{p} > 0.1; \autoref{tab:question-design-clmm}). After adjusting for response word count, echoing questions were now associated with higher odds of reaching a higher reflection category ($\mathrm{OR} = 1.62$, $p = .006$). This conditional association suggests that such responses contained more evidence of reflection relative to their length, although it does not establish that echoing the participant's frame causally increased reflection. 

\begin{table*}[!htbp]
\centering
\caption{Representative and boundary examples for framing openness.}
\label{tab:framing_openness_examples}
\scriptsize
\setlength{\tabcolsep}{2.5pt}
\renewcommand{\arraystretch}{1.04}

\begin{tabularx}{\textwidth}{@{}
  >{\raggedright\arraybackslash}p{1.8cm}
  p{0.65cm}
  p{0.65cm}
  >{\raggedright\itshape\arraybackslash}p{2.6cm}
  >{\raggedright\itshape\arraybackslash}X
  >{\raggedright\arraybackslash}p{2.5cm}
@{}}
\toprule
\textbf{Category} &
\textbf{Ex.} &
\textbf{PID} &
\textnormal{\textbf{Preceding participant turn}} &
\textnormal{\textbf{MPA question}} &
\textbf{Rationale} \\
\midrule

\multirow[t]{2}{1.8cm}{Open}
& Rep.
& P171
& N/A---conversation opener.
& This meeting is titled ``[ANON] FY26 H1,'' scheduled for 15 minutes on September 9th at 11:15 AM, with 11 attendees. What’s the main purpose or goal here? What are you hoping to get out of it?
& Restates neutral metadata, then asks for the participant's purpose without interpreting it. \\
\addlinespace[2pt]

& Bdry.
& P170
& N/A---conversation opener.
& Alright, we're looking at your ``[ANON] 3'' meeting. It's a single online Teams meeting on Sept 18, 2025, from 10:00 to 11:00 am, with two attendees: [ANON] and [ANON]. So, what's the main purpose or goal you're aiming for with this one-hour focus group? What would make it a win?
& Asks afresh about purpose, but ``focus group'' may itself characterise the meeting. \\
\addlinespace
\hline
\addlinespace
\multirow[t]{2}{1.8cm}{Echoing}
& Rep.
& P178
& Pick and acronym I don't know and ask about it?
& Sure! Let’s do that. You mentioned wanting clarity on acronyms. Which acronym from the agenda or related materials is most confusing for you?
& Explicitly attributes the frame to what the participant mentioned. \\
\addlinespace[2pt]

& Bdry.
& P28
& We don't. There is no agenda. Typically, we talk about emails that we've exchanged since the last meeting. We just start off with, ``what do you have for today?''
& Sounds like a laid-back, chatty check-in rather than a structured meeting. Do you see any risks in that approach, like missing key updates or not addressing urgent issues?
& Builds on the participant's description, but ``laid-back, chatty'' adds evaluation. \\
\addlinespace
\hline
\addlinespace
\multirow[t]{2}{1.8cm}{Characterizing}
& Rep.
& P137
& A chat would be as good as anything. A survey would be confusing and over-engineered.
& Nice, a chat keeps it casual and flexible---less pressure. With that in mind, how will you follow up or ensure they actually respond with the depth you want?
& Adds claims about flexibility and pressure that the participant did not make. \\
\addlinespace[2pt]

& Bdry.
& P188
& Unclear definitions of the big rocks.
& Okay, unclear definitions can really stall agreement. Is this meeting the first time you’re crystallizing these big rocks together, or have you tried to define them with this group before?
& Echoes the participant's wording, but adds a causal diagnosis about stalled agreement. \\
\bottomrule
\end{tabularx}
\end{table*}

\subsubsection{Questions' Candidate Answer Provision and Reflective Depth}
Most questions offered \textit{no candidate answer} (63\%, n = 904), while 28\% (n = 397) offered a \textit{specific candidate answer}, and 9\% (n = 136) offered \textit{exemplars} rather than a specific answer.\footnote{Interrogative form and candidate answer provision were related but not interchangeable. Assigning each interrogative form its most common candidate-answer code correctly predicted 1,238 of 1,437 cases (86.2\%). We therefore interpret the candidate-answer models as capturing variation that is partly shared with interrogative form.} In \autoref{tab:candidate_answer_examples}, the representative examples show how much answer content the MPA supplied for the participant to ratify, select, or revise \cite{Pomerantz1988}. The no-candidate example (P178) requests information without suggesting an answer, the specific-candidate example (P175) supplies a closed two-option account, and the exemplars example (P186) marks its options as non-exhaustive with ``or something else.'' The boundary examples show that the distinction depended on how options functioned, not on lexical markers alone. In the \textit{no-candidate} boundary example (P52), ``like'' reformulates the request without offering answers; in the \textit{exemplars} boundary example (P51), it introduces possible outputs. 

No-candidate-answer questions were associated with the highest combined proportion of R1--R3 responses (60\%), followed by exemplar questions (54\%) and those directly supplying a candidate answer (41\%; \autoref{fig:question_by_depth} bottom-right). In the baseline model without response word count, questions that offered a candidate answer were associated with significantly lower odds of reaching a higher reflection category than no-candidate-answer questions ($\mathrm{OR} = 0.50$, $p < .001$; \autoref{tab:question-design-clmm}). Exemplar questions did not differ significantly from no-candidate-answer questions ($\mathrm{OR} = 0.89$, $p = .542$). The same pattern remained after adjusting for response word count. Thus, questions were more likely to be associated with reflection when they avoided prescribing a possible answer.

\begin{table*}[!htbp]
\centering
\caption{Representative and boundary examples for candidate answer provision.}
\label{tab:candidate_answer_examples}
\scriptsize
\setlength{\tabcolsep}{3.5pt}
\renewcommand{\arraystretch}{1.08}

\begin{tabularx}{\textwidth}{@{}
  >{\raggedright\arraybackslash}p{1.8cm}
  p{0.65cm}
  p{0.65cm}
  >{\raggedright\itshape\arraybackslash}X
  >{\raggedright\arraybackslash}p{2.8cm}
@{}}
\toprule
\textbf{Category} &
\textbf{Ex.} &
\textbf{PID} &
\textnormal{\textbf{MPA question}} &
\textbf{Rationale} \\
\midrule

\multirow[t]{2}{2.15cm}{No candidate}
& Rep.
& P178
& Interruptions from other sources---classic meeting disruptor. How often do these interruptions happen during this meeting, and who or what typically causes them?
& Requests frequency and source information without supplying possible answers. \\
\addlinespace[2pt]

& Bdry.
& P52
& Cool, sounds like alignment is solid across the group. Given that, what are you hoping this 30-minute slot will accomplish exactly---like, what’s the key output or outcome you want by the end of this call?
& ``Like'' reformulates the request rather than introducing possible answers. \\
\addlinespace
\hline
\addlinespace
\multirow[t]{2}{2.15cm}{Specific candidate}
& Rep.
& P175
& Sounds like a busy one! So, is your main goal to secure the customer’s commitment for that security workshop, or is it more about fostering ongoing growth and partnership?
& Supplies a closed two-option account of the meeting's goal. \\
\addlinespace[2pt]

& Bdry.
& P132
& You’re thinking time might be a bit tight, huh? Do you want to brainstorm ways to keep it focused or find some extra time?
& The options are broad, but are presented as the available directions with no outside option. \\
\addlinespace
\hline
\addlinespace
\multirow[t]{2}{2.15cm}{Exemplars}
& Rep.
& P186
& Alright, no specific outcomes or decisions needed. Is this meeting more about sharing info, aligning the team, or something else? What's the core value for the attendees here?
& Marks the offered answers as non-exhaustive with ``or something else.'' \\
\addlinespace[2pt]

& Bdry.
& P51
& Nice---surfacing design options and driving consensus. What concrete output are you aiming for by the end---like a chosen design, decision doc, or assigned next steps?
& ``Like'' marks examples, but the absence of an explicit outside option makes the list resemble a closed menu. \\
\bottomrule
\end{tabularx}
\end{table*}

\subsection{Thematic Analysis of Survey Responses}\label{sec:thematicanalysis}

Our reflexive thematic analysis~\cite{Braun2006-sn} focused primarily on 541 substantive open-text responses from 52 treatment participants across surveys. Iterative coding, within-person analysis of 38 participants with three or more substantive responses, and cross-case comparison informed the development of four themes characterizing participants’ experiences with the \mpatwo. Within-person comparisons highlighted how participants’ accounts varied across meeting contexts. Following the treatment analysis, supplementary coding of 336 responses from 62 control participants provided additional context, presented in a brief subsection at the end.

\subsubsection{The Cognitive and Emotional Texture of AI-Assisted Reflection}\label{sec:findings_cogtexture}

AI-assisted pre-meeting reflection was characterized by cognitive clarification and emotional recalibration---though the depth, character, and valence of this experience varied substantially across participants and meetings.

The most commonly reported cognitive shift was one of \textit{ordering}. Participants described gaining structure over thoughts that were previously diffuse or unexamined. P96 expressed this as: \iquote{``helped me to order my thoughts, think about exactly what I wanted to achieve from the meeting and ensure I focussed accordingly''} (P125, P131 described similar structuring). The turn-taking conversational format created conditions for thinking that participants valued, independent of any specific AI insight: 
\begin{quote}
    \iquote{``These questions and the back-and-forth made me think more deeply about each meeting. Why was I even attending? What did I want or anticipate to get out of it? What did others? How could we best use the time in the meeting.''} --- P224
\end{quote}

Beyond ordering, some participants described genuine \textit{questioning}, the reflexive evaluation of the meeting's purpose or necessity. P137 reported that they \iquote{``directly asked some of the questions recommended in the summary, and this caused the leaders on the call to question the necessity of the meeting.''} P134 gained \iquote{``clarity about constraint''}: after realizing that many of their meetings may be inefficient, they concluded that they may still be necessary to achieve P134's higher-level objectives. 

Emotional shifts accompanied the cognitive changes, though not uniformly positive. Several participants described moving from anxiety or uncertainty toward confidence and calm. P41 described the shift: \iquote{``I now have a plan so I will show up more calm, playing less defense and much more open to hearing their plans since I understand what I want the outcome to be.''} P131 added: \iquote{``I am more motivated and less anxious because I am prepared and know what I need to accomplish''} (P171, P187 described similar shifts). P41's shift from \iquote{``playing defense''} to receptive openness is a change in meeting \textit{stance}, in the form of emotional regulation achieved through cognitive structuring.

These positive shifts were not universal. For P97, the reflection generated pressure rather than relief, reporting \iquote{``some anxiety in order to fulfill all the points''}. P165 found that reflection \iquote{``seeded some doubt''} about achieving their meeting goals. P137 reported a split outcome, illustrating how the same reflective process simultaneously increased mastery over one meeting and awareness of powerlessness over another: 
\begin{quote}
    \iquote{``I felt better about the meetings I own, but there was one meeting I couldn't do anything about. I felt worse about that one because I still don't know how to prepare. The meeting owner is cryptic.''}

\end{quote}

Underpinning much of the reported experience was what participants themselves termed a \textit{forcing function} effect for taking time to think. As P224 put it: \iquote{``It's not so much that the tool itself needs to magically bring insights, it's that it creates the space for me to think.''} P188 echoed this: \iquote{``I know I need to prep for meetings\ldots\ it's just that I seldom do. The check-in facilitates this prep time which is very useful''} (P119, P33 used similar language). The intervention closed an intention--action gap: it did not necessarily teach participants to reflect, but created the conditions under which reflection happened.

\subsubsection{Reflection as Articulation: Making the Implicit Explicit}\label{sec:findings-articulation}

The primary cognitive mechanism of AI-assisted reflection was articulation: participants named purposes, goals, and success criteria they already implicitly held but had not previously made explicit.

P125 illustrated the shift: \iquote{``Usually I'm very spontaneous and even when I prepare for a meeting, I prepare `in general', the Meeting Check-In helped me to be prepared `in details'.''} P111 reported that they knew what they were doing, but also that:\iquote{``I was unaware to the degree I prepare for important meetings.''} Rather than changing what P111 does, the tool made visible what they were already doing.

This articulation function shaded into \textit{reinforcement}: validation that existing instincts were sound. P218 experienced \iquote{``a few good reminders I may use in the future''} alongside recognition of their professional skill: \iquote{``most recommendations I was already following.''} The tool's prompt did not specify that its questions or responses should take provocative or contrary positions, but P111 felt that it had value as \iquote{``a devil's advocate to double check my preparedness''}. 

Professional identity mediated whether articulation was experienced as welcome scaffolding or unwanted patronage. P172 rejected the tool across all four reflections, judging it as far too basic for their work: \iquote{``As Sales people we should be prepared for meetings.''} The tool's questions fell below the threshold of intellectual challenge this participant expected, which is arguably a rejection of calibration, not of reflection itself. P132 articulated a paradox: \iquote{``I can see value for those who are less mindful in their work; however those are the same people who might view it as a speedbump.''} 

For a distinct subset of participants, the tool produced something closer to genuine novelty. P178 reported that reflection had revealed a gap in their processes: 
\begin{quote}
    \iquote{``This gave me some new approaches to consider---like following up on cases discussed during a meeting to get the resolution shared with everyone. I had never considered that until the AI asked me how we share the outcomes!''} 
\end{quote}
P68 described a related mechanism: \iquote{``I already had this problem solved previously, just have not thought for this meeting until the check-in questions''}. This was a \textit{knowledge transfer} across the participant's own experience, activated by directed attention.

\subsubsection{How Meeting Context Shapes the Reflective Experience}\label{sec:findings-context}

The value of AI-assisted reflection was sharply context-dependent, and the strongest evidence comes from within-person variation: the same participant described the tool as revelatory for one meeting and irrelevant for the next. Almost two-thirds (24/38) showed markedly different engagement across their four reflections, indicating that meeting context mattered more than individual disposition.

The most consequential contextual factor was the participant's structural relationship to the meeting. When participants organized the meeting, the reflective experience took the form of \textit{architectural problem-solving} in the form of actively restructuring agendas, timing, and participation. For P28, the payoff was concrete: 
\begin{quote}
    \iquote{``This meeting has been problematic for the past 9 months. We had tried everything we could think of to end it on time, and nothing was working. Meeting Check-in helped me get to the point of knowing what to do.''} 
\end{quote}
P137 translated reflection into bilateral preparation; P131 took structural action: \iquote{``I adjusted the meeting to 30 minutes''} while P59 took communicative action: \iquote{``I reached out to the lead and provided additional agenda items.''}

When participants attended someone else's meeting, the experience shifted to \textit{attitudinal preparation} in the form of readying the self rather than redesigning the meeting. P41 exemplified the productive end: preparation that changed emotional stance from defensive to receptive. But the attendee experience could also produce lucid frustration. P119 captured both poles. For leading a meeting: \iquote{``It was a forcing function to do some deep reflection''}. But for attending a CVP's meeting it became: \iquote{``This meeting is always just `open discussion' so it is hard for me to influence the effectiveness''}. P137 experienced productive restructuring for meetings they owned, but \iquote{``felt worse''} about one they couldn't control.

One exception is instructive. P68 was not the meeting organizer, yet experienced deep engagement because the conversation helped them \textit{discover} latent agency: \iquote{``This is not my meeting, not my problem. However, using check-in it became clear that there is a hosting problem and I can solve it.''} In this case, the organizer--attendee distinction may be better understood as a proxy for \textit{perceived agency}. When reflection helped an attendee discover they could act, the experience shifted from passive awareness to active engagement.

The gradient extended to meeting stakes. High-stakes or problematic meetings produced breakthrough engagement, such as genuine restructuring, concrete action, emotional relief. Routine meetings with settled structures produced surface engagement. P28's within-person contrast is instructive: breakthrough insight for a problematic meeting (\iquote{``transformed how I ran this meeting, and now we end on time. It didn't require gradual improvements at all''}), against null value for a routine meeting with \iquote{``a set agenda, purpose is clear and is the same week over week''} (P120, P165, P218 showed the same pattern). The threshold was whether the participant felt they already knew what they needed to know.

\subsubsection{The Boundaries of Individual Reflection in a Collective Activity}\label{sec:findings-collective}

Meetings are inherently social, so individual reflective clarity does not immediately alter collective dynamics. This may limit what pre-meeting reflection can achieve, as expressed by P120 voicing the tension directly: 
\begin{quote}
    \iquote{``I thought this was a great experience, I just wouldn't know how to operationalize it\ldots\ I don't have faith that others would prep for meetings in this fashion and I don't always feel in control of these meetings.''} 
\end{quote}
P137's experience illustrates how social contingency can render individual preparation redundant: 
\begin{quote}
    \iquote{``I was able to modify the agenda to set up a much more efficient flow, in my opinion. However, someone else had also been doing some reflection, and since he offered to do the heavy lifting for the re-write, I didn't use most of my agenda.''} 
\end{quote}

Where concrete transfer from reflection to meeting change did occur, the enabling conditions were specific: the participant was the meeting organizer with full control (P28, P131, P137), the meeting had an identifiable dysfunction (P28's nine-month-old problem, P68's ineffective format), and the insight was immediately actionable. Reflective insight \textit{can} produce downstream change, but only at the intersection of agency, an addressable problem, and opportunity. As P186 acknowledged: \iquote{``The experience was interesting and prompted thinking I would not have otherwise done but didn't materially change things for me.''}

\subsubsection{What the Control Condition Revealed}\label{sec:findings-control}

Control participants completed logistics checklists rather than AI-guided reflective conversations. The most notable finding was a \textit{structured pause effect}: even minimal prompts produced reflective value for a subset of control participants, not through the content of the questions but through the act of pausing to think about a meeting at all. P60 framed it memorably (and P167, P176 described similar effects): 
\begin{quote}
    \iquote{``I think as people we get caught into a cycle of back to back meetings, and the check-in is really a self check-in reminding us that we have agency and need to work our calendar instead of working what the calendar says''} 
\end{quote}

Several control participants reported cognitive shifts comparable to treatment participants despite receiving only logistics prompts. P142 described behavioral change: \iquote{``I've definitely been more intentional about debriefing after meetings with myself.''} P176 reported greater clarity about meeting goals and, in one case, reviewed the attendee list to ensure it was accurate. Negative emotional shifts also appeared, with P110 experiencing increased stress: \iquote{``I am little more apprehensive---as we are already really stretched, and having more meetings we need to prep is just adding to the pile.''} This paralleled the treatment finding that reflection can surface gaps between aspiration and capacity.

Most striking were control participants who spontaneously articulated the treatment they wanted but did not receive. P213 envisioned context-aware coaching, preparation scheduling, and meeting-type-specific guidance, which essentially described the treatment condition. P135 wanted \iquote{``pillars of meeting effectiveness''} rather than logistics. P38 was blunt: \iquote{``The Check-in was useless and patronizing.''} These responses suggest that the control condition functioned for some not as a neutral baseline but as an active experience of frustrated potential. Participants recognized the value of pre-meeting thinking precisely because the logistics questions failed to support it.

\section{Discussion} 

We tested whether AI-assisted prospective reflection on upcoming meetings would improve meeting goal clarity, preparedness, and downstream meeting outcomes. The clearest effects occurred during and immediately after reflection (RQ1): the \mpatwo improved participants' reported goal clarity, preparedness, and understanding of upcoming meetings (§\ref{sec:findings-immediate}), and participants subsequently reported greater ease of reflection, perspective change, and awareness of meeting-related behaviors (§\ref{sec:findings-postsession}). Reflection was deeper when questions targeted implications and consequences and left participants to formulate their own answers (RQ3; §\ref{sec:conv_analysis}). Indeed, participants described the conversation as a forcing function for articulating purposes they had left implicit (RQ4; §\ref{sec:thematicanalysis}). However, evidence that these immediate gains carried into downstream changed preparation practices or meeting effectiveness was limited and mixed (RQ2; §\ref{sec:findings-downstream}). Whether immediate clarity proved useful depended on the meeting's stakes and people's agency to act (RQ4; §\ref{sec:thematicanalysis}).

Together, the findings suggest a three-stage account of AI-assisted prospective reflection: creating an occasion to reflect, supporting productive articulation, and connecting articulation to action and coordination. They also reveal that although prospective reflection can create private clarity, that clarity does not automatically become individual action, shared understanding, or a changed meeting.

\subsubsection{Creating an Occasion to Reflect}
Participants described the \mpatwo as a ``forcing function'' that prompted them to devote time to thinking they recognized as useful but seldom undertook (\S\ref{sec:findings_cogtexture}). Some control participants likewise found that a logistics checklist interrupted their routine and prompted consideration of the upcoming meeting (\S\ref{sec:findings-control}), suggesting that a structured pause can itself carry value. This resonates with reflection research and slow technology, which distinguish creating opportunities for thought from supporting inquiry or transformation \cite{Baumer2015Reflective,hallnas2001slow}. Yet, the \mpatwo’s significant impact on goal clarity, understanding of success criteria, and preparedness relative to this self-paced active control indicate that its benefits extended beyond providing a structured occasion to think. Participants' accounts of making implicit purposes and concerns explicit suggest how the intervention supported the next stage: productive articulation.

\subsubsection{Supporting Productive Articulation}

As §\ref{sec:findings-articulation} shows, participants often did not need the system to generate a novel solution or formulate a goal on their behalf. They needed to articulate what they partly knew but had not yet formulated. This is \textit{productive articulation}: expression that advances understanding of the work, rather than mundane articulation undertaken merely to make an AI system usable \cite{schmidt_articulation_1992,larsenledet2026articulation}. In our study, increased mental demand co-occurred with immediate benefits (\S\ref{sec:findings-postsession}), but effort was perceived as productive only when it helped participants work through something consequential and actionable. Broadly, these findings align with contemporaneous work on AI-assisted conversational reflection for long-term goal-setting in knowledge work \cite{stankowski_design_2026}. 

The conversational form of the \mpatwo played an important role. Enriching prior work on conversational reflection \cite{Bentvelzen2022-yg,Kocielnik2018Workplace}, our content analysis of conversation logs offers insights into both the cognitive focus of conversational reflection in collaborative knowledge work and how AI systems invite reflection. Regarding the former, questions about implications and consequences were consistently associated with deeper reflection than questions about goals and purposes. While articulating goals and purposes was itself frequently reflective---consistent with participants’ accounts (\S\ref{sec:findings-articulation})---considering consequences may further prompt examination of risks and contingencies (as also observed by \cite{huang_ai_2025}). Interestingly, in \citet{stankowski_design_2026}, participants reflecting with AI on long-term work goals less frequently opted to focus on potential risks and contingencies, despite this direction leading to richer insights. Circumventing this `planning fallacy' \cite{thurmer_planning_2015}, the \mpatwo was designed to probe for anticipated challenges.         

More broadly, our analysis further suggests that \textit{how} a reflective question projects its answer space matters. Open-WH questions were associated with more reflective responses than closed forced-choice questions, and questions that supplied a candidate answer were consistently associated with less reflection than questions that left participants to formulate their own. These associations support a specific account of conversational scaffolding: reflective agents should elicit the user's reasoning rather than make ratification of the agent's interpretation the easiest response. 

\subsubsection{Connecting Articulation to Action}

The path from articulation to action depended on the meeting and on the participant's position within it. 
Our findings suggest that the value concentrated where three conditions intersected: the participant had sufficient agency to act on reflective insight (also found in \cite{stankowski_design_2026}), the meeting contained genuine uncertainty or dysfunction, and the participant had not already thoroughly prepared.
 Making an implicit problem explicit may increase preparedness when the user can address it, but can increase frustration when the user lacks the time, authority, or alternatives to do so \cite{Baumer2015Reflective}. 

Of course, our intervention was experienced by just one participant before the meeting, but meetings are collective accomplishments. Our participants could clarify the purpose privately and still be unable to alter the agenda, other attendees' preparation, or the meeting owner's choices (§\ref{sec:findings-collective}). This helps explain why immediate gains did not become reliable downstream effects. Private insight therefore needs a route into both shared mental models \cite{dechurch2010shared} and collective activity. Reflective systems might support that route through editable questions, agenda proposals, preparation notes, or messages that a participant can selectively share. Such designs should support, rather than presume, authority: an attendee may be able to raise a question or prepare a contribution without being entitled to redesign the meeting. The issue may become more consequential as people and AI agents generate more work in parallel. AI can shape collective attention and shared mental models beyond its direct interaction with one person \cite{riedl2026spillover} but systems that accelerate individual production must also preserve time and mechanisms for human alignment.

Overall, the three-stage account suggests that the design and evaluation of reflective AI should therefore attend not only to whether reflection occurs, but to what kind of reflection occurs, for which situations and participants, and what becomes possible afterward. We turn to these and other design implications below. 

\subsection{Design Implications}
Our findings offer several important design implications for future AI systems for prospective reflection and meeting preparation. 

\subsubsection{Invite reflection selectively.}
The goal should not be to insert reflection before every meeting. Routine meetings often gave participants little to work through, while uncertain, consequential, or (persistently) problematic meetings were reported as benefiting from reflective assistance. Systems should let users request reflection and could offer lightweight invitations when a meeting appears to contain unresolved preparation work or potential for disengagement (see also \cite{Houtti2026-ch}). Such invitations should be easy to dismiss and should not infer that a meeting is deficient merely because it is recurring or lacks a detailed agenda. The central design question is how to determine when the user has something consequential and actionable to think through.

\subsubsection{Ground reflection in context without taking control of the frame.}
Participants wanted continuity across recurring meetings and access to relevant histories, including earlier agendas, notes, chats, and unresolved actions. Context could reduce repetitive explanation and help the system ask questions that distinguish the purpose of this meeting from the goals of the surrounding project. Yet greater grounding also increases the risk that the AI will impose a plausible but incorrect interpretation (e.g., see \cite{Abbas2025-cu,abbas2025having}), expose sensitive organizational information, or make users feel surveilled. Context should therefore be progressively disclosed and user-controlled. Contextual grounding should improve the relevance of questions, not authorize the system to decide what the meeting means. This is particularly important for reflective conversation, where the purpose is to develop the user's account rather than secure agreement. 

\subsubsection{Ask participants to express, not merely ratify.}
When the design goal is reflection, the question should leave substantive work for the participant. In our data, closed forced-choice questions and questions that supplied a candidate answer were consistently associated with lower reflection than open-WH questions and questions that supplied no answer. Similarly, recent work finds that people are less motivated to act on AI-authored goals, despite such goals being better formulated \cite{chi_optimized_2026}. Reflective AI should therefore begin by asking participants to formulate purposes, criteria, concerns, or alternatives in their own terms (see also \cite{stankowski_design_2026}). Candidate answers may still help when a participant is stuck or when clarification is needed, but should be introduced \textit{after} an open elicitation, marked as provisional, and enable rejection of the AI's framing. Systems should track what the participant has already established and use follow-up questions to deepen, test, or connect that reasoning.   

\subsubsection{Create a user-controlled bridge from private reflection to collective activity.}
Reflection should not end with a private summary if its value depends on changing a shared meeting. The \mpatwo provided a summary that participants could use to turn selected insights into an agenda proposal, a message to other attendees, or another artifact. These artifacts should be editable, audience-specific, and private by default. Coaching, for example, may warrant greater sharing, as in \citet{huang_ai_2025}, where novice reflections informed mentor preparation through agendas and dashboards. Most importantly, artifacts should also be easily integrated into the collaborative workspace for downstream use. The system should distinguish what the participant can do personally from what requires agreement or authority, offering lower-authority actions such as raising a question or preparing evidence alongside organizer actions such as restructuring the agenda. This approach treats the output as a boundary between private sensemaking and collective coordination. 

\subsubsection{Design for productive effort, closure, and refusal.}
Reflective systems should not optimize only for speed or minimal cognitive load. Some deliberate effort is the point: participants valued being made to articulate purposes and confront uncertainty, and slow technology research establishes the value of creating time for thought \cite{hallnas2001slow}. At the same time, effort is not inherently productive, and people may resist persistent questioning in reflective contexts \cite{stankowski_design_2026,dionne_resisting_2024}. For AI systems in particular, \citet{forshaw_reflection_2026}'s ``reflection penalty'' highlights that users may interpret effortful questioning as inadequate assistance when they expect GenAI to provide answers. The system should show why it is asking questions, and, as the \mpatwo does, recognize when the user has already articulated enough, and provide clear routes to summarize, defer, or stop. Users need to be able to decide that this meeting, this moment, or this line of questioning does not warrant further effort.

\section{Limitations}\label{sec:limitations}

Limitations of the intervention, study design, and measurement qualify our conclusions about AI-assisted reflection and its effects on collaborative work.

\subsubsection{Intervention Design}

The \mpatwo was grounded in calendar metadata and participant-supplied context, but lacked access to broader work context. Requiring participants to articulate this background potentially increased reflective effort and limited the \mpatwo's specificity. Richer grounding could help, but would require safeguards for privacy and user control. Further, although the \mpatwo provided reusable summaries and optional recommendations, its standalone interface impeded accessing reflection and translating it into action. Participants also remained responsible for acting on these outputs and coordinating with others, without support for reconciling perspectives, agreeing on meeting goals, or securing adoption of proposed changes. These practical and collective demands constrained its potential impact, particularly for participants with limited authority over the meeting.

\subsubsection{Outcome Measurement}

Self-reports appropriately captured how prepared participants felt, but we did not independently measure subsequent preparation, meeting behavior, or performance. Post-meeting reports measured downstream outcomes but remain susceptible to recall and attribution biases. We also assessed collective outcomes through one participant's perspective. Reports from multiple attendees and observation of meeting interactions would provide a fuller assessment.

\subsubsection{Attrition and Inferential Uncertainty}

Recruitment fell short of our target of ~100 participants per condition (82 control, 74 treatment), limiting our statistical power. Moreover, like many field deployments, we observed incomplete engagement and survey completion \cite{eden_field_2017}. In line with established approaches for randomized trials \cite{hollis_what_1999}, we estimated the effect of offering the \mpatwo using an intention-to-treat approach, and used multiple imputation and complete-case sensitivity analyses to handle missingness. Substantial missingness, particularly at follow-up, nevertheless limited inference of downstream impact, and estimates could be biased if missingness depended on unobserved factors. The differing results for the preparatory actions outcome underscore this uncertainty. Nonsignificant estimates of downstream effects should not be interpreted as evidence of no effect.

\subsubsection{Intervention Attribution and Control Design}

We designed the active control as a limited addition to usual meeting preparation, giving both groups a concrete activity against which to rate the interaction and its support for reflection, without explicitly scaffolding goal reflection in the control. However, the control was not entirely `business as usual': its questions could themselves prompt reflection, and participants’ responses ranged from appreciation to frustration. We cannot determine how these experiences shaped treatment-control differences. The observed benefits therefore apply relative to this condition, and advantages over alternative reflective support, such as static prompts or generic conversational AI, require future work. 

Relatedly, the experiment evaluated the \mpatwo as a package combining adaptive questioning, flexible input modalities, summaries, and optional recommendations, without isolating individual components’ contributions. Participants’ accounts nevertheless highlighted conversation as a forcing function for taking time to think and articulate (\S\ref{sec:thematicanalysis}).

Lastly, technical difficulties limited our exploratory speech vs. text input modality comparison, prevented analyzing how treatment participants flexibly chose speech vs. text input across turns, and may have attenuated the ITT treatment estimates.

\subsubsection{Exposure, Context, and Generalizability}

We sought to evaluate reflection in authentic preparation contexts. This captured short-term use around real meetings, but not sustained voluntary adoption, durable preparation habits, or benefits beyond initial exposure. Moreover, although encouraged to choose consequential or uncertain meetings, some participants selected routine meetings or lacked suitable opportunities during the study, potentially limiting reflection's added value.

Recruitment from one Western technology company limits transfer across organizational and cultural settings, where meeting practices vary \cite{vanEerde_2015_worldmeetings}. Recent work also highlights the need to broaden reflection in HCI beyond Western, cognition-centered paradigms through alternative epistemological perspectives \cite{Zhu2026-vm}. Our findings are therefore situated within the meeting contexts, participant roles, and opportunities for action represented in this sample.

\subsubsection{Conversational Mechanisms and Coding Limitations}

Our analysis of relationships between AI-generated question features and participants' reflective depth is correlational, rather than causal, as questions were generated adaptively rather than experimentally randomized. Observed associations may reflect prior dialogue, participant engagement, or meeting difficulty, rather than causal effects of particular features. Likewise, analyses with and without response-length adjustment assess sensitivity to length, but cannot disentangle length's roles as an indicator of reflection, a source of rating bias, or a mediator between question features and reflection depth. Moreover, agreement between LLM coding and human judgments was moderate for reflection depth and some question dimensions, and higher-order reflection was rare in the data. 

Finally, although our categories of question formulation were informed by concepts from Conversation Analysis \cite{Stivers2010a}, we did not conduct a full Conversation Analytic sequential analysis. The categories therefore characterize recurring features of question design and their association with response depth, but future research could use sequential analysis to examine how reflection is interactionally accomplished across conversational turns with AI \cite{Porcheron2018Voice}. 

\section{Conclusion}

Generative AI makes it increasingly cheap to produce the materials of work, such as plans, analyses, agendas, summaries, and recommendations. The scarcer capability is collective intentionality: deciding what work is for, which judgments matter, and whether people and AI agents are sufficiently aligned to proceed. Meetings are one important site where this alignment is negotiated. As human–AI work becomes more distributed and accelerated, AI should be designed as infrastructure for judgment, selectively slowing activity down before helping it move faster.

\begin{acks}
We thank all the participants for their time, effort, and feedback, and the wider Microsoft Research Cambridge team for helpful discussions. 
\end{acks}

\bibliographystyle{ACM-Reference-Format}
\bibliography{references}

\appendix
\raggedbottom

\section{Additional Findings}

\subsection{Interactions with Reflection Summary and Optional Recommendations}\label{app:summaryinteractions}

In the \mpatwo, the default summary format was a \textit{`preparation note'} which summarized the three reflective aspects. Across the 296 meetings in the treatment group, participants optionally reformatted the summary for 38 meetings (12.8\%). Among these, the final format was the \textit{preparation note} in 22 (57.9\%), a \textit{to-do} format in 9 (23.7\%), an \textit{email} format in 4 (10.5\%), and a custom format in 3 (7.9\%). Participants copied the summary for subsequent use for 19 meetings (6.4\%). They requested optional recommendations for 96 meetings (32.4\%), and copied them for 8 (2.7\%). `Copying' here only refers to using the provided \textit{copy} button, and not copying or using the summary or recommendations in other undocumented ways in workflows. Indeed, the post-meeting surveys indicate that many participants used the reflection to influence multiple aspects of their downstream meeting workflows (see \autoref{fig:results_postmeetingactions}). 

\subsection{Exploratory Interaction Modality Analysis: Speech vs. Text Input}\label{app:modality}

Within the treatment condition, the first two reflections were randomly assigned to speech-only or text-only input, followed by two reflections with flexible input (\S\ref{methods_treatmentandcontrol}). Speech-to-text failures prevented some participants from completing speech-only reflections, and logging issues precluded analysis of modality choice during flexible-input reflections. The quantitative comparison is therefore restricted to 33 participants with two observations each and should be treated as exploratory. Below, we report within-person differences in interaction telemetry and meeting-readiness ratings, stated modality preferences, and participants' qualitative accounts of each modality.

\subsubsection{Quantitative Comparison of Speech vs. Text Input} 

We explored within-person differences in the experience between the speech and text input modalities among treatment participants. Participant-fixed-effects regressions examined the effect of input modality on interaction duration, user-turn count, total words, mean words per turn, and post-reflection goal clarity, understanding, and preparedness. Models were adjusted for reflection order, scheduled meeting duration, attendee count, and the corresponding pre-reflection rating (pre-preparedness for telemetry outcomes). We report adjusted speech-minus-text differences with 95\% confidence intervals and uncorrected p-values.

Speech-only reflection in the \mpatwo was associated with a higher user word count overall (\(b = 224.13\), \(95\%\,\mathrm{CI}\ [49.82, 398.43]\), \(p = .014\)) and more words per user turn (\(b = 28.56\), \(95\%\,\mathrm{CI}\ [14.77, 42.35]\), \(p < .001\)). There were no significant differences in overall interaction duration (\(b = -2.73\), \(95\%\,\mathrm{CI}\ [-6.11, 0.64]\), \(p = .109\); measured in minutes) or user-message counts (\(b = -1.33\), \(95\%\,\mathrm{CI}\ [-2.82, 0.15]\), \(p = .077\)). Surprisingly, speech-only reflection was associated with lower self-reported meeting preparedness (\(b = -0.31\), \(95\%\,\mathrm{CI}\ [-0.60, -0.01]\), \(p = .041\)), but there was no evidence of differences in goal clarity (\(b = -0.17\), \(95\%\,\mathrm{CI}\ [-0.52, 0.17]\), \(p = .308\)) or understanding (\(b = -0.09\), \(95\%\,\mathrm{CI}\ [-0.35, 0.18]\), \(p = .501\)). Given the technical issues and restricted sample, we interpret these findings cautiously. 

When asked about their preference in the post-session survey, 32 of the 33 participants in the paired-modality subset responded: 13 (41\%) preferred \textit{text only}, 11 (34\%) preferred \textit{speech only}, and 8 (25\%) preferred \textit{both equally}. The broader sample of 51 treatment participants who completed the post-session survey showed the same ordering---although, possibly due to the technical difficulties experienced with the speech-to-text feature---preference for text was more pronounced (55\%), followed by speech (25\%) and equal preference (20\%). Section \ref{sec:findings-modality} further contextualizes participants' experiences with each modality. 

\subsubsection{Participants' Accounts: Balancing Naturalness and Control}\label{sec:findings-modality}

Input modality shaped the cognitive character of reflection, and the process of articulation, beyond simple preference. Text-preferring participants valued its familiarity, comfort, and efficiency. P186 described it as \iquote{``more natural, faster and less awkward''}. Others emphasized the control it offered over wording, partly stemming from \iquote{``more time to think about how [they] wanted to respond''} (P220). Yet, voice-preferring participants also highlighted conversational naturalness, and fuller expression: \iquote{``I can speak more freely''} (P125). P120 reported that voice produced \iquote{``more accurately what was in [their] head, not what the agent gave [them]''}. Those preferring both equally described complementary strengths, including using voice to draft and then \iquote{``refine \& reflect using text''} (P188). Practical considerations also mattered: text accommodated multitasking, helped maintain attention on meeting preparation, and ensured privacy compared to speaking aloud in shared or public spaces. Voice-preferring participants emphasized the lower effort compared to typing. Overall, modality preferences reflected not only different ways of organizing and expressing thoughts, but also the contexts in which reflection took place.   

\subsection{Missingness and Multiple Imputation}\label{app:missingness}
\autoref{tab:missingness-models} shows results of models predicting missingness in the primary outcomes and the post-meeting outcome of action count. Missingness was identical across the three primary outcomes, hence we ran only one model. Missingness for action count did not show meeting-level variation (i.e., participants were either missing all four meeting-level outcomes or not), hence we ran a standard logistic regression, and computed participant-level means for scheduled duration and attendee count. 

The multiple-imputation model included treatment assignment; standardized meeting duration and attendee count; work demands, lack of premeditation, need for cognition, job level, and manager status; pre- and post-reflection preparedness, clarity, and understanding; whether interaction was voice-only; final ratings of helpfulness, mental demands, feelings, perspectives, three items comprising the adapted Technology Reflection scale; post-meeting survey indicators of changed reflection, changed preparation, and willingness to use the tool again; meeting effectiveness; and action count. We imputed data using predictive mean matching: \texttt{2l.pmm} for meeting-level data, and \texttt{2lonly.pmm} for participant-level variables, generating 40 imputations to match the highest missingness of 40\%, and 20 iterations to ensure convergence \cite{white_multiple_2011}. To ensure the appropriateness of imputed data, we examined density plots comparing imputed and raw data, and traces across iterations to confirm that they overlapped and stabilized \cite{wijesuriya_multiple_2025}.

\begin{table}[H]
\centering
\caption{Models predicting outcome missingness}
\label{tab:missingness-models}
\footnotesize
\begin{tabular}{lcc}
\toprule

& \textit{Goal clarity} missingness
& \textit{Action count} missingness \\
\midrule
Intercept
& $-13.771$ [$-32.154$, $4.613$]; $p=.142$
& $-3.562$ [$-7.553$, $0.428$]; $p=.080$ \\

Baseline meeting preparation frequency
& $0.136$ [$-0.867$, $1.138$]; $p=.791$
& $0.018$ [$-0.201$, $0.237$]; $p=.871$ \\

Attendee count
& $-0.010$ [$-0.087$, $0.067$]; $p=.796$
& $0.109$ [$-0.251$, $0.469$]; $p=.554$ \\

Scheduled duration
& $0.024$ [$-0.025$, $0.073$]; $p=.342$
& $0.164$ [$-0.483$, $0.810$]; $p=.620$ \\

Need for cognition
& $0.895$ [$-2.116$, $3.907$]; $p=.560$
& $0.600$ [$-0.024$, $1.224$]; $p=.059$ \\

Lack of premeditation
& $-0.055$ [$-3.465$, $3.356$]; $p=.975$
& $0.001$ [$-0.798$, $0.800$]; $p=.998$ \\

Work demands
& $-0.626$ [$-4.383$, $3.132$]; $p=.744$
& $-0.049$ [$-0.801$, $0.704$]; $p=.899$ \\

Manager
& $0.242$ [$-3.087$, $3.571$]; $p=.887$
& $0.502$ [$-0.275$, $1.280$]; $p=.205$ \\

Job level
& $-0.026$ [$-2.526$, $2.475$]; $p=.984$
& $0.128$ [$-0.473$, $0.730$]; $p=.676$ \\

Treatment
& $0.370$ [$-2.853$, $3.592$]; $p=.822$
& $0.004$ [$-0.730$, $0.738$]; $p=.992$ \\
\midrule
Observations
& 580 meetings (145 participants)
& 145 participants \\

Model
& Mixed-effects logistic regression
& Standard logistic regression \\

\bottomrule
\end{tabular}

\begin{minipage}{0.98\linewidth}
\footnotesize
\textit{Note.} Cells report $\beta$ [95\% Wald CI] and the corresponding
$p$-value. The goal clarity model includes a participant random intercept to account for meeting-level data. As there is no meeting-level variation in action-count missingness, we ran a standard logistic regression, computing participant-level means for attendee count and scheduled duration.
\end{minipage}
\end{table}

\subsection{Full Results: Impact Evaluation}\label{app:cc_results}

\begin{table}[H]
\centering
\caption{Complete-case and multiply imputed linear mixed-effects models for primary meeting readiness outcomes}
\label{tab:post-outcomes-correct-cc}
\tiny
\renewcommand{\arraystretch}{1.25}
\begin{tabularx}{\textwidth}{@{}l>{\raggedright\arraybackslash}X>{\raggedright\arraybackslash}X>{\raggedright\arraybackslash}X@{}}
\toprule
Predictor & Goal Clarity & Preparedness & Understanding of Success Criteria \\
\midrule
Treatment (vs. control) & \textbf{CC}: 0.56 [0.33, 0.79], $p < .001$\newline\textbf{MI}: 0.39 [0.16, 0.61], $p < .001$, $q_{\mathrm{BH}} = 0.002$ & \textbf{CC}: 0.54 [0.30, 0.78], $p < .001$\newline\textbf{MI}: 0.39 [0.14, 0.63], $p = 0.002$, $q_{\mathrm{BH}} = 0.002$ & \textbf{CC}: 0.41 [0.21, 0.60], $p < .001$\newline\textbf{MI}: 0.30 [0.11, 0.49], $p = 0.002$, $q_{\mathrm{BH}} = 0.002$ \\
Pre-meeting outcome & \textbf{CC}: 0.73 [0.68, 0.78], $p < .001$\newline\textbf{MI}: 0.72 [0.67, 0.78], $p < .001$ & \textbf{CC}: 0.71 [0.65, 0.76], $p < .001$\newline\textbf{MI}: 0.70 [0.64, 0.76], $p < .001$ & \textbf{CC}: 0.79 [0.74, 0.84], $p < .001$\newline\textbf{MI}: 0.79 [0.73, 0.84], $p < .001$ \\
Scheduled duration (standardized) & \textbf{CC}: 0.01 [-0.06, 0.09], $p = 0.722$\newline\textbf{MI}: 0.01 [-0.05, 0.08], $p = 0.692$ & \textbf{CC}: 0.04 [-0.03, 0.11], $p = 0.270$\newline\textbf{MI}: 0.04 [-0.03, 0.10], $p = 0.257$ & \textbf{CC}: 0.01 [-0.06, 0.07], $p = 0.815$\newline\textbf{MI}: 0.01 [-0.05, 0.06], $p = 0.773$ \\
Attendee count (standardized) & \textbf{CC}: -0.05 [-0.14, 0.03], $p = 0.181$\newline\textbf{MI}: -0.06 [-0.14, 0.02], $p = 0.170$ & \textbf{CC}: -0.01 [-0.08, 0.07], $p = 0.883$\newline\textbf{MI}: -0.00 [-0.08, 0.08], $p = 0.907$ & \textbf{CC}: -0.04 [-0.11, 0.02], $p = 0.212$\newline\textbf{MI}: -0.03 [-0.10, 0.04], $p = 0.358$ \\
Lack of premeditation & \textbf{CC}: 0.09 [-0.16, 0.35], $p = 0.470$\newline\textbf{MI}: 0.07 [-0.18, 0.31], $p = 0.600$ & \textbf{CC}: 0.05 [-0.21, 0.30], $p = 0.732$\newline\textbf{MI}: 0.02 [-0.26, 0.29], $p = 0.905$ & \textbf{CC}: 0.12 [-0.10, 0.33], $p = 0.275$\newline\textbf{MI}: 0.12 [-0.08, 0.33], $p = 0.246$ \\
Need for cognition & \textbf{CC}: 0.11 [-0.07, 0.28], $p = 0.218$\newline\textbf{MI}: 0.08 [-0.10, 0.26], $p = 0.361$ & \textbf{CC}: 0.03 [-0.15, 0.21], $p = 0.730$\newline\textbf{MI}: 0.02 [-0.17, 0.22], $p = 0.802$ & \textbf{CC}: 0.05 [-0.10, 0.20], $p = 0.490$\newline\textbf{MI}: 0.05 [-0.09, 0.20], $p = 0.478$ \\
Manager & \textbf{CC}: 0.20 [-0.05, 0.45], $p = 0.114$\newline\textbf{MI}: 0.19 [-0.06, 0.43], $p = 0.130$ & \textbf{CC}: 0.11 [-0.15, 0.36], $p = 0.413$\newline\textbf{MI}: 0.09 [-0.17, 0.36], $p = 0.483$ & \textbf{CC}: 0.19 [-0.02, 0.40], $p = 0.081$\newline\textbf{MI}: 0.15 [-0.04, 0.34], $p = 0.111$ \\
Work demands & \textbf{CC}: 0.19 [-0.07, 0.44], $p = 0.148$\newline\textbf{MI}: 0.18 [-0.07, 0.43], $p = 0.150$ & \textbf{CC}: 0.17 [-0.09, 0.43], $p = 0.202$\newline\textbf{MI}: 0.15 [-0.10, 0.41], $p = 0.242$ & \textbf{CC}: 0.14 [-0.07, 0.35], $p = 0.194$\newline\textbf{MI}: 0.15 [-0.05, 0.34], $p = 0.140$ \\
Job level & \textbf{CC}: 0.10 [-0.09, 0.30], $p = 0.289$\newline\textbf{MI}: 0.11 [-0.08, 0.31], $p = 0.250$ & \textbf{CC}: -0.04 [-0.23, 0.16], $p = 0.710$\newline\textbf{MI}: -0.01 [-0.22, 0.20], $p = 0.932$ & \textbf{CC}: -0.01 [-0.17, 0.15], $p = 0.871$\newline\textbf{MI}: -0.01 [-0.17, 0.15], $p = 0.865$ \\
Intercept & \textbf{CC}: -0.69 [-1.95, 0.57], $p = 0.277$\newline\textbf{MI}: -0.43 [-1.62, 0.76], $p = 0.481$ & \textbf{CC}: 0.21 [-1.07, 1.48], $p = 0.748$\newline\textbf{MI}: 0.38 [-0.90, 1.66], $p = 0.556$ & \textbf{CC}: -0.24 [-1.29, 0.82], $p = 0.661$\newline\textbf{MI}: -0.17 [-1.17, 0.83], $p = 0.732$ \\
\midrule
Observations & \textbf{CC}: 454\newline\textbf{MI}: 624 & \textbf{CC}: 454\newline\textbf{MI}: 624 & \textbf{CC}: 454\newline\textbf{MI}: 624 \\
Participants & \textbf{CC}: 121\newline\textbf{MI}: 156 & \textbf{CC}: 121\newline\textbf{MI}: 156 & \textbf{CC}: 121\newline\textbf{MI}: 156 \\
\bottomrule
\end{tabularx}
\begin{minipage}{\textwidth}
\footnotesize\textit{Note.} Each coefficient cell reports $\beta$ [95\% CI], $p$-value for complete-case (CC) and pooled multiple-imputation (MI) analyses. All models include a participant-level random intercept. MI treatment cells additionally report Benjamini--Hochberg $q$-values across the three primary treatment tests; all other $p$-values and all confidence intervals are unadjusted. 
\end{minipage}
\end{table}

\begin{table}[H]
\centering
\caption{Complete-case and multiply imputed OLS models for post-session interaction experience}
\label{tab:experience-cc-mi}
\tiny
\renewcommand{\arraystretch}{1.25}
\begin{tabularx}{\textwidth}{@{}l>{\raggedright\arraybackslash}X>{\raggedright\arraybackslash}X>{\raggedright\arraybackslash}X>{\raggedright\arraybackslash}X@{}}
\toprule
Predictor & Helpfulness & Mental Demand & Perspective change & Feelings change \\
\midrule
Treatment (vs. control) & \textbf{CC}: 1.27 [0.67, 1.87], $p < .001$\newline\textbf{MI}: 0.72 [0.06, 1.37], $p = 0.033$ & \textbf{CC}: 1.18 [0.76, 1.61], $p < .001$\newline\textbf{MI}: 0.90 [0.43, 1.37], $p < .001$ & \textbf{CC}: 1.05 [0.46, 1.64], $p < .001$\newline\textbf{MI}: 1.00 [0.38, 1.62], $p = 0.002$ & \textbf{CC}: 0.81 [0.21, 1.41], $p = 0.008$\newline\textbf{MI}: 0.59 [-0.05, 1.23], $p = 0.068$ \\
Lack of premeditation & \textbf{CC}: -0.09 [-0.74, 0.55], $p = 0.777$\newline\textbf{MI}: -0.07 [-0.73, 0.58], $p = 0.827$ & \textbf{CC}: 0.03 [-0.42, 0.49], $p = 0.883$\newline\textbf{MI}: 0.03 [-0.45, 0.51], $p = 0.891$ & \textbf{CC}: 0.29 [-0.34, 0.92], $p = 0.368$\newline\textbf{MI}: 0.23 [-0.43, 0.89], $p = 0.485$ & \textbf{CC}: 0.21 [-0.43, 0.85], $p = 0.517$\newline\textbf{MI}: 0.13 [-0.49, 0.75], $p = 0.677$ \\
Need for cognition & \textbf{CC}: 0.06 [-0.38, 0.51], $p = 0.778$\newline\textbf{MI}: 0.05 [-0.42, 0.51], $p = 0.837$ & \textbf{CC}: -0.48 [-0.79, -0.17], $p = 0.003$\newline\textbf{MI}: -0.42 [-0.74, -0.09], $p = 0.013$ & \textbf{CC}: 0.11 [-0.32, 0.54], $p = 0.618$\newline\textbf{MI}: 0.20 [-0.25, 0.65], $p = 0.388$ & \textbf{CC}: -0.12 [-0.56, 0.32], $p = 0.598$\newline\textbf{MI}: -0.09 [-0.52, 0.34], $p = 0.677$ \\
Manager & \textbf{CC}: -0.32 [-0.99, 0.34], $p = 0.336$\newline\textbf{MI}: -0.34 [-0.97, 0.29], $p = 0.291$ & \textbf{CC}: -0.13 [-0.59, 0.33], $p = 0.576$\newline\textbf{MI}: -0.16 [-0.65, 0.33], $p = 0.516$ & \textbf{CC}: -0.27 [-0.91, 0.38], $p = 0.418$\newline\textbf{MI}: -0.11 [-0.78, 0.56], $p = 0.743$ & \textbf{CC}: -0.34 [-1.00, 0.32], $p = 0.306$\newline\textbf{MI}: -0.27 [-0.89, 0.34], $p = 0.377$ \\
Work demands & \textbf{CC}: 0.24 [-0.43, 0.91], $p = 0.480$\newline\textbf{MI}: 0.18 [-0.48, 0.84], $p = 0.590$ & \textbf{CC}: 0.47 [0.00, 0.94], $p = 0.048$\newline\textbf{MI}: 0.27 [-0.21, 0.75], $p = 0.262$ & \textbf{CC}: 0.37 [-0.29, 1.02], $p = 0.269$\newline\textbf{MI}: 0.22 [-0.40, 0.84], $p = 0.482$ & \textbf{CC}: 0.33 [-0.33, 1.00], $p = 0.323$\newline\textbf{MI}: 0.09 [-0.52, 0.69], $p = 0.778$ \\
Job level & \textbf{CC}: -0.11 [-0.65, 0.43], $p = 0.691$\newline\textbf{MI}: -0.13 [-0.62, 0.37], $p = 0.615$ & \textbf{CC}: 0.09 [-0.28, 0.47], $p = 0.624$\newline\textbf{MI}: 0.01 [-0.37, 0.39], $p = 0.960$ & \textbf{CC}: -0.26 [-0.79, 0.27], $p = 0.328$\newline\textbf{MI}: -0.24 [-0.76, 0.28], $p = 0.352$ & \textbf{CC}: -0.23 [-0.76, 0.31], $p = 0.404$\newline\textbf{MI}: -0.23 [-0.74, 0.29], $p = 0.382$ \\
Intercept & \textbf{CC}: 0.89 [-2.45, 4.23], $p = 0.598$\newline\textbf{MI}: 1.38 [-1.94, 4.71], $p = 0.411$ & \textbf{CC}: 0.73 [-1.60, 3.07], $p = 0.536$\newline\textbf{MI}: 1.48 [-0.91, 3.87], $p = 0.222$ & \textbf{CC}: -0.43 [-3.70, 2.83], $p = 0.793$\newline\textbf{MI}: -0.18 [-3.23, 2.87], $p = 0.906$ & \textbf{CC}: 0.80 [-2.51, 4.12], $p = 0.632$\newline\textbf{MI}: 1.76 [-1.30, 4.81], $p = 0.255$ \\
\midrule
Participants/Observations & \textbf{CC}: 105\newline\textbf{MI}: 156 & \textbf{CC}: 105\newline\textbf{MI}: 156 & \textbf{CC}: 105\newline\textbf{MI}: 156 & \textbf{CC}: 105\newline\textbf{MI}: 156 \\
\bottomrule
\end{tabularx}
\begin{minipage}{\textwidth}
\footnotesize\textit{Note.} Each coefficient cell reports $\beta$ [95\% CI] and unadjusted $p$-values for complete-case (CC) and pooled multiple-imputation (MI) analyses.
\end{minipage}
\end{table}

\begin{table}[H]
\centering
\caption{Complete-case and multiply imputed OLS models for adapted Technology Reflection Scale items}
\label{tab:technology-reflection-cc-mi}
\tiny
\renewcommand{\arraystretch}{1.25}
\begin{tabularx}{\textwidth}{@{}l>{\raggedright\arraybackslash}X>{\raggedright\arraybackslash}X>{\raggedright\arraybackslash}X@{}}
\toprule
Predictor & Consciousness & Reflection ease & Ongoing support \\
\midrule
Treatment (vs. control) & \textbf{CC}: 0.70 [0.30, 1.09], $p < .001$\newline\textbf{MI}: 0.66 [0.20, 1.11], $p = 0.005$ & \textbf{CC}: 0.83 [0.43, 1.23], $p < .001$\newline\textbf{MI}: 0.69 [0.25, 1.13], $p = 0.003$ & \textbf{CC}: 0.67 [0.28, 1.06], $p < .001$\newline\textbf{MI}: 0.58 [0.15, 1.02], $p = 0.010$ \\
Lack of premeditation & \textbf{CC}: -0.06 [-0.48, 0.36], $p = 0.785$\newline\textbf{MI}: -0.11 [-0.56, 0.35], $p = 0.644$ & \textbf{CC}: -0.29 [-0.72, 0.14], $p = 0.191$\newline\textbf{MI}: -0.32 [-0.77, 0.13], $p = 0.158$ & \textbf{CC}: -0.49 [-0.91, -0.08], $p = 0.021$\newline\textbf{MI}: -0.50 [-0.94, -0.05], $p = 0.029$ \\
Need for cognition & \textbf{CC}: 0.37 [0.08, 0.66], $p = 0.013$\newline\textbf{MI}: 0.36 [0.05, 0.67], $p = 0.024$ & \textbf{CC}: 0.21 [-0.08, 0.51], $p = 0.152$\newline\textbf{MI}: 0.19 [-0.13, 0.51], $p = 0.245$ & \textbf{CC}: 0.18 [-0.10, 0.47], $p = 0.211$\newline\textbf{MI}: 0.17 [-0.15, 0.49], $p = 0.304$ \\
Manager & \textbf{CC}: -0.51 [-0.94, -0.07], $p = 0.022$\newline\textbf{MI}: -0.41 [-0.88, 0.06], $p = 0.090$ & \textbf{CC}: -0.19 [-0.64, 0.25], $p = 0.387$\newline\textbf{MI}: -0.17 [-0.61, 0.28], $p = 0.451$ & \textbf{CC}: -0.55 [-0.97, -0.12], $p = 0.013$\newline\textbf{MI}: -0.49 [-0.96, -0.03], $p = 0.039$ \\
Work demands & \textbf{CC}: 0.17 [-0.27, 0.60], $p = 0.454$\newline\textbf{MI}: 0.12 [-0.38, 0.61], $p = 0.639$ & \textbf{CC}: -0.06 [-0.51, 0.38], $p = 0.778$\newline\textbf{MI}: -0.05 [-0.54, 0.43], $p = 0.823$ & \textbf{CC}: 0.04 [-0.39, 0.47], $p = 0.859$\newline\textbf{MI}: 0.02 [-0.43, 0.47], $p = 0.921$ \\
Job level & \textbf{CC}: -0.05 [-0.40, 0.30], $p = 0.787$\newline\textbf{MI}: -0.02 [-0.39, 0.35], $p = 0.931$ & \textbf{CC}: -0.10 [-0.46, 0.26], $p = 0.580$\newline\textbf{MI}: -0.09 [-0.46, 0.29], $p = 0.647$ & \textbf{CC}: 0.04 [-0.31, 0.39], $p = 0.815$\newline\textbf{MI}: 0.06 [-0.33, 0.45], $p = 0.769$ \\
Intercept & \textbf{CC}: -1.47 [-3.66, 0.71], $p = 0.183$\newline\textbf{MI}: -1.29 [-3.79, 1.21], $p = 0.304$ & \textbf{CC}: 0.39 [-1.84, 2.62], $p = 0.729$\newline\textbf{MI}: 0.47 [-1.97, 2.91], $p = 0.700$ & \textbf{CC}: 0.27 [-1.89, 2.42], $p = 0.807$\newline\textbf{MI}: 0.30 [-2.07, 2.68], $p = 0.800$ \\
\midrule
Participants/Observations & \textbf{CC}: 105\newline\textbf{MI}: 156 & \textbf{CC}: 105\newline\textbf{MI}: 156 & \textbf{CC}: 105\newline\textbf{MI}: 156 \\
\bottomrule
\end{tabularx}
\begin{minipage}{\textwidth}
\footnotesize\textit{Note.} Each coefficient cell reports $\beta$ [95\% CI], unadjusted $p$-values for complete-case (CC) and pooled multiple-imputation (MI) analyses.
\end{minipage}
\end{table}

\begin{table}[H]
\centering
\caption{Complete-case and multiply imputed mixed-effects models for meeting effectiveness and actions taken}
\label{tab:effectiveness-actions-cc-mi}
\tiny
\renewcommand{\arraystretch}{1.25}
\begin{tabularx}{\textwidth}{@{}l>{\raggedright\arraybackslash}X>{\raggedright\arraybackslash}X@{}}
\toprule
Predictor & Meeting effectiveness & Action count \\
\midrule
Treatment (vs. control) & \textbf{CC}: 0.53 [-0.07, 1.13], $p = 0.083$\newline\textbf{MI}: 0.30 [-0.21, 0.81], $p = 0.246$ & \textbf{CC}: 0.76 [0.09, 1.43], $p = 0.027$\newline\textbf{MI}: 0.34 [-0.26, 0.93], $p = 0.262$ \\
Pre-meeting preparedness & \textbf{CC}: 0.00 [-0.07, 0.08], $p = 0.930$\newline\textbf{MI}: -0.01 [-0.09, 0.07], $p = 0.781$ & \textbf{CC}: 0.04 [-0.06, 0.15], $p = 0.428$\newline\textbf{MI}: 0.02 [-0.07, 0.12], $p = 0.669$ \\
Scheduled duration (standardized) & \textbf{CC}: -0.03 [-0.12, 0.06], $p = 0.502$\newline\textbf{MI}: -0.03 [-0.10, 0.05], $p = 0.513$ & \textbf{CC}: 0.02 [-0.06, 0.10], $p = 0.659$\newline\textbf{MI}: 0.01 [-0.06, 0.08], $p = 0.736$ \\
Attendee count (standardized) & \textbf{CC}: -0.06 [-0.16, 0.04], $p = 0.263$\newline\textbf{MI}: -0.04 [-0.15, 0.08], $p = 0.527$ & \textbf{CC}: -0.12 [-0.29, 0.06], $p = 0.195$\newline\textbf{MI}: -0.07 [-0.21, 0.08], $p = 0.386$ \\
Lack of premeditation & \textbf{CC}: 0.06 [-0.59, 0.70], $p = 0.862$\newline\textbf{MI}: -0.06 [-0.59, 0.48], $p = 0.840$ & \textbf{CC}: -0.17 [-0.89, 0.56], $p = 0.652$\newline\textbf{MI}: -0.26 [-0.94, 0.43], $p = 0.460$ \\
Need for cognition & \textbf{CC}: -0.11 [-0.54, 0.32], $p = 0.622$\newline\textbf{MI}: -0.14 [-0.51, 0.22], $p = 0.442$ & \textbf{CC}: -0.00 [-0.49, 0.48], $p = 0.986$\newline\textbf{MI}: 0.00 [-0.44, 0.44], $p = 1.000$ \\
Manager & \textbf{CC}: -0.39 [-1.07, 0.30], $p = 0.264$\newline\textbf{MI}: -0.34 [-0.89, 0.22], $p = 0.231$ & \textbf{CC}: -0.68 [-1.46, 0.09], $p = 0.085$\newline\textbf{MI}: -0.43 [-1.12, 0.27], $p = 0.225$ \\
Work demands & \textbf{CC}: 0.79 [0.14, 1.44], $p = 0.018$\newline\textbf{MI}: 0.48 [-0.03, 0.99], $p = 0.063$ & \textbf{CC}: 1.18 [0.44, 1.91], $p = 0.002$\newline\textbf{MI}: 0.77 [0.16, 1.37], $p = 0.014$ \\
Job level & \textbf{CC}: 0.19 [-0.33, 0.71], $p = 0.461$\newline\textbf{MI}: 0.13 [-0.31, 0.56], $p = 0.567$ & \textbf{CC}: 0.48 [-0.07, 1.04], $p = 0.086$\newline\textbf{MI}: 0.29 [-0.17, 0.75], $p = 0.219$ \\
Intercept & \textbf{CC}: -1.70 [-4.95, 1.56], $p = 0.303$\newline\textbf{MI}: -0.00 [-2.59, 2.59], $p = 1.000$ & \textbf{CC}: -6.15 [-9.91, -2.38], $p = 0.001$\newline\textbf{MI}: -3.84 [-7.07, -0.60], $p = 0.020$ \\
\midrule
Observations & \textbf{CC}: 384\newline\textbf{MI}: 624 & \textbf{CC}: 384\newline\textbf{MI}: 624 \\
Participants & \textbf{CC}: 96\newline\textbf{MI}: 156 & \textbf{CC}: 96\newline\textbf{MI}: 156 \\
\bottomrule
\end{tabularx}
\begin{minipage}{\textwidth}
\footnotesize\textit{Note.} Each coefficient cell reports $\beta$ [95\% CI], unadjusted $p$-values for complete-case (CC) and pooled multiple-imputation (MI) analyses. Effectiveness uses a linear mixed model, whereas Action count uses a Poisson mixed model (its coefficients are log rate ratios). Both models include a participant random intercept.
\end{minipage}
\end{table}

\begin{table}[H]
\centering
\caption{Complete-case and multiply imputed logistic regression models for overall behavioral change outcomes}
\label{tab:followup-binary-cc-mi}
\tiny
\renewcommand{\arraystretch}{1.25}
\begin{tabularx}{\textwidth}{@{}l>{\raggedright\arraybackslash}X>{\raggedright\arraybackslash}X>{\raggedright\arraybackslash}X@{}}
\toprule
Predictor & Reflecting more & Changed preparation & Would use again \\
\midrule
Treatment (vs. control) & \textbf{CC}: 0.60 [-0.36, 1.57], $p = 0.219$\newline\textbf{MI}: 0.45 [-0.42, 1.32], $p = 0.306$ & \textbf{CC}: 0.24 [-0.70, 1.18], $p = 0.617$\newline\textbf{MI}: -0.07 [-0.96, 0.82], $p = 0.872$ & \textbf{CC}: 0.40 [-0.46, 1.27], $p = 0.358$\newline\textbf{MI}: 0.27 [-0.63, 1.18], $p = 0.548$ \\
Lack of premeditation & \textbf{CC}: 0.09 [-0.89, 1.08], $p = 0.852$\newline\textbf{MI}: -0.17 [-1.10, 0.75], $p = 0.712$ & \textbf{CC}: 0.00 [-0.99, 0.99], $p = 0.998$\newline\textbf{MI}: -0.29 [-1.28, 0.70], $p = 0.559$ & \textbf{CC}: 0.57 [-0.37, 1.51], $p = 0.234$\newline\textbf{MI}: 0.27 [-0.62, 1.15], $p = 0.548$ \\
Need for cognition & \textbf{CC}: 0.21 [-0.50, 0.92], $p = 0.563$\newline\textbf{MI}: 0.25 [-0.40, 0.90], $p = 0.446$ & \textbf{CC}: 0.47 [-0.27, 1.21], $p = 0.211$\newline\textbf{MI}: 0.29 [-0.39, 0.98], $p = 0.397$ & \textbf{CC}: 0.28 [-0.35, 0.91], $p = 0.382$\newline\textbf{MI}: 0.21 [-0.40, 0.81], $p = 0.499$ \\
Manager & \textbf{CC}: -0.82 [-1.89, 0.26], $p = 0.137$\newline\textbf{MI}: -0.48 [-1.47, 0.50], $p = 0.331$ & \textbf{CC}: -0.73 [-1.80, 0.35], $p = 0.184$\newline\textbf{MI}: -0.53 [-1.51, 0.45], $p = 0.286$ & \textbf{CC}: -0.32 [-1.31, 0.67], $p = 0.526$\newline\textbf{MI}: -0.12 [-1.04, 0.80], $p = 0.793$ \\
Work demands & \textbf{CC}: 0.45 [-0.61, 1.51], $p = 0.407$\newline\textbf{MI}: 0.37 [-0.53, 1.28], $p = 0.413$ & \textbf{CC}: 0.71 [-0.33, 1.76], $p = 0.180$\newline\textbf{MI}: 0.37 [-0.57, 1.32], $p = 0.432$ & \textbf{CC}: 0.13 [-0.80, 1.06], $p = 0.781$\newline\textbf{MI}: -0.26 [-1.10, 0.58], $p = 0.541$ \\
Job level & \textbf{CC}: -0.25 [-1.06, 0.56], $p = 0.545$\newline\textbf{MI}: -0.02 [-0.75, 0.71], $p = 0.959$ & \textbf{CC}: 0.20 [-0.62, 1.02], $p = 0.633$\newline\textbf{MI}: 0.16 [-0.53, 0.84], $p = 0.649$ & \textbf{CC}: -0.53 [-1.29, 0.24], $p = 0.178$\newline\textbf{MI}: -0.43 [-1.25, 0.40], $p = 0.301$ \\
Intercept & \textbf{CC}: -1.57 [-7.13, 3.99], $p = 0.580$\newline\textbf{MI}: -1.61 [-6.26, 3.03], $p = 0.490$ & \textbf{CC}: -4.84 [-10.33, 0.65], $p = 0.084$\newline\textbf{MI}: -2.17 [-7.30, 2.97], $p = 0.400$ & \textbf{CC}: -1.54 [-6.23, 3.14], $p = 0.518$\newline\textbf{MI}: 0.33 [-4.06, 4.71], $p = 0.882$ \\
\midrule
Participants/Observations & \textbf{CC}: 85\newline\textbf{MI}: 156 & \textbf{CC}: 82\newline\textbf{MI}: 156 & \textbf{CC}: 96\newline\textbf{MI}: 156 \\
\bottomrule
\end{tabularx}
\begin{minipage}{\textwidth}
\footnotesize\textit{Note.} Each coefficient cell reports $\beta$ [95\% CI], unadjusted $p$-values for complete-case (CC) and pooled multiple-imputation (MI) analyses. Coefficients are log odds.
\end{minipage}
\end{table}

\subsection{Full Results: AI-Generated Question Features and Reflective Depth}\label{app:ai-question-features}

\begin{table}[H]
\centering
\caption{Full cumulative link mixed-model estimates for cognitive focus and participants' reflection depth}
\label{tab:cognitive-focus-clmm-full}
\footnotesize
\setlength{\tabcolsep}{2.5pt}
\renewcommand{\arraystretch}{0.94}
\begin{tabular}{@{}p{4.1cm}ccc@{\hspace{0.25cm}}ccc@{}}
\toprule
& \multicolumn{3}{c}{Without response word count}
& \multicolumn{3}{c}{With response word count} \\
\cmidrule(lr){2-4}\cmidrule(lr){5-7}
& OR / cutpoint & 95\% CI & $p$
& OR / cutpoint & 95\% CI & $p$ \\
\midrule
\multicolumn{7}{@{}l}{\textbf{Cognitive focus} \textit{(reference: Goals/Purposes)}} \\
\quad Assumptions & 0.67 & [0.48, 0.93] & .016$^{*}$ & 1.03 & [0.73, 1.44] & .881 \\
\quad Implications/Consequences & 1.52 & [1.03, 2.24] & .033$^{*}$ & 2.00 & [1.35, 2.97] & $<.001^{***}$ \\
\quad Inferences/Conclusions & 0.58 & [0.25, 1.33] & .199 & 0.93 & [0.42, 2.09] & .864 \\
\quad Information/Data & 0.79 & [0.57, 1.08] & .138 & 0.91 & [0.66, 1.26] & .588 \\
\quad Viewpoints/Perspectives & 0.61 & [0.37, 1.00] & .049$^{*}$ & 0.92 & [0.55, 1.52] & .735 \\
\addlinespace
\multicolumn{7}{@{}l}{\textbf{Covariates}} \\
\quad Work demands ($z$) & 0.94 & [0.76, 1.16] & .557 & 0.97 & [0.85, 1.12] & .723 \\
\quad Premeditation deficit ($z$) & 0.95 & [0.76, 1.19] & .675 & 0.99 & [0.85, 1.14] & .839 \\
\quad Need for cognition ($z$) & 1.16 & [0.91, 1.46] & .226 & 1.01 & [0.87, 1.17] & .912 \\
\quad Job level & 0.99 & [0.71, 1.38] & .946 & 0.92 & [0.74, 1.14] & .450 \\
\quad Manager status & 1.10 & [0.72, 1.68] & .647 & 1.43 & [1.08, 1.88] & .011$^{*}$ \\
\quad Attendee count ($z$) & 1.06 & [0.86, 1.32] & .572 & 0.93 & [0.80, 1.08] & .335 \\
\quad Scheduled duration ($z$) & 0.67 & [0.34, 1.30] & .238 & 0.63 & [0.39, 1.00] & .052$^{+}$ \\
\quad Pre-meeting preparedness & 1.00 & [0.88, 1.12] & .947 & 0.99 & [0.91, 1.08] & .795 \\
\quad Response word count ($z$) & --- & --- & --- & 9.53 & [7.40, 12.28] & $<.001^{***}$ \\
\quad Turn order & 0.95 & [0.91, 0.98] & .002$^{**}$ & 1.00 & [0.97, 1.04] & .931 \\
\addlinespace
\multicolumn{7}{@{}l}{\textbf{Thresholds}} \\
\quad \textit{R0$\mid$R1 threshold} & \textit{-0.68} & \textit{[-1.58, 0.21]} & \textit{.135} & \textit{-0.51} & \textit{[-1.12, 0.11]} & \textit{.107} \\
\quad \textit{R1$\mid$R2 threshold} & \textit{1.84} & \textit{[0.94, 2.75]} & \textit{$<.001^{***}$} & \textit{2.62} & \textit{[1.97, 3.27]} & \textit{$<.001^{***}$} \\
\quad \textit{R2$\mid$R3 threshold} & \textit{4.65} & \textit{[3.59, 5.71]} & \textit{$<.001^{***}$} & \textit{8.17} & \textit{[6.60, 9.74]} & \textit{$<.001^{***}$} \\

\bottomrule
\end{tabular}
\vspace{3pt}
\begin{minipage}{\linewidth}
\scriptsize
\textit{Note.} OR = odds ratio; CI = confidence interval.
Both models used $N=1{,}379$ responses and included participant and meeting
random intercepts. ORs above 1 indicate greater odds of higher reflection
depth. Variables marked $z$ were standardized; other numeric predictors
are reported per one-unit increase. Thresholds are cumulative-logit
cutpoints, not ORs. CIs are 95\% Wald intervals; $p$ values are two-sided
Wald tests. Significance markers: $^{+}p<.10$, $^{*}p<.05$,
$^{**}p<.01$, $^{***}p<.001$.
\end{minipage}
\end{table}

\begin{table}[H]
\centering
\caption{Full cumulative link mixed-model estimates for interrogative form and participants' reflection depth}
\label{tab:interrogative-form-clmm-full}
\footnotesize
\setlength{\tabcolsep}{2.5pt}
\renewcommand{\arraystretch}{0.94}
\begin{tabular}{@{}p{4.1cm}ccc@{\hspace{0.25cm}}ccc@{}}
\toprule
& \multicolumn{3}{c}{Without response word count}
& \multicolumn{3}{c}{With response word count} \\
\cmidrule(lr){2-4}\cmidrule(lr){5-7}
& OR / cutpoint & 95\% CI & $p$
& OR / cutpoint & 95\% CI & $p$ \\
\midrule
\multicolumn{7}{@{}l}{\textbf{Interrogative form} \textit{(reference: open \textit{wh}-question)}} \\
\quad Forced-choice closed & 0.43 & [0.32, 0.57] & $<.001^{***}$ & 0.60 & [0.45, 0.81] & $<.001^{***}$ \\
\quad Forced-choice open & 0.54 & [0.21, 1.42] & .213 & 0.87 & [0.33, 2.25] & .766 \\
\quad Polar yes/no & 0.49 & [0.37, 0.64] & $<.001^{***}$ & 0.82 & [0.62, 1.07] & .140 \\
\addlinespace
\multicolumn{7}{@{}l}{\textbf{Covariates}} \\
\quad Work demands ($z$) & 0.93 & [0.75, 1.15] & .510 & 0.97 & [0.84, 1.12] & .658 \\
\quad Premeditation deficit ($z$) & 0.94 & [0.75, 1.18] & .612 & 0.97 & [0.84, 1.13] & .709 \\
\quad Need for cognition ($z$) & 1.15 & [0.91, 1.46] & .246 & 1.01 & [0.86, 1.18] & .891 \\
\quad Job level & 0.98 & [0.70, 1.38] & .906 & 0.92 & [0.74, 1.15] & .484 \\
\quad Manager status & 1.09 & [0.71, 1.67] & .701 & 1.40 & [1.06, 1.86] & .019$^{*}$ \\
\quad Attendee count ($z$) & 1.04 & [0.84, 1.29] & .715 & 0.92 & [0.79, 1.07] & .276 \\
\quad Scheduled duration ($z$) & 0.67 & [0.34, 1.30] & .234 & 0.65 & [0.40, 1.04] & .072$^{+}$ \\
\quad Pre-meeting preparedness & 1.02 & [0.91, 1.15] & .723 & 1.00 & [0.92, 1.10] & .935 \\
\quad Response word count ($z$) & --- & --- & --- & 8.84 & [6.89, 11.34] & $<.001^{***}$ \\
\quad Turn order & 0.96 & [0.93, 0.99] & .019$^{*}$ & 1.01 & [0.98, 1.04] & .469 \\
\addlinespace
\multicolumn{7}{@{}l}{\textbf{Thresholds}} \\
\quad \textit{R0$\mid$R1 threshold} & \textit{-0.84} & \textit{[-1.74, 0.07]} & \textit{.071$^{+}$} & \textit{-0.63} & \textit{[-1.26, -0.01]} & \textit{.048$^{*}$} \\
\quad \textit{R1$\mid$R2 threshold} & \textit{1.72} & \textit{[0.81, 2.64]} & \textit{$<.001^{***}$} & \textit{2.48} & \textit{[1.83, 3.13]} & \textit{$<.001^{***}$} \\
\quad \textit{R2$\mid$R3 threshold} & \textit{4.53} & \textit{[3.46, 5.60]} & \textit{$<.001^{***}$} & \textit{7.80} & \textit{[6.32, 9.28]} & \textit{$<.001^{***}$} \\

\bottomrule
\end{tabular}
\vspace{3pt}
\begin{minipage}{\linewidth}
\scriptsize
\textit{Note.} OR = odds ratio; CI = confidence interval.
Both models used $N=1{,}379$ responses and included participant and meeting
random intercepts. ORs above 1 indicate greater odds of higher reflection
depth. Variables marked $z$ were standardized; other numeric predictors
are reported per one-unit increase. Thresholds are cumulative-logit
cutpoints, not ORs. CIs are 95\% Wald intervals; $p$ values are two-sided
Wald tests. Significance markers: $^{+}p<.10$, $^{*}p<.05$,
$^{**}p<.01$, $^{***}p<.001$.
\end{minipage}
\end{table}

\begin{table}[H]
\centering
\caption{Full cumulative link mixed-model estimates for framing openness and participants' reflection depth}
\label{tab:framing-openness-clmm-full}
\footnotesize
\setlength{\tabcolsep}{2.5pt}
\renewcommand{\arraystretch}{0.94}
\begin{tabular}{@{}p{4.1cm}ccc@{\hspace{0.25cm}}ccc@{}}
\toprule
& \multicolumn{3}{c}{Without response word count}
& \multicolumn{3}{c}{With response word count} \\
\cmidrule(lr){2-4}\cmidrule(lr){5-7}
& OR / cutpoint & 95\% CI & $p$
& OR / cutpoint & 95\% CI & $p$ \\
\midrule
\multicolumn{7}{@{}l}{\textbf{Framing openness} \textit{(reference: open)}} \\
\quad Characterising & 0.77 & [0.52, 1.14] & .195 & 1.29 & [0.85, 1.94] & .229 \\
\quad Echoes participant frame & 0.94 & [0.67, 1.30] & .689 & 1.62 & [1.15, 2.30] & .006$^{**}$ \\
\addlinespace
\multicolumn{7}{@{}l}{\textbf{Covariates}} \\
\quad Work demands ($z$) & 0.95 & [0.77, 1.17] & .616 & 0.98 & [0.85, 1.13] & .755 \\
\quad Premeditation deficit ($z$) & 0.95 & [0.76, 1.19] & .637 & 0.98 & [0.84, 1.13] & .742 \\
\quad Need for cognition ($z$) & 1.14 & [0.90, 1.44] & .265 & 1.00 & [0.85, 1.16] & .952 \\
\quad Job level & 0.97 & [0.70, 1.36] & .880 & 0.92 & [0.74, 1.14] & .448 \\
\quad Manager status & 1.09 & [0.72, 1.66] & .685 & 1.44 & [1.09, 1.91] & .010$^{**}$ \\
\quad Attendee count ($z$) & 1.06 & [0.86, 1.31] & .601 & 0.92 & [0.79, 1.07] & .258 \\
\quad Scheduled duration ($z$) & 0.69 & [0.36, 1.34] & .276 & 0.65 & [0.40, 1.04] & .074$^{+}$ \\
\quad Pre-meeting preparedness & 1.00 & [0.89, 1.12] & .976 & 0.99 & [0.91, 1.08] & .851 \\
\quad Response word count ($z$) & --- & --- & --- & 9.69 & [7.52, 12.49] & $<.001^{***}$ \\
\quad Turn order & 0.95 & [0.92, 0.98] & .003$^{**}$ & 1.00 & [0.97, 1.03] & .949 \\
\addlinespace
\multicolumn{7}{@{}l}{\textbf{Thresholds}} \\
\quad \textit{R0$\mid$R1 threshold} & \textit{-0.67} & \textit{[-1.58, 0.24]} & \textit{.150} & \textit{-0.21} & \textit{[-0.87, 0.46]} & \textit{.543} \\
\quad \textit{R1$\mid$R2 threshold} & \textit{1.83} & \textit{[0.91, 2.75]} & \textit{$<.001^{***}$} & \textit{2.91} & \textit{[2.22, 3.61]} & \textit{$<.001^{***}$} \\
\quad \textit{R2$\mid$R3 threshold} & \textit{4.61} & \textit{[3.54, 5.69]} & \textit{$<.001^{***}$} & \textit{8.41} & \textit{[6.84, 9.97]} & \textit{$<.001^{***}$} \\

\bottomrule
\end{tabular}
\vspace{3pt}
\begin{minipage}{\linewidth}
\scriptsize
\textit{Note.} OR = odds ratio; CI = confidence interval.
Both models used $N=1{,}379$ responses and included participant and meeting
random intercepts. ORs above 1 indicate greater odds of higher reflection
depth. Variables marked $z$ were standardized; other numeric predictors
are reported per one-unit increase. Thresholds are cumulative-logit
cutpoints, not ORs. CIs are 95\% Wald intervals; $p$ values are two-sided
Wald tests. Significance markers: $^{+}p<.10$, $^{*}p<.05$,
$^{**}p<.01$, $^{***}p<.001$.
\end{minipage}
\end{table}

\begin{table}[H]
\centering
\caption{Full cumulative link mixed-model estimates for candidate answer provision and participants' reflection depth}
\label{tab:candidate-answer-provision-clmm-full}
\footnotesize
\setlength{\tabcolsep}{2.5pt}
\renewcommand{\arraystretch}{0.94}
\begin{tabular}{@{}p{4.1cm}ccc@{\hspace{0.25cm}}ccc@{}}
\toprule
& \multicolumn{3}{c}{Without response word count}
& \multicolumn{3}{c}{With response word count} \\
\cmidrule(lr){2-4}\cmidrule(lr){5-7}
& OR / cutpoint & 95\% CI & $p$
& OR / cutpoint & 95\% CI & $p$ \\
\midrule
\multicolumn{7}{@{}l}{\textbf{Candidate answer provision} \textit{(reference: no candidate answer)}} \\
\quad Exemplars & 0.89 & [0.61, 1.30] & .542 & 0.88 & [0.60, 1.29] & .511 \\
\quad Candidate answer provided & 0.50 & [0.39, 0.65] & $<.001^{***}$ & 0.64 & [0.49, 0.83] & $<.001^{***}$ \\
\addlinespace
\multicolumn{7}{@{}l}{\textbf{Covariates}} \\
\quad Work demands ($z$) & 0.94 & [0.76, 1.16] & .545 & 0.97 & [0.84, 1.12] & .677 \\
\quad Premeditation deficit ($z$) & 0.95 & [0.76, 1.19] & .667 & 0.97 & [0.84, 1.13] & .725 \\
\quad Need for cognition ($z$) & 1.16 & [0.92, 1.46] & .210 & 1.01 & [0.86, 1.18] & .915 \\
\quad Job level & 0.98 & [0.70, 1.36] & .890 & 0.92 & [0.74, 1.15] & .453 \\
\quad Manager status & 1.04 & [0.68, 1.59] & .855 & 1.38 & [1.05, 1.83] & .023$^{*}$ \\
\quad Attendee count ($z$) & 1.06 & [0.86, 1.32] & .576 & 0.92 & [0.80, 1.07] & .289 \\
\quad Scheduled duration ($z$) & 0.68 & [0.35, 1.33] & .262 & 0.65 & [0.41, 1.04] & .071$^{+}$ \\
\quad Pre-meeting preparedness & 1.01 & [0.89, 1.13] & .925 & 1.00 & [0.92, 1.09] & .986 \\
\quad Response word count ($z$) & --- & --- & --- & 8.98 & [7.02, 11.50] & $<.001^{***}$ \\
\quad Turn order & 0.95 & [0.92, 0.98] & $<.001^{***}$ & 1.01 & [0.98, 1.04] & .590 \\
\addlinespace
\multicolumn{7}{@{}l}{\textbf{Thresholds}} \\
\quad \textit{R0$\mid$R1 threshold} & \textit{-0.78} & \textit{[-1.68, 0.12]} & \textit{.088$^{+}$} & \textit{-0.64} & \textit{[-1.26, -0.01]} & \textit{.045$^{*}$} \\
\quad \textit{R1$\mid$R2 threshold} & \textit{1.75} & \textit{[0.85, 2.65]} & \textit{$<.001^{***}$} & \textit{2.47} & \textit{[1.82, 3.12]} & \textit{$<.001^{***}$} \\
\quad \textit{R2$\mid$R3 threshold} & \textit{4.55} & \textit{[3.49, 5.61]} & \textit{$<.001^{***}$} & \textit{7.83} & \textit{[6.35, 9.32]} & \textit{$<.001^{***}$} \\

\bottomrule
\end{tabular}
\vspace{3pt}
\begin{minipage}{\linewidth}
\scriptsize
\textit{Note.} OR = odds ratio; CI = confidence interval.
Both models used $N=1{,}379$ responses and included participant and meeting
random intercepts. ORs above 1 indicate greater odds of higher reflection
depth. Variables marked $z$ were standardized; other numeric predictors
are reported per one-unit increase. Thresholds are cumulative-logit
cutpoints, not ORs. CIs are 95\% Wald intervals; $p$ values are two-sided
Wald tests. Significance markers: $^{+}p<.10$, $^{*}p<.05$,
$^{**}p<.01$, $^{***}p<.001$.
\end{minipage}
\end{table}

\section{Additional Methods Details}
\label{app:methods}

\subsection{Meeting Characteristics}

\begin{figure}[H]
    \centering
    \includegraphics[width=\linewidth]{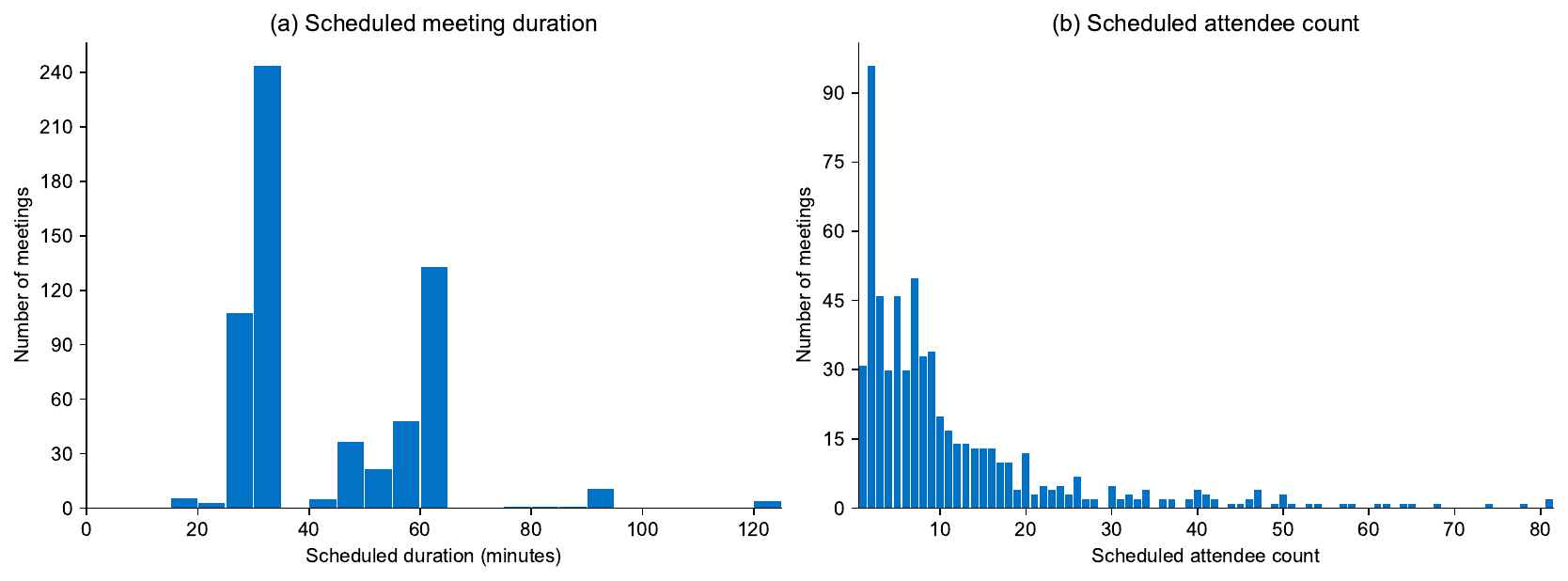}
    \caption{Scheduled meeting duration (left) and invited attendee count (right) across the 624 meeting dataset.}
    \Description{Two histograms show scheduled meeting duration and invited attendee count. Durations cluster around common scheduling intervals. Most meetings have relatively few invitees, while a long right tail represents meetings with much larger attendee lists.}
    \label{fig:meetingcharacteristics}
\end{figure}

\subsection{Control Condition Prompts and Response Options}\label{app:control_questions}

In the control condition, participants interacted with a set of fixed, hard-coded questions designed to mirror the structure and length of the MPA interaction without eliciting reflection. Each session consisted of five sequential questions related to logistical aspects of the upcoming meeting. To reduce repetitiveness while maintaining consistency in content, four semantically equivalent variants of the question set were used across sessions.

\subsubsection{Session 1}
\leavevmode
\begingroup
\footnotesize
\begin{enumerate}
    \item Does the time of this meeting still work for you?
    \item Got it. Do you expect the meeting to start on time?
    \item Understood. Do you plan attending in-person or remotely?
    \item Okay. Are all the attendees listed correctly?
    \item Noted. If you will need to be screen sharing during the meeting, is your computer ready for that?
\end{enumerate}
\par\endgroup

\subsubsection{Session 2}
\leavevmode
\begingroup
\footnotesize
\begin{enumerate}
    \item Is this meeting time still convenient for you?
    \item Alright. Are you anticipating the meeting will begin on time?
    \item Noted. Will you be joining in-person or remotely?
    \item Got it. Is the attendee list accurate?
    \item Alright. Is your computer set up and ready for screen sharing, if needed?
\end{enumerate}
\par\endgroup

\subsubsection{Session 3}
\leavevmode
\begingroup
\footnotesize
\begin{enumerate}
    \item Does the scheduled time still fit into your calendar?
    \item Okay. Do you think the meeting will start as scheduled?
    \item Got it. Can you confirm whether your attendance will be in-person or remote?
    \item Understood. Have all the right people been invited?
    \item Noted. Will your device be prepared to share your screen during the meeting?
\end{enumerate}
\par\endgroup

\subsubsection{Session 4}
\leavevmode
\begingroup
\footnotesize
\begin{enumerate}
    \item Will this time still work with your schedule?
    \item Got it. Should we plan on the meeting starting right on time?
    \item Noted. Will you be there in-person or connecting remotely?
    \item Alright. Does the attendee list look correct?
    \item Okay. Have you checked that screen sharing will work on your computer?
\end{enumerate}
\par\endgroup

\subsubsection{Response Options}

Participants responded to each question using predefined multiple-choice buttons. Response options were consistent across sessions and varied slightly by question type:

\begin{itemize}
    \item \textbf{General logistical questions (Questions 1, 2, and 4):} Yes, No, Not Sure
    \item \textbf{Attendance format (Question 3):} In-Person, Remote, Not Sure
    \item \textbf{Screen sharing readiness (Question 5):} Yes, No, Not Needed
\end{itemize}

\subsection{Survey Instruments}
\label{appendix:surveys}

\subsubsection{Onboarding Survey}
\label{app:onboarding}
\leavevmode
\begingroup
\footnotesize

\begin{enumerate}

    \item \textbf{This study requires you to have at least four upcoming work meetings in the next 1--2 weeks that you feel are \emph{important}, or \emph{unfamiliar} to you, or that you \emph{want to go well}.}

    Unfortunately, if you do not have four of such meetings, you are not able to participate right now.  

    \textbf{Do you have at least four of such work meetings in the next 1--2 weeks?}

    \begin{itemize}
        \item Yes
        \item No
    \end{itemize}

    \item \textbf{In the past three months, excluding “town hall” meetings, what proportion of your overall work meetings…}

    Response scale (for each item):  
    \textit{None or almost none of them; A few of them; Less than half of them; About half of them;  
    More than half of them; Most of them; All or almost all of them}

    \begin{itemize}
        \item …had a clear goal or purpose which was communicated in advance?
        \item …involved people outside of [the company]?
        \item …did you lead and/or organise?
    \end{itemize}

    \item \textbf{Thinking about meetings that you organize:}

    When reading the following statements, please refer to your own observations of your behaviour over the last month.  
    Using the scale, indicate how often you think or act in the particular capacity indicated by the statement.

    \textit{Before a meeting you are organizing, how often do you…}

    Response scale (for each item):  
    \textit{Never or almost never; For some of my meetings; For less than half of my meetings;  
    For about half of my meetings; For more than half of my meetings;  
    For most of my meetings; Always or almost always.}

    \begin{itemize}
        \item …feel personally clear on the meeting’s goals?
        \item …communicate about the meeting’s goals with other attendees?
        \item …spend time preparing?
        \item …use AI-based tools to help you prepare?
    \end{itemize}

    \item \textbf{Which of the following do you typically do when preparing for a meeting you are organizing, if any?}  
    (Select all that apply)

    \begin{itemize}
        \item Create and share an agenda in advance
        \item Clarify goals or desired outcomes
        \item Assign roles or tasks (e.g., note-taker, facilitator)
        \item Prepare discussion prompts or slides
        \item Follow up with participants before the meeting
        \item None of the above
        \item Other
    \end{itemize}

    \item \textbf{For what purposes have you used AI tools when preparing for meetings, if any?}  
    (Select all that apply)

    \begin{itemize}
        \item Drafting agendas
        \item Generating talking points
        \item Brainstorming or organizing ideas
        \item Writing follow-up emails or prep messages
        \item None of the above
        \item Other
    \end{itemize}

    \item \textbf{The following questions ask about your work demands over the previous 3 months.}

    \textit{If you did not work over the previous 3 months, answer for the last months that you did work.}

      Response scale (for each item): \textit{ Never/hardly ever; Rarely; Sometimes; Often; Always.}

    \begin{itemize}
        \item …have time to complete all your work tasks?
        \item …get behind with your work?
        \item …have to work very fast?
        \item …work at a high pace throughout the day?
    \end{itemize}

    \item \textbf{Below are a number of statements that describe ways in which people act and think.}

    \textit{For each statement, please indicate how much you think the statement describes you.}

    Response scale (for each item):
    \textit{Strongly disagree; Disagree somewhat; Agree somewhat; Strongly Agree.}

    \begin{itemize}
        \item My thinking is usually careful and purposeful.
        \item I like to stop and think things over before I do them.
        \item I tend to value and follow a rational, “sensible” approach to things.
        \item I usually think carefully before doing anything.
    \end{itemize}

    \item \textbf{Below are a number of statements that describe ways in which people act and think.}

    \textit{For each statement, please indicate how much you think the statement describes you.}

        Response scale (for each item):   
    \textit{(1) Extremely uncharacteristic of me; (2); (3); (4); (5) Extremely characteristic of me.}

    \begin{itemize}
        \item I would prefer complex to simple problems.
        \item I like to have the responsibility of handling a situation that requires a lot of thinking.
        \item Thinking is not my idea of fun.
        \item I would rather do something that requires little thought than something that is sure to challenge my thinking abilities.
        \item I really enjoy a task that involves coming up with new solutions to problems.
        \item I would prefer a task that is intellectual, difficult, and important to one that is somewhat important but does not require much thought.
    \end{itemize}

    \item \textbf{What is your age?}
    \begin{itemize}
        \item 18–29
        \item 30–44
        \item 45–59
        \item 60 and over
        \item Prefer not to answer
    \end{itemize}

    \item \textbf{What is your gender?}
    \begin{itemize}
        \item Man
        \item Woman
        \item Non-binary / gender-diverse
        \item Prefer not to answer
        \item Other
    \end{itemize}

    \item \textbf{Which high-level description best suits your primary functional work area?}

    \begin{itemize}
        \item Accounting, Finance, and Purchasing
        \item Administration/Management/Operations/Strategy
        \item Customer Support
        \item Distribution
        \item Human Resources
        \item Technical (incl. IT) and RE\&F Support
        \item Legal
        \item Marketing/Promotion
        \item Product Development
        \item Research
        \item Sales
    \end{itemize}

    \item \textbf{Which of the following most accurately reflects your role?}

    \begin{itemize}
        \item Manager
        \item I lead a group but I'm not a manager
        \item Individual contributor
    \end{itemize}

    \item \textbf{Which of the following most accurately reflects your current job level?}

    \begin{itemize}
        \item Above Principal
        \item Principal
        \item Senior
        \item Early career
    \end{itemize}

    \item \textbf{Do you have any other relevant information about your job role that you'd like to share?}

    \textit{Please do not include any personal information.}

    (Free text)

    \item \textbf{Do you have any other information or feedback that you'd like to share?}

    \textit{Please do not include any personal information.}

    (Free text)

\end{enumerate}

\par\endgroup
\subsubsection{Pre-Reflection Survey (Three Items)}
\label{app:prereflection}
\leavevmode
\begingroup
\footnotesize

For each selected meeting, participants rated the following items prior to interacting with the MPA (6-point Likert scales):

\begin{enumerate}
    \item "How clear is your understanding of the goals for this meeting"
    (1 = Not at all clear, 6 = Extremely clear)

    \item "How clear is your understanding of the success criteria for this meeting?"  
          (1 = Not at all clear, 6 = Extremely clear)

    \item "How prepared do you feel for this meeting?" 
              (1 = Not at all prepared, 6 = Extremely prepared)
\end{enumerate}

\par\endgroup
\subsubsection{Post-Reflection Survey (Three Items)}
\label{app:postreflection}
\leavevmode
\begingroup
\footnotesize

For each selected meeting, participants rated the following items after interacting with the MPA (6-point Likert scales):

\begin{enumerate}
    \item "How clear is your understanding of the goals for this meeting"
    (1 = Not at all clear, 6 = Extremely clear)

    \item "How clear is your understanding of the success criteria for this meeting?"  
          (1 = Not at all clear, 6 = Extremely clear)

    \item "How prepared do you feel for this meeting?" 
              (1 = Not at all prepared, 6 = Extremely prepared)
\end{enumerate}

\par\endgroup
\subsubsection{Post-Session Survey}
\label{app:postinteraction}
\leavevmode
\begingroup
\footnotesize

After completing all four interactions with the assistant, participants were asked to complete a short post-session survey. This survey captured their overall experience using the system, their perceived preparedness for the meetings, and their preferences for interaction modality and output features.

Participants were instructed:  
\textit{“Please answer the following questions based on your experience with all four meetings you selected earlier. Your responses should consider your overall experience across these meetings, not just one in particular.”}

\begin{enumerate}

    \item \textbf{How helpful was this experience in preparing you for your meetings?}

    Response options:  
    \begin{itemize}
        \item Not at all helpful
        \item Somewhat helpful
        \item Moderately helpful
        \item Quite helpful
        \item Very helpful
        \item Extremely helpful
    \end{itemize}

    \item \textbf{How mentally demanding was the experience?}

    Response options:  
    \begin{itemize}
        \item Not at all demanding
        \item Somewhat demanding
        \item Moderately demanding
        \item Quite demanding
        \item Very demanding
        \item Extremely demanding
    \end{itemize}

    \item \textbf{How much do you agree with the following statements about your experience with the Meeting Assistant?}

    Response scale: Strongly Disagree, Disagree, Neither Agree or Disagree, Agree, Strongly Agree.

    \begin{itemize}
        \item This experience made me conscious of my meeting-related behaviours.
        \item This experience helps me to be able to reflect more easily on my meeting-related actions.
        \item This experience supports reflecting on my meeting-related behaviours as an ongoing activity.
    \end{itemize}

    \item \textbf{To what extent did your feelings about this meeting change after this experience, if at all?  
    (e.g., excitement, anxiety, motivation)}

    Response options:  
    \begin{itemize}
        \item Not at all
        \item Somewhat
        \item Moderately
        \item Quite a bit
        \item Very much
        \item Extremely
    \end{itemize}

    \textbf{Free-text prompt:}  
    \textit{“If they did change, how did they change? If they didn’t change much, why do you think that may be?”}

    \item \textbf{To what extent did your perspective on this meeting change after this experience, if at all?  
    (e.g., how you view its importance, structure, or your role in it)}

    Response options:  
    \begin{itemize}
        \item Not at all
        \item Somewhat
        \item Moderately
        \item Quite a bit
        \item Very much
        \item Extremely
    \end{itemize}

    \textbf{Free-text prompt:}  
    \textit{“If it did change, how did it change? If it didn’t change much, why do you think that may be?”}

    \item \textbf{(Treatment only) Which mode of interaction did you prefer when reflecting with the Meeting Purpose Assistant?}

    Response options:  
    \begin{itemize}
        \item Text
        \item Voice
        \item Both equally
    \end{itemize}

    \textbf{Free-text prompt:}  
    \textit{“Please briefly explain why you preferred this mode.”}

\end{enumerate}

\par\endgroup
\subsubsection{Post-Meeting Survey}
\label{app:postmeeting}
\leavevmode
\begingroup
\footnotesize

Approximately two weeks after the last selected meeting was scheduled to occur, participants received a final post-meeting follow-up survey. This survey asked about each meeting and whether the Meeting Assistant influenced their preparation or behavior. Participants were instructed to complete the survey even if one or more meetings were cancelled or rescheduled.

Participants were shown:

\textit{“Welcome back to our study – this is the final activity. By now, you will have attended the four meetings you discussed together with the Meeting Assistant. We would like to find out about how they went, and your perceptions of the Assistant. We will ask you questions about each of these meetings.”}

\par\endgroup
\paragraph*{Questions Per Meeting}
\leavevmode
\begingroup
\footnotesize

\begin{enumerate}

    \item \textbf{Did you attend this meeting?}
    \begin{itemize}
        \item Yes
        \item No
    \end{itemize}

    \item \textbf{Did your interaction with the Meeting Assistant influence your attendance of this meeting?}
    \begin{itemize}
        \item Yes
        \item No
    \end{itemize}

    \textbf{(Optional) Free-text prompt:}  
    \textit{“Why or why not?”}

    \item \textbf{To what extent did your interaction with the Meeting Assistant influence the effectiveness of the meeting, if at all?}

    Response options:
    \begin{itemize}
        \item Not at all
        \item Somewhat
        \item Moderately
        \item Quite a bit
        \item Very much
        \item Extremely
    \end{itemize}

    \textbf{(Optional) Free-text prompt:}  
    \textit{“Why or why not?”}

    \item \textbf{Did you take any of the following actions based on your interaction with the Meeting Assistant?}  
    (Select all that apply)

    \begin{itemize}
        \item Added or revised the meeting agenda
        \item Clarified the meeting goals or purpose
        \item Invited or uninvited specific attendees
        \item Reorganized the structure or flow of the meeting
        \item Prepared specific talking points or questions in advance
        \item Adjusted timing or duration of the meeting
        \item Followed up with attendees before the meeting
        \item Decided to cancel or postpone the meeting
        \item Other (please specify): (Free text)
        \item No, I did not take any specific actions
    \end{itemize}

    \item \textbf{(Treatment only) Did you use the reflection summary in any way, if at all?}  
    \textit{(Free text)}

\end{enumerate}

\par\endgroup
\paragraph*{General Questions}
\leavevmode
\begingroup
\footnotesize

\begin{enumerate}

    \item \textbf{Since participating in the study, have you started reflecting more on meetings in general?}
    \begin{itemize}
        \item Yes
        \item No
        \item Not sure
    \end{itemize}

    \item \textbf{Have you changed how you prepare or organize meetings as a result of participating in the study?}
    \begin{itemize}
        \item Yes
        \item No
        \item Not sure
    \end{itemize}

    \item \textbf{If a tool like the Meeting Assistant were available in your workflow, would you use it?}
    \begin{itemize}
        \item Yes
        \item No
        \item Maybe
    \end{itemize}

    \item \textbf{Do you have any other thoughts or feedback about the Meeting Assistant, the study, your experience, or anything else?}  
    \textit{(Free text)}

\end{enumerate}
\par\endgroup

\end{document}